\documentclass[a4paper,11pt]{article}

\usepackage{commontexfiles/jheppub}

\usepackage{amsmath}
\usepackage{amssymb}            
\usepackage{amsthm}
\usepackage{latexsym}
\usepackage{empheq}
\usepackage{cancel}
\usepackage{upgreek}
\usepackage{tensor}
\usepackage{ytableau}
\usepackage{physics}

\usepackage{csquotes}
\usepackage{enumitem}
\usepackage{pifont}
\usepackage{soul}
\usepackage{multirow}
\usepackage{blkarray}
\usepackage{lscape}
\usepackage{float}
\usepackage{graphicx}
\usepackage{subfig}
\usepackage{lipsum}             

\usepackage{hyperref}
\usepackage{cleveref}

\usepackage{subfiles}

\makeatletter
\@ifpackageloaded{refcheck}{%
  \newcommand{\refcheckize}[1]{%
    \expandafter\let\csname @@\string#1\endcsname#1%
    \expandafter\DeclareRobustCommand\csname relax\string#1\endcsname[1]{%
      \csname @@\string#1\endcsname{##1}\@for\@temp:=##1\do{\wrtusdrf{\@temp}}}%
    \expandafter\let\expandafter#1\csname relax\string#1\endcsname
  }
  \refcheckize{\cref}
  \refcheckize{\Cref}
}{}
\makeatother

\usepackage{braket}
\usepackage{amssymb}
\usepackage{amsmath}
\usepackage{amsthm}
\usepackage{mathrsfs}
\usepackage{skak}
\usepackage{framed}
\usepackage{hyperref}
\usepackage{slashed}
\usepackage{array}
 \usepackage{graphicx}

\hypersetup{colorlinks=true}
\hypersetup{linkcolor=violet}
\hypersetup{citecolor=violet}
\hypersetup{urlcolor=violet}

\numberwithin{equation}{section}

\usepackage
{datetime}
\usepackage{fancyhdr}
\usepackage{natbib}

\usepackage{tikz, pgf}
\usetikzlibrary{shapes.misc}
\usetikzlibrary{shapes}
\usetikzlibrary{fit}
\usetikzlibrary{arrows}

\usetikzlibrary{decorations.pathmorphing}	
\usetikzlibrary{decorations.markings}
 \usetikzlibrary{patterns}

\usepackage{comment}
\definecolor{cobalt}{rgb}{0.0, 0.28, 0.67}

\usepackage{longtable}

\specialcomment{rudranote}{%
  \begingroup \color{cobalt}}{%
  \endgroup}

\tikzstyle{block} = [draw, rectangle, 
    minimum height=3em, minimum width=6em]

 \definecolor{ao(english)}{rgb}{0.0, 0.5, 0.0}
\usepackage{pifont}

\usepackage{comment}

 \specialcomment{rudradetails}{%
  \begingroup \color{blue}}{%
  \endgroup} 

\newcommand{\LevelNo}{N_{\text{Level}}}
\newcommand{\GYTLength}{\ell_{\text{YT}}}
\newcommand{\RealityFactor}{\text{RF}}
\newcommand{\RealityFactorBar}{\overline{\text{RF}}}

\newcommand{\mlQB}{\mathfrak{q}_\text{b}}

\newcommand{\spin}{\mathcal{S}}

\def\iimg{ {\bf i}}

\def\sym{{ \textrm{sym} }}

\def\symAf{{\mathcal{A}}}
\def\symBf{{\mathcal{B}}}
\def\symCf{{\mathcal{C}}}

\newcommand{\Fr}{\mathcal{F}}

\def\QB{{\mathcal{Q}_B}}
\newcommand{\tlQB}{\mathfrak{q}_\text{b}}

\newcommand{\gh}{\operatorname{gh}}

\newcommand{\tla}[2]{{\alpha}^{#1}_{#2}}
\newcommand{\tlc}[1]{{c}_{#1}}
\newcommand{\tlb}[1]{{b}_{#1}}

\newcommand{\fta}[2]{\boldsymbol{{\alpha}^{#1}_{#2}}}
\newcommand{\ftc}[1]{\boldsymbol{{c}_{\boldmath#1}}}
\newcommand{\ftb}[1]{\boldsymbol{{b}_{#1}}}

\newcommand{\levelno}{N_{\text{Level}}}

\newcommand{\antisymketOmega}[4]{\ket{\chi^{#4_1\dots #4_{#1}}_{\text{antisym}}\left(#2,#3\right)}}
\newcommand{\antisymketcOmega}[4]{\ket{\Phi^{#4_1\dots #4_{#1}}_{\text{antisym}}\left(#2,#3\right)}}
\newcommand{\antisymbraOmega}[4]{\bra{\chi^{#4_1\dots #4_{#1}}_{\text{antisym}}\left(#2,#3\right)}}

\newcommand{\symketOmega}[4]{\ket{\chi^{#4_1\dots #4_{#1}}_{\text{sym}}\left(#2,#3\right)}}
\newcommand{\symketcOmega}[4]{\ket{\Phi^{#4_1\dots #4_{#1}}_{\text{sym}}\left(#2,#3\right)}}
\newcommand{\symbraOmega}[4]{\bra{\chi^{#4_1\dots #4_{#1}}_{\text{sym}}\left(#2,#3\right)}}
\newcommand{\symbracOmega}[4]{\bra{\Phi^{#4_1\dots #4_{#1}}_{\text{sym}}\left(#2,#3\right)}}

\newtheorem{problem}{Problem}[section]      

\newcommand{\levelnvectorspace}[1]{\mathcal{H}_{#1}}

\usepackage{tikz}
\usetikzlibrary{calc,decorations.pathmorphing,decorations.markings,decorations.pathreplacing,arrows.meta,positioning,shapes}

\definecolor{DeepBlue}{RGB}{18, 58, 130}
\definecolor{LightBlue}{RGB}{214, 228, 255}
\definecolor{MidBlue}{RGB}{100, 140, 220}
\definecolor{ArrowGrey}{RGB}{85, 90, 110}
\definecolor{OperGrey}{RGB}{235, 237, 245}
\definecolor{FinalGreen}{RGB}{18, 110, 65}
\definecolor{FinalMint}{RGB}{210, 248, 230}
\definecolor{AnnotGrey}{RGB}{110, 115, 135}

\newcommand{\levelnumber}{\textrm{N}_{\textrm{level}}}   
   
\newcommand{\ytstructure}[1]{#1}

\newcommand{\ytmultiplet}[3]{ \mathcal{H}_{#1,{\bf #2}, \ytstructure{#3}} }

\newcommand{\tlytmultiplet}[3]{ \textrm{tl}\left({\mathcal{H}}_{#1,{\bf #2}, \ytstructure{#3}} \right)}

\hbadness=\maxdimen
\vbadness=\maxdimen
\allowdisplaybreaks[1]

\title{\boldmath Irreducible Higher-Spin Sectors in Tensionless String Field Theory}

\author{Biswajit Bhowmick,}
\author{Arnab Rudra \&}
\author{Rahul Shaw}
\author[]{\\ }

\affiliation[]{Indian Institute of Science Education and Research Bhopal,\\
  Bhopal Bypass Road, Bhauri, Madhya Pradesh 462066, India.\\ }

\emailAdd{biswajitb22@iiserb.ac.in}
\emailAdd{rudra@iiserb.ac.in}
\emailAdd{rahulshaw.phy@gmail.com.}

\abstract{We show that Bonelli charges \cite{Bonelli:2003kh}, together with graded symmetrization, provide the natural algebraic framework for resolving the reducible higher-spin content of the tensionless string field.  This framework decomposes the full tensionless BRST complex first into graded Young sectors and then, for the completely symmetric sectors, into traceless irreducible higher-spin blocks.  We then use this decomposition to explicitly compute the free actions for completely symmetric and antisymmetric massless fields.}
\begin{document} 
\maketitle
\flushbottom  
 
\newpage 

\section{Introduction}

Higher-spin quantum field theory is useful for an amplitude based description of spinning compact objects \cite{Vines:2017hyw,Guevara:2018wpp,Arkani-Hamed:2017jhn, Maybee:2019jus,Chung:2018kqs}. A central difficulty in higher-spin quantum field theory is not merely to write down the on-shell particle spectrum, but to construct a complete off-shell formulation.  Off shell, one must derive well defined propagators and keep track of the gauge redundancies, constraints, auxiliary fields, Stueckelberg fields, ghosts, and antifields required for a covariant description.  These structures are strongly constrained by locality, unitarity, Lorentz invariance, and causality, and they become increasingly intricate as the spin grows \cite{Fronsdal:1978rb, Fang:1978wz, Singh:1974qz, Singh:1974rc, Francia:2002aa,Rahman:2015pzl}.

String theory provides a concrete setting in which many of these difficulties
are resolved in a highly organized way.  It contains an infinite tower of
massive higher-spin states and, more importantly, packages them into a
consistent framework in which their masses, spins, gauge structures, and
interactions are correlated \cite{Green:1987sp,Green:1987sp2,Polchinski:1998rq,Polchinski:1998rr,
Zwiebach:2004tj}. However, when formulated in terms of perturbative worldsheet methods, this string-theoretic organization is not directly visible from the spacetime field theoretic perspective.

String field theory (SFT) makes this spacetime structure explicit.  In bosonic open 
string field theory, all component fields at all oscillator levels are combined
into a single string field, and the quadratic action is governed by the BRST
operator \cite{Witten:1985cc,Thorn:1986qj,Zwiebach:1992ie}.  Thus SFT provides
a concrete off-shell higher-spin theory: it contains the physical fields, gauge
parameters, ghosts, auxiliary fields, and antifields in one unified BRST/BV
complex.  Moreover, higher-spin states do not appear as isolated fields with independent couplings; they appear as part of an infinite tower whose masses, spins, and interactions are tied together.  From the spacetime point of view, string theory therefore behaves like a very special quantum theory of infinitely many higher-spin particles.

This makes SFT a useful laboratory for understanding how irreducible
higher-spin systems are embedded inside a larger consistent theory.  The aim is
to perform explicit calculations in string field theory and extract from them
general lessons for higher-spin quantum field theory.  As a first step, it is
natural to understand the free theory, and the simplest setting for this
purpose is bosonic open string field theory (BOSFT).  We therefore begin by reviewing
the minimal ingredients of BOSFT needed for the discussion.

\subsection{Review of bosonic open string field theory (BOSFT)}

We consider covariant bosonic open string field theory in flat
$25+1$-dimensional Minkowski spacetime \cite{Witten:1985cc,Sen:2024nfd,Zwiebach:1992ie,Erbin:2021smf} with mostly positive metric. The matter oscillators $\fta{\mu}{m}$ and the ghost oscillators $\ftb{m},\ftc{n}$ satisfy
\begin{equation}
[\fta{\mu}{m},\fta{\nu}{n}]
=
m\,\delta_{m+n,0}\,\eta^{\mu\nu},
\qquad
\{\ftb{m},\ftc{n}\}
=
\delta_{m+n,0},
\qquad m,n \in \mathbb{Z}
\end{equation}
with all other commutators and anticommutators vanishing. We use a momentum
eigenstate vacuum $|\mathbf{\Omega};k\rangle$, defined by
\begin{equation}
\forall n>0,\qquad\qquad
\fta{\mu}{n}|\mathbf{\Omega};k\rangle=0,
\qquad
\ftb{n}|\mathbf{\Omega};k\rangle=0,
\qquad
\ftc{n}|\mathbf{\Omega};k\rangle=0,
\end{equation}
together with
\begin{equation}
\fta{\mu}{0}|\mathbf{\Omega};k\rangle
=
\sqrt{2\alpha'}\,k^\mu|\mathbf{\Omega};k\rangle,
\qquad
\ftb{0}|\mathbf{\Omega};k\rangle=0.
\end{equation}
Thus the vacuum is annihilated by all positive frequency matter and ghost
oscillators, and carries spacetime momentum $k^\mu$.

A general state in the string field Fock space is a linear combination of
basis states of the form
\begin{equation}
\int \frac{\dd[26]{k}}{(2\pi)^{26}}\Phi_{\mu_1\cdots\mu_{N_m}}(k)\,
\prod_{i=1}^{N_m}\fta{\mu_i}{-n_i}
\prod_{j=1}^{N_b}\ftb{-r_j}
\prod_{\ell=1}^{N_c}\ftc{-s_\ell}
|\mathbf{\Omega};k\rangle ,
\label{stringstate1} 
\end{equation}


where $n_i,r_j>0$, $s_\ell\ge 0$, and the coefficient functions
$\Phi_{\mu_1\cdots\mu_{N_m}}(k)$ are spacetime fields in $25+1$
dimensions. The matter oscillators carry spacetime Lorentz indices, while
the ghost oscillators keep track of the worldsheet gauge structure.

The states are naturally organized by two integer-valued gradings:
\begin{enumerate}
\item The first grading is the oscillator level. The level number operator is
\begin{equation}
\levelno = 
\sum_{n>0}
\left(
\fta{\mu}{-n}\fta{\nu}{n}\eta_{\mu\nu}
+
n\,\ftb{-n}\ftc{n}
+
n\,\ftc{-n}\ftb{n}
\right). 
\end{equation}
Equivalently, each matter oscillator $\fta{\mu}{-n}$, ghost oscillator
$\ftb{-n}$, and ghost oscillator $\ftc{-n}$ contributes $n$ to the total oscillator level.

\item The second grading is the worldsheet ghost number, denoted by
$\gh_W$. With the ghost vacuum convention used here, the nonzero-mode
part of the ghost number operator is
\begin{equation}
N_{\mathrm{gh}}^{\mathrm{nz}}
=
\sum_{n>0}
\left(
\ftc{-n}\ftb{n}
-
\ftb{-n}\ftc{n}
\right),
\qquad
N_{\mathrm{gh}}=N_{\mathrm{gh}}^{\mathrm{nz}}+\ftc{0}\ftb{0}+1
.
\end{equation}
The zero mode sector is fixed by the choice
\begin{equation}
N_{\mathrm{gh}}|\mathbf{\Omega};k\rangle=|\mathbf{\Omega};k\rangle.
\end{equation}
Thus, in this convention, $\ftc{0}|\mathbf{\Omega};k\rangle$ has ghost number two.
For the non-zero modes, $\ftc{-n}$ raises the worldsheet ghost number by
one, while $\ftb{-n}$ lowers it by one:
\begin{align}
	[N_{\mathrm{gh}},\ftc{-n}]=\ftc{-n},
	\qquad
	[N_{\mathrm{gh}},\ftb{-n}]=-\ftb{-n}
\end{align}
\end{enumerate}
The key operator in covariant open bosonic string field theory is the
BRST charge. For the open bosonic string it is,
\begin{equation}
\QB
=
\sum_{n\in\mathbb Z}
\ftc{-n}
\left(
\frac12
\sum_{p\in\mathbb Z}
:\fta{\mu}{n-p}\fta{\nu}{p}\eta_{\mu\nu}:
\right)
-
\frac12
\sum_{m,n\in\mathbb Z}
(m-n)
:\ftc{-m}\ftc{-n}\ftb{m+n}:
-
\ftc{0}.
\end{equation}
The BRST charge $\QB$ has ghost number 1 and its nilpotency $({\QB})^2=0$ requires the critical spacetime dimension.

The BPZ product structure of the string field vacuum is given by 
\begin{eqnarray}
	\langle\mathbf{\Omega};k|\ftc{0}|\mathbf{\Omega};k'\rangle
	=
	-(2\pi)^{26}\mathcal{N}_{\mathbf{\Omega}}\delta^{26}(k+k') ,
\label{omegavacuuminnerproduct}	
\end{eqnarray}
where $\mathcal{N}_{\mathbf \Omega}$ is an overall normalization, used throughout the computations below. The reality conditions on the string fields constitute another important part of the construction.  We spell out the relevant BPZ and Hermiticity conventions in \cref{RealityFactors}.

\subsubsection{Organising the on-shell states}

An on-shell physical state is represented by a worldsheet ghost number one
state $|\psi\rangle$ which is BRST closed, modulo BRST exact states:
\begin{equation}
\gh_W(|\psi\rangle)=1,
\qquad
\QB|\psi\rangle=0,
\qquad
|\psi\rangle
\sim
|\psi\rangle+\QB|\lambda\rangle ,
\end{equation}
where $|\lambda\rangle$ has worldsheet ghost number zero,
\begin{equation}
\gh_W(|\lambda\rangle)=0.
\end{equation}
Therefore the physical on-shell spectrum is the ghost number one BRST
cohomology,
\begin{equation}
\mathcal H_{\mathrm{phys}}
=
H^1(\QB)
=
\frac{\ker \QB|_{\gh_W=1}}{\operatorname{im} \QB|_{\gh_W=0}} .
\end{equation}
The superscript in $H^1(\QB)$ denotes the worldsheet ghost number.

The space $\mathcal H_{\mathrm{phys}}$ contains infinitely many states, and
the number of states grows rapidly with oscillator level. It is therefore
useful to organise the spectrum using spacetime symmetry. Since almost all
physical states of the bosonic open string are massive, they can be classified
by irreducible representations of the massive little group in $25+1$
dimensions, namely $SO(25)$.\footnote{The exceptional cases are the tachyon
and the massless vector, corresponding to the lowest levels of the open
bosonic string.}

At oscillator level $N$, the ghost number one BRST cohomology decomposes
into irreducible $SO(25)$ representations as
\begin{equation}
\mathcal H_{\mathrm{phys}}(N)
\equiv
H^1(\QB;N)
=
\bigoplus_{\lambda}
m_{N,\lambda}\,
V^{SO(25)}_{\lambda}.
\end{equation}
Here $V^{SO(25)}_{\lambda}$ denotes the irreducible $SO(25)$ representation
labelled by $\lambda$, and $m_{N,\lambda}$ is its multiplicity in the
physical spectrum at level $N$.  

\subsection{Problem statements}
We now turn from the on-shell spectrum to the off-shell state space of bosonic
open string field theory.  The natural language for this discussion is the
Batalin--Vilkovisky (BV) formalism.  Off shell, one must keep track not only of
physical fields, but also of gauge parameters, ghosts, auxiliary fields,
antighosts, and their antifields, together with the BRST transformations relating them.  The relevant algebraic structure is therefore a BRST complex: a graded vector space (the ghost number provides the grading),
\begin{equation} 
	\mathcal H
	=
	\bigoplus_{g\in\mathbb Z}\mathcal H^g ,
\end{equation}
equipped with a degree $+1$ nilpotent differential
\begin{equation}
	s:\mathcal H^g\longrightarrow \mathcal H^{g+1},
	\qquad
	s^2=0 .
\end{equation}
Here $g$ denotes the BV ghost number, and nilpotency is the algebraic
expression of gauge consistency.

Let $\mathcal H_{\rm str}$ denote the open string Fock space; this is the vector space spanned by the states given in \eqref{stringstate1}.  A string field
is a general state in this Fock space, written as a linear superposition
\begin{equation}
	|\Psi\rangle
	=
	\sum_I \psi_I(k)\,|I\rangle ,
\end{equation}
where $\{|I\rangle\}$ is a basis of matter--ghost oscillator states and the
coefficients $\psi_I(k)$ are spacetime component fields.  In bosonic open
string field theory, this single string field packages the full BV complex:
classical fields, ghosts, ghosts for ghosts, auxiliary fields, antighosts, and
antifields are all contained in $|\Psi\rangle$, distinguished by their ghost
number and oscillator structure.

There are two ghost number gradings to distinguish.  The worldsheet ghost
number $\gh_W$ counts the $b,c$ ghost content of the worldsheet Fock state,
whereas the BV ghost number $\gh_{\rm BV}$ grades the spacetime
field theoretic complex.  A typical component of the string field has the form
\begin{equation}
	\Phi_I(k)\,|I\rangle ,
\end{equation}
where $|I\rangle$ is a worldsheet oscillator state and $\Phi_I(k)$ is the
corresponding spacetime field.  

The free dynamics is governed by the quadratic BRST action
\begin{equation}
	S_0[\Psi]
	=
	\frac{1}{2}\,\langle \Psi | \QB | \Psi \rangle ,
\end{equation}
where $\QB$ is the open string BRST charge and
$\langle\cdot|\cdot\rangle$ denotes the BPZ product.  The corresponding
linearized gauge symmetry is
\begin{equation}
	\delta|\Psi\rangle
	=
	\QB|\Lambda\rangle ,
\end{equation}
where $|\Lambda\rangle$ is the gauge parameter. Gauge invariance follows from the nilpotency of the BRST charge, $(\QB)^2=0$, together with its BPZ oddness.

The off-shell problem is therefore more extensive than the on-shell classification.
On shell, one studies the BRST cohomology, $H^1(\QB;N)$ at fixed oscillator level $N$.  Off shell, one must instead decompose the entire finite-level BV complex
\begin{equation}
	\bigl(\mathcal H_N,\QB\bigr),
	\qquad
	\left(\QB\right)^2=0,
\end{equation}
into minimal BRST-invariant blocks.  Each such block must contain not only the physical fields, but also the gauge parameters, ghosts, auxiliary fields, antighosts, and antifields required for the covariant string field action.

\begin{problem}{\bf Massive off-shell decomposition}

Given the covariant open-string field, 
\begin{equation}
\Psi\in\mathcal H_{\rm str},
\qquad
S_0=\frac12\langle\Psi|\QB|\Psi\rangle,
\qquad
\delta\Psi=\QB\Lambda ,
\end{equation}
decompose the complete off-shell BRST/BV complex
\begin{equation}
\cdots
\longrightarrow
\mathcal H_{\rm str}^{g-1}
\xrightarrow{\QB}
\mathcal H_{\rm str}^{g}
\xrightarrow{\QB}
\mathcal H_{\rm str}^{g+1}
\longrightarrow
\cdots
\end{equation}
into minimal BRST-invariant blocks. Each block should describe an irreducible
off-shell spacetime higher-spin system, including its fields, gauge
symmetries, ghosts, auxiliary fields, and antifields.
\end{problem}

This problem is difficult in the full tensile theory.  Explicit decompositions
are available only at low oscillator levels; for example, the level-three case
has been analysed in \cite{Asano:2012qn}. A complete decomposition from first principles is, however, still missing, and it appears hard in the tensile theory. A more tractable starting point is the same problem in the tensionless limit,
\begin{equation}
	\alpha'\to\infty ,
\end{equation}
where all string states become massless. In this limit the BRST charge simplifies; we denote it by $\tlQB$. As we show, the fixed-level complex then splits into smallest possible BRST-invariant subcomplexes.

\begin{problem}{\bf Tensionless off-shell decomposition}

At fixed oscillator level $N$, decompose the reducible tensionless BRST
complex,
\begin{equation}
\mathcal C_N^{\mathrm{tens.}}
\equiv
\bigl(\mathcal H_N,\tlQB\bigr)
\end{equation}
into irreducible massless BRST-invariant subcomplexes,
\begin{equation}
\mathcal C_N^{\mathrm{tens.}}
\simeq
\bigoplus_{\lambda}
\mathcal C_{\lambda}^{\mathrm{irr.}} .
\end{equation}
Equivalently, construct BRST compatible projectors
\begin{equation}
P_{\lambda}:\mathcal C_N^{\mathrm{tens.}}\longrightarrow
\mathcal C_N^{\mathrm{tens.}},
\qquad
[P_{\lambda},\tlQB]=0,
\end{equation}
which isolate the irreducible massless higher-spin BV blocks. 
\end{problem}
The expectation is that, once finite tension is restored, the
tensionless blocks recombine into massive string field complexes.  In
this sense, massive string states may be viewed as finite tension
recombinations of massless higher-spin gauge systems and hopefully will teach us something about the mass generation mechanism in string theory.


\paragraph{Blocks.}
By a block we mean a smallest subspace $\mathcal C\subset\levelnvectorspace{N}$ of the form $\mathcal C=\mathcal C'\otimes(1\oplus c_0)\ket{\Omega}$, where $\mathcal C'$ is built from the non-zero modes, such that $\tlQB\,\mathcal C\subset\mathcal C$. Further $\mathcal C$ is BPZ-orthogonal to a complement that $\tlQB$ also maps into itself, so that the free action splits into a sum over blocks. We call a block irreducible when its ghost number one cohomology carries a single irreducible massless representation of the Poincar\'e group.

\subsection{Main results}
In this work we address Problem~1.2, the off-shell decomposition of the tensionless open string BRST complex into irreducible blocks. We solve it for the completely symmetric and completely antisymmetric Young shapes, for every level and every distribution of oscillator modes; for a general shape we give the procedure.

Both the tensile and the tensionless BRST operators commute with the level operator; this allows us to decompose the BOSFT vector\footnote{This is not a Hilbert space as it contains zero norm and negative norm states.} space $\mathcal{H}$ in the following way: 
\begin{eqnarray}
	\mathcal{H} \;=\;
    \displaystyle\bigoplus_{N\in\mathbb{N}_0} \levelnvectorspace{N}
\qquad,\qquad 
\tlQB \levelnvectorspace{N}	\subset
 \levelnvectorspace{N}
\end{eqnarray}
We refer to $\levelnvectorspace{N}$ as the level-$N$ vector space; it consists of all states at level $N$.

Bonelli showed that tensionless BOSFT has an $sp(\infty)$ symmetry generated by $h_{mn}\,(=h_{nm}^\dagger)$, $l_{(pq)}$ and $l_{(pq)}^\dagger$ \cite{Bonelli:2003kh}. Together with graded symmetrisation, we use these operators to split the tensionless BOSFT vector space into the smallest BV subcomplexes that they can resolve.

\begin{enumerate}
	\item We start by defining $\mathbb U_r$ which consists of all the oscillators with mode number $-r$, 
\begin{equation}
	\mathbb U_{r\ne0}
	=
	\left(
	\, \frac{1}{\sqrt{|r|}}\,\boldsymbol{\alpha}^\mu_{-r},\frac{1}{\sqrt{2\alpha' |r|}}\,\boldsymbol b_{-r},\, \sqrt{2\alpha' |r|}\,\boldsymbol c_{-r}
	\right)
\quad,\quad
	\mathbb U_0=\left(\frac{1}{\alpha'}\boldsymbol b_0, \alpha'\boldsymbol c_0 \right).
\end{equation}
The factors in front of the oscillators ensure that the action of $\tlQB $ on $\mathbb U_{r\ne0}$ does not depend on $r$. And the respective $\alpha'$ scaling is done such that there is a smooth $\alpha'\to\infty$ limit for the action and its gauge transformations.

	\item The level-$N$ vector space $\levelnvectorspace{N}$ can be further decomposed in the following way,
\begin{eqnarray}
	\levelnvectorspace{N}=\bigoplus_{\mathbf{p} \vdash N} \mathcal{H}_{N, \mathbf{p}}
\qquad,\qquad
\mathcal{H}_{N, \mathbf{p}}
=
\left\{
\ket{\Phi}\in
\left(
	\bigotimes_{n \in \mathbf{p}} \mathbb{U}_{n}
	\right) 
	\otimes 
	(1\oplus c_0)\ket{\Omega}
\right\}.	
\end{eqnarray}
where $\mathbf{p}$ is a partition of the level number $N$. The spaces $\mathcal{H}_{N, \mathbf{p}}$ are referred to as partition-labelled subspaces. They are closed BRST subcomplexes, since
\begin{eqnarray}
[\tlQB ,h_{nn}]=0\qquad\implies\qquad
	\tlQB \mathcal{H}_{N, \mathbf{p}}\subset\mathcal{H}_{N, \mathbf{p}}
\end{eqnarray}

\item Given a partition labelled subspace $\mathcal{H}_{N, \mathbf{p}}$, we show that the action of $S_n$ (where $n=\textrm{Length}({\bf p})$) commutes with $\tlQB$. The action of the permutation group $S_n$ enables us to define the action of a graded Young projector that can be used to obtain YT multiplets,
\begin{equation}
	\mathcal{H}_{N,\mathbf{p}}
	=
	\bigoplus_{\lambda\vdash \textrm{Length}({\bf p})}
	\mathcal{H}_{N,\mathbf{p},\lambda}
\qquad	,\qquad
	\tlQB \mathcal{H}_{N,\mathbf{p},\lambda}\subset\mathcal{H}_{N,\mathbf{p},\lambda}
	.\label{gradedYTmultiplet}
\end{equation}
where $\mathcal{H}_{N,\mathbf{p},\lambda}$ are called the YT multiplets and they are defined as,
\begin{eqnarray}
	\mathcal{H}_{N,\mathbf{p},\lambda}
	=
\left\{
\ket{\Phi}\in
\mathbb P^{\rm gr}_{\lambda}\left(
	\bigotimes_{n \in \mathbf{p}} \mathbb{U}_{n}
	\right)\otimes 
	(1\oplus c_0)\ket{\Omega}
\,\Bigg|\,
\quad 
\lambda\vdash \textrm{Length}({\bf p})
\right\}.	
\end{eqnarray}

Here $\mathbb P^{\rm gr}_{\lambda}$ is the graded Young projector: it projects onto the states that transform under $S_{n}$ in the representation labelled by $\lambda$, with the Koszul signs included in the permutation action. These projectors are mutually orthogonal and sum to the identity, so \eqref{gradedYTmultiplet} is a direct sum. They act on the abstract tensor product of the $\mathbb U_{n_i}$ multiplets, before the oscillators act on $\ket{\Omega}$. Since oscillators with the same mode label are automatically graded-symmetric, some shapes $\lambda$ do not occur when $\mathbf p$ contains repeated labels. The completely symmetric shape occurs exactly once for every $\mathbf p$, and the completely antisymmetric shape occurs once when all labels in $\mathbf p$ are distinct. A mixed shape can occur several times, as isomorphic copies; their number follows from super Howe duality \cite{Howe:1989nad,Berele:1987yi,Cheng2000HoweDF} and is discussed in \cite{bhowmick2026aaa}.

\item We also find the action of the symmetric ($\mathcal{H}_{N,\mathbf{p},(\spin)}$) and antisymmetric ($\mathcal{H}_{N,\mathbf{p},(1^\spin)}$) multiplets from string field theory. We found that {\it the action depends on the Young diagram; it is independent of the level $N$ or partition $\mathbf p$}. In particular, any graded symmetric multiplet reproduces the Sagnotti-Tsulaia triplet action irrespective of the partition ${\bf p}$. This is not a coincidence: it follows from the fact that $h_{mn}$ with $m\ne n$ also commutes with $\tlQB$ (sec.~\ref{subsec:modetransferop2}). 
	
\item Finally, we use the Bonelli trace charges $l_{(pq)}$ to remove traces compatibly with the BRST operator. In particular, symmetric YT multiplets (i.e.\  Sagnotti-Tsulaia triplets) split into smaller blocks; at worldsheet ghost numbers zero and one, each block reproduces a Fronsdal double-traceless field, of spin $\spin,\spin-2,\ldots$, together with its traceless gauge parameter.

	

\end{enumerate}

To summarize, we show how the Bonelli charges, together with graded symmetrization, decompose the tensionless BOSFT complex into the smallest BV subcomplexes that they can resolve. We give the procedure for a general Young shape and carry it out explicitly for the completely symmetric and antisymmetric shapes; finding the action and trace removal for mixed shapes is left to \cite{bhowmick2026aaa}.

One of the novelties of this work lies in the prescription itself: the decomposition is carried out within the BV complex of a single tensionless string field, for any distribution of oscillator modes, using only the Bonelli charges and graded symmetrization. The actions we obtain for the symmetric and antisymmetric shapes agree with \cite{Sagnotti:2003qa,Asano:2012qn,Asano:2013rka}, which we regard as a check of the construction.

\paragraph{Organisation of the paper.}
The paper is organized as follows.  In sec.~\ref{sec:reviewoflit}, we review
the relevant literature on tensionless bosonic open string field theory and
identify the aspects that motivate the present analysis.  In
sec.~\ref{sec:tensionlesssftmultiplet}, we introduce the notion of a
YT multiplet, constructed using graded symmetrisation.  We
explain why graded symmetrisation is the appropriate operation in the
matter--ghost Fock space, and why ordinary symmetrisation is not sufficient. In sec.~\ref{sec:completelysymmetric}, we focus on graded-symmetric multiplets
and construct their action and gauge transformations.  The analogous
construction for completely antisymmetric fields is presented in
sec.~\ref{sec:completelyantisymmetric}.  In sec.~\ref{sec:bonellicharges}, we
discuss the consequences of the full set of charges introduced by Bonelli \cite{Bonelli:2003kh} and explain how they further organize the tensionless BRST complex.  We summarise our results in sec.~\ref{sec:conclusion}.

The appendices contain technical details and conventions that support the
derivations in the main text.

\section{Review of Tensionless Bosonic Open String Field Theory}
\label{sec:reviewoflit}


There is a substantial volume of work on tensionless bosonic open string field theory. These works can roughly be classified into two groups:

\begin{enumerate}
\item \textbf{Approach I: tensionless limit at fixed oscillators}

In this approach, $\alpha'\to\infty$ while holding the string oscillators~$\alpha^\mu_n$ fixed, so that the embedding $X^\mu(\sigma,\tau)$ ceases to be a useful variable, while the Fock space of the tensile string is retained~\cite{Sagnotti:2003qa, Bonelli:2003kh}. In this limit all string states become massless and the rescaled Virasoro constraints become linear in the oscillators, so that no critical dimension arises~\cite{Sagnotti:2003qa, Bonelli:2003kh}. We study this limit in detail, and our work is based on this approach.

Its roots lie in the string-inspired BRST constructions of the mid-1980s~\cite{Bengtsson:1986ys, Ouvry:1986dv}. It is closely tied to the unconstrained geometric formulation of free higher spins~\cite{Francia:2002aa,Sagnotti:2003qa,Francia:2005bu}. The BRST machinery behind this, including its extension to AdS backgrounds, comes from the string-inspired constructions of Pashnev, Tsulaia, Buchbinder and collaborators~\cite{Pashnev:1998ti,Buchbinder:2001bs,Fotopoulos:2008ka}.

Physically, the approach makes concrete Gross's idea that string theory has a high-energy phase with unbroken higher-spin symmetry~\cite{Gross:1988ue}. Later work along this line extracts higher-spin cubic vertices from open string field theory and from string amplitudes~\cite{Fotopoulos:2007nm,Sagnotti:2010at}. Its end product is a target-space field theory of massless higher spins rather than a new worldsheet theory.

\item \textbf{Approach II: null strings and Carrollian worldsheets}

This approach keeps the embedding $X^\mu(\sigma,\tau)$ finite and lets the worldsheet geometry degenerate, following the null strings of Schild and the zero-tension limit of Karlhede and Lindstr\"om~\cite{Schild:1976vq,Karlhede:1986wb}.

Since $T\sqrt{-g}\,g^{ab}$, with $T=1/(2\pi\alpha')$, has no smooth $T\to0$ limit, Isberg, Lindstr\"om, Sundborg and Theodoridis (ILST) replace it by a vector density, giving $S=\int d^2\sigma\,V^aV^b\,\partial_aX\cdot\partial_bX$, whose worldsheet is a null surface~\cite{Isberg:1993av}. Worldsheet Weyl invariance is then traded for a global space-time conformal symmetry, and in the gauge $V^a=(v,0)$ each point of the string moves along a null geodesic subject to $\dot X^2=\dot X\cdot X'=0$~\cite{Isberg:1992ia,Isberg:1993av}.

The residual gauge symmetry (in the analogue of the conformal gauge) is the BMS$_3$ (equivalently 2d Galilean or conformal Carroll) algebra~\cite{Bagchi:2013bga,Bagchi:2015nca}. In this case, the tensile vacuum need not survive, and quantisation yields three inequivalent theories built on the oscillator, induced and flipped vacua~\cite{Bagchi:2015nca,Bagchi:2020fpr}. The limit of the ordinary tensile vacuum is the induced vacuum, a Neumann boundary state on which all perturbative states condense, so that an open string emerges from the closed one~\cite{Bagchi:2019cay}, while the flipped vacuum is the tensionless limit of the twisted, ambitwistor-like string~\cite{Casali:2016atr,Bagchi:2020fpr}.

The natural physical settings are strings near black-hole horizons, where the worldsheet inherits a Carrollian structure, the Hagedorn regime, and flat-space holography~\cite{Bagchi:2021ban,Bagchi:2019cay,Bagchi:2013bga}.

\end{enumerate}


\subsection{Tensionless BRST operator}

In this section following \cite{Sagnotti:2003qa}, we discuss the scaling of the oscillator modes which leads to
a smooth tensionless limit of the open string BRST operator. We denote the
tensile oscillator modes by bold symbols. The BRST operator is given by 
\begin{align}
	\QB
	&=
	\sqrt{2\alpha'}\,k_\mu
	\sum_{n=1}^{\infty}
	\ftc{-n}\fta{\mu}{n}
	+
	\sqrt{2\alpha'}\,k_\mu
	\sum_{n=1}^{\infty}
	\ftc{n}\fta{\mu}{-n}
	+
	(\alpha' k^2-1) \ftc{0}
	\nonumber\\
	&\phantom{=}
	-
	2\ftb{0}
	\sum_{n=1}^{\infty}
	n\,\ftc{-n}\ftc{n}
	+
	\ftc{0}
	\sum_{n=1}^{\infty}
	\fta{}{-n}\cdot\fta{}{n}
	+\ftc{0}\sum_{n=1}^\infty n(\ftb{-n}\ftc{n}+\ftc{-n}\ftb{n})
	\nonumber\\
	&\phantom{=}
	+
	\frac{1}{2}
	\sum_{\substack{n\neq 0\\ m\neq 0\\ n+m\neq 0}}
	\ftc{m}\,
	\fta{}{n}\cdot\fta{}{-n-m}
	-
	\frac{1}{2}
	\sum_{\substack{mn\neq 0\\ m+n\neq 0}}
	(m-n)
	:\ftc{-m}\ftc{-n}\ftb{n+m}: .
	\label{expandedBRSTOp}
\end{align}
This form makes the dependence on $\alpha'$ explicit. The terms involving
$k\cdot\fta{}{n}$ are accompanied by $\sqrt{\alpha'}$, while the
$k^2\ftc{0}$ term is accompanied by $\alpha'$. This observation will guide
the scaling of the ghost and matter oscillators in the tensionless limit.

\subsubsection{Rescaling oscillators}

The tensionless limit is given by 
\begin{equation}
    \alpha' \rightarrow \infty ,
\label{tlessBOSFT1}
\end{equation}
or equivalently the limit in which the string tension $ T = \frac{1}{2\pi \alpha'}$ is sent to zero. In the form \eqref{expandedBRSTOp}, the BRST operator contains terms free of $\alpha'$ and terms proportional to
\begin{equation}
    \sqrt{\alpha'}\, c_n ,
    \qquad
    \alpha' c_0 .
\label{tlessBOSFT3}
\end{equation}
Therefore, if the oscillators are kept fixed, the limit
$\alpha'\rightarrow\infty$ is singular. To obtain a finite and non-trivial
tensionless BRST operator, one has to rescale the oscillator modes in such a
way that the explicit powers of $\alpha'$ are absorbed.

The structure of \eqref{expandedBRSTOp} suggests the following scaling. Since
the non-zero ghost modes $c_n$, with $n\neq 0$, always appear together with a
factor of $\sqrt{\alpha'}$, while the zero mode $c_0$ appears together with a
factor of $\alpha'$, we rescale these modes differently. However, the ghost
oscillators form canonical conjugate pairs. Hence, after rescaling the
$c$-ghosts, the corresponding $b$-ghosts must be rescaled inversely, so that
the canonical anticommutation relations are preserved.
\begin{equation}
c_n\equiv\sqrt{2\alpha' |n|}\,\boldsymbol c_n,\qquad
b_n\equiv\frac{1}{\sqrt{2\alpha' |n|}}\,\boldsymbol b_n
\quad (n\neq 0),
\qquad
c_0\equiv\alpha'\boldsymbol c_0,\qquad
b_0\equiv\frac{1}{\alpha'}\boldsymbol b_0 .
\label{tlessBOSFT5}
\end{equation}
Here the bold oscillators denote the original tensile string oscillators,
while the un-bolded oscillators denote the rescaled variables appropriate for the tensionless limit. Sagnotti and Tsulaia rescale only the ghosts, and only by powers of $\alpha'$ \cite{Sagnotti:2003qa}; we include in addition the factors $\sqrt{|n|}$ for the ghost oscillators.


We also rescale the matter oscillators in order to work with oscillators whose
commutators do not depend on the mode number. This scaling will be very convenient later to find the free tensionless action. 
\begin{equation}
\alpha^\mu_n=\frac{1}{\sqrt{|n|}}\,\boldsymbol{\alpha}^\mu_n
\quad (n\neq 0),
\qquad
\alpha^\mu_0=\boldsymbol{\alpha}^\mu_0 .
\label{tlessBOSFT7}
\end{equation}
With these definitions, the non-vanishing commutation relations become, 
\begin{align}
    \left[
    \alpha^{\mu}_{n},
    \alpha^{\nu}_{m}
    \right]
    &=
    \operatorname{sgn}(n)\,
    \delta_{n+m,0}\,\eta^{\mu\nu},
    \qquad n,m\neq 0 ,
\label{tlessBOSFT9}
    \\
    \left\{
    c_{n},
    b_{m}
    \right\}
    &=
    \delta_{n+m,0}.
\label{tlessBOSFT11}
\end{align}
Thus the rescaled ghost oscillators obey the same canonical anticommutation
relations as the original ones, while the matter oscillators have been
normalized so that the dependence on the oscillator level is removed from the
commutator.

The vacuum is also scaled accordingly 
\begin{equation}		
	|\Omega\rangle=\sqrt{2\alpha^\prime}|\mathbf{\Omega}\rangle
\label{tlessBOSFT13}
\end{equation}
and this implies the inner product in \eqref{omegavacuuminnerproduct} now becomes
\begin{eqnarray}
	\langle\Omega;k|c_{0}|\Omega;k'\rangle
	=
	-(2\pi)^{26}\mathcal{N}_\Omega\,\delta^{26}(k+k')
	\qquad,\qquad
	\mathcal{N}_\Omega=2(\alpha^\prime)^2\mathcal{N}_{\mathbf{\Omega}}
\label{tlessBOSFT15}
\end{eqnarray}
We use only the scaled (unbolded) oscillators beyond this point for our computations. We keep the rescaled normalization $\mathcal{N}_\Omega$ fixed as $\alpha'\to\infty$; equivalently, the string field is rescaled by $1/(\sqrt{2}\,\alpha')$ before the limit is taken, so that the tensionless action is finite.

\subsubsection{BRST operator with scaled oscillators}

With the above scaling understood, we now rewrite the BRST operator
\eqref{expandedBRSTOp} in terms of the scaled oscillator modes. In the tensionless limit, the subleading terms vanish and only the leading piece survives. Therefore
\begin{align}
	\lim_{\alpha'\to\infty}\QB
	=
	\tlQB
	&=
	\tlc{0}\ell_0
	+
	\sum_{n=1}^{\infty}
	\left[
	\tlc{-n}\ell_n
	+
	\tlc{n}\ell_{-n}
	-
	\tlb{0}\tlc{-n}\tlc{n}
	\right] .
	\label{TensionlessBRSTOp}
\end{align}
Here we have introduced
\begin{align}
	\ell_0 &\equiv k^2,
	&
	\ell_n &\equiv k\cdot\tla{}{n}.
\label{tlessBOSFT21}
\end{align}
The operator $\tlQB$ is the tensionless BRST operator. The full tensile
BRST operator is therefore a deformation of $\tlQB$ by terms suppressed by
powers of $1/\sqrt{\alpha'}$.

The useful commutators and anticommutators of $\tlQB$ with the non-zero
oscillator modes are,
\begin{align}
	\left\{\tlQB,\tlb{n}\right\}
	&=
	\ell_n
	+
	\operatorname{sign}(n)\, \tlb{0}\tlc{n},
	&
	\left[\tlQB,\tla{\mu}{n}\right]
	&=
	-\operatorname{sign}(n)k^\mu\tlc{n},
	&
	\left\{\tlQB,\tlc{n}\right\}
	&=0 .
	\label{AlgebraWithTensionlessBRSTOp}
\end{align}
For the zero modes, we obtain 
\begin{align}
	\left\{\tlQB,\tlb{0}\right\}
	&=
	\ell_0,
	&
	\left[\tlQB,\tla{\mu}{0}\right]
	&=0,
	&
	\left\{\tlQB,\tlc{0}\right\}
	&=
	-\sum_{n=1}^{\infty}\tlc{-n}\tlc{n}.
	\label{AlgebraWithTensionlessBRSTOpzero}
\end{align}
These relations will be used repeatedly in the following sections. A useful feature of the leading tensionless operator is that it is nilpotent $\tlQB^2=0$ without any restriction on the spacetime dimensions; this follows from the simple tensionless matter-Virasoro algebra
\begin{align}
 	[\ell_m,\ell_n]&=0\quad (m+n\neq 0),
	&
	[\ell_0,\ell_n]&=0,
	&
	[\ell_n,\ell_{-n}]&=\operatorname{sign}(n)\,\ell_0 ,
\label{tlessBOSFT23}
\end{align}
together with the ghost contribution
\begin{equation}
	-\tlb{0}\sum_{n=1}^{\infty}\tlc{-n}\tlc{n}.
\label{tlessBOSFT25}
\end{equation}
In particular, no Virasoro central term appears in this algebra. Therefore
$\tlQB^2=0$ holds without imposing any restriction on the spacetime
dimension \cite{Lizzi:1986nv, Bonelli:2003kh,Sagnotti:2003qa}.

\subsection{The Sagnotti-Tsulaia triplet}
Amongst other things, the paper \cite{Sagnotti:2003qa} analyzed states of the following form 
\begin{align}
|\Phi\rangle
&=
\frac{1}{s!}\,
\varphi_{\mu_1\cdots\mu_s}(k)\,
\fta{\mu_1}{-1}\cdots
\fta{\mu_s}{-1}
|\Omega\rangle
+
\frac{1}{(s-2)!}\,
D_{\mu_1\cdots\mu_{s-2}}(k)\,
\fta{\mu_1}{-1}\cdots
\fta{\mu_{s-2}}{-1}\,
\tlc{-1}\tlb{-1}
|\Omega\rangle 
\nonumber\\
&\quad+
\frac{\iimg}{(s-1)!}\,
C_{\mu_1\cdots\mu_{s-1}}(k)\,
\fta{\mu_1}{-1}\cdots
\fta{\mu_{s-1}}{-1}\,
\tlb{-1}\tlc{0}
|\Omega\rangle .
\label{tlessBOSFT31}
\end{align}
The corresponding gauge-transformation parameter is
\begin{equation}
|\Lambda\rangle
=
\frac{\iimg }{(s-1)!}\,
\xi_{\mu_1\mu_2\cdots\mu_{s-1}}(k)\,
\fta{\mu_1}{-1}\cdots
\fta{\mu_{s-1}}{-1}\,
\tlb{-1}
|\Omega\rangle .
\label{tlessBOSFT33}
\end{equation}
It is worth pointing out again that \cite{Sagnotti:2003qa} does not use the scaling in \eqref{tlessBOSFT7} and thus the expressions in that paper are in terms of bold matter oscillators. So, the tensionless limit of the free string field, for a totally symmetric rank-$s$ sector, produces a system called the \emph{(Sagnotti--Tsulaia) triplet system} \cite{Bengtsson:1986ys,Francia:2002pt,Sagnotti:2003qa}.
 The fields are
\begin{equation}
\varphi_{\mu_1\cdots\mu_s},
\qquad
C_{\mu_1\cdots\mu_{s-1}},
\qquad
D_{\mu_1\cdots\mu_{s-2}}.
\end{equation}
Here $\varphi$ is the rank-$s$ gauge field, while $C$ and $D$ are auxiliary fields inherited from the  BOSFT description. The gauge transformations of the fields are given by\footnote{In these three relations we use the convention of \cite{Sagnotti:2003qa}: $\partial\xi$ is the symmetrised gradient written as a sum of $s$ terms without normalisation factor; in the unit-weight convention used elsewhere in this paper the first relation reads $\delta\varphi_{\mu_1\cdots\mu_s}=s\,\partial_{(\mu_1}\xi_{\mu_2\cdots\mu_s)}$.}
\begin{align}
\delta\varphi = \partial\xi\quad,\quad 
\delta C = \Box\xi\quad,\quad 
\delta D = \partial\cdot\xi.
\end{align}
Here the gauge parameter $\xi$ is completely unconstrained. 

The Fronsdal action \cite{Fronsdal:1978rb} for arbitrary integer-spin massless particles is written in terms of a double-traceless symmetric field of rank $s$.  
\begin{eqnarray}
\varphi_{\mu_1\cdots\mu_s}=\varphi_{(\mu_1\cdots\mu_s)}
\qquad,\qquad
\eta^{\alpha_1\beta_1}\eta^{\alpha_2\beta_2}\varphi_{\alpha_1\beta_1\alpha_2\beta_2\mu_5\cdots\mu_s}=0
\end{eqnarray}
If one tries to write down the most general action with at most two derivatives which is invariant under following gauge transformation\footnote{Here symmetrization and antisymmetrization are taken with unit weight, that is $\partial_{(\mu_1}\xi_{\mu_2)}=\tfrac12\big(\partial_{\mu_1}\xi_{\mu_2}+\partial_{\mu_2}\xi_{\mu_1}\big)$.}
\begin{eqnarray}
	\delta\varphi_{\mu_1\cdots\mu_s}
=
\partial_{(\mu_1}\xi_{\mu_2\cdots\mu_s)}
\qquad,\qquad
\eta^{\alpha\beta}\xi_{\alpha\beta\mu_4\cdots\mu_s}=0
\end{eqnarray}
then one obtains the following Lagrangian density 
\begin{eqnarray}
\frac{1}{2}\,
	\varphi^{\mu_1\cdots\mu_s}
	\left(
	\Fr_{\mu_1\cdots\mu_s}
	-
	\frac{s(s-1)}{4}\,
	\eta_{(\mu_1\mu_2}\,
	\eta^{\alpha\beta}\,
	\Fr_{\mu_3\cdots\mu_s)\alpha\beta}
	\right)
\end{eqnarray}
where $\Fr_{\mu_1\cdots\mu_s}$ is called the Fronsdal tensor and it is given by 
\begin{equation}
	\Fr_{\mu_1\cdots\mu_s}
=
\Box \varphi_{\mu_1\cdots\mu_s}
-
s\,\partial_{(\mu_1}(\partial\cdot\varphi)_{\mu_2\cdots\mu_s)}
+
\frac{s(s-1)}{2}\,
\partial_{(\mu_1}\partial_{\mu_2}\varphi'_{\mu_3\cdots\mu_s)}.
\end{equation}
 Here $\prime$ denotes the trace of the field. $\Fr$ is the higher-spin analogue of the Maxwell operator for spin $1$ and the linearized Ricci operator for spin $2$. One can check that the Fronsdal tensor is gauge invariant. The Fronsdal formulation provides an off-shell description of one irreducible massless spin-$s$ field.  The Sagnotti--Tsulaia triplet system instead describes the reducible collection of Fronsdal fields with spins,
\begin{equation}
s,\quad s-2,\quad s-4,\quad \ldots .
\end{equation}

\subsubsection{Recursive decomposition of the spin-$s$ triplet}

The Sagnotti-Tsulaia triplet is a reducible gauge theory.  \textit{The trace sector of the Sagnotti--Tsulaia triplet is itself a lower-spin triplet.} The decomposition of the triplet into irreducible Fronsdal systems was checked explicitly up to spin 4 in \cite{Fotopoulos:2009iw}, where an ansatz for arbitrary spin was also proposed; in Sec.~\ref{sec:bonellicharges} we show, using the Bonelli trace generators, that the triplet action decomposes into Fronsdal actions for all spins.


Consider the totally symmetric spin-$s$ triplet
\begin{equation}
	\mathcal T_s
	=
	(\varphi_0,C_0,D_0)
	\equiv
	(\varphi^{(s)},C^{(s-1)},D^{(s-2)}) .
\end{equation}
From this triplet one can form the trace combination,
\begin{equation}
	W^{(s-2)}
	\equiv
	\varphi_1
	=
	\varphi_0'-2D_0 ,
\end{equation}
together with $
	C_1
	=
	C_0',
	D_1
	=
	D_0' $. 
These fields have precisely the field content of a spin-$(s-2)$ triplet:
\begin{equation}
	\mathcal T_{s-2}
	=
	(\varphi_1,C_1,D_1)
	=
	(W^{(s-2)},C',D') .
\end{equation}
Thus the trace sector of a spin-$s$ triplet has the same triplet structure,
but with the spin lowered by two. The construction can be iterated, producing
a chain of lower-spin triplets.

The complementary highest-spin block is obtained by subtracting the
metric-inserted lower-spin trace sector from $\varphi^{(s)}$. In component
notation this takes the schematic form
\begin{equation}
	h^{(s)}
	=
	\varphi^{(s)}
	-
	a_s\,\eta W^{(s-2)}
	+
	b_s\,\eta^2 W^{(s-2)\prime}
	-
	c_s\,\eta^2 D^{(s-2)\prime}
	+\cdots ,
\end{equation}
where the coefficients are fixed uniquely by the double-trace constraint $h^{(s)\prime\prime}=0$. This decomposition is derived in sec.~\ref{sec:bonellicharges}. Equivalently, $h^{(s)}$ is the double-traceless highest-spin component
remaining after the lower-spin trace triplet has been removed.

The auxiliary field in the highest-spin block is obtained in the same way from
$C^{(s-1)}$. Namely, one defines
\begin{equation}
	B^{(s-1)}
	=
	C^{(s-1)}
	-
	\alpha_s\,\eta C'^{(s-3)}
	+
	\beta_s\,\eta^2 C''^{(s-5)}
	-\cdots ,
\end{equation}
with coefficients chosen so that $
	B^{(s-1)\prime}=0 .$
The pair
\begin{equation}
	\mathcal B_s
	=
	(h^{(s)},B^{(s-1)})
\end{equation}
therefore defines the highest-spin Fronsdal block, while
\begin{equation}
	\mathcal T_{s-2}
	=
	(W^{(s-2)},C'^{(s-3)},D'^{(s-4)})
\end{equation}
is the lower-spin triplet.

With the above field redefinitions, the triplet Lagrangian separates into a
highest-spin Fronsdal block and a lower-spin triplet:
\begin{equation}
	\mathcal L_{\mathrm{triplet}}^{(s)}
	=
	\mathcal L_{\mathrm{Fronsdal}}^{(s)}
	[h^{(s)},B^{(s-1)}]
	+
	\mathcal L_{\mathrm{triplet}}^{(s-2)}
	[W^{(s-2)},C',D'] .
\end{equation}
This is the basic recursive decomposition of the Sagnotti--Tsulaia triplet. Our work gives a first-principles derivation of this decomposition from BOSFT (sec.~\ref{sec:bonellicharges}).

\subsubsection{Generalized triplets and Mixed-Symmetry states}
\label{subsec:sagnottiimpsecreview}

In the ordinary symmetric triplet, the authors of \cite{Sagnotti:2003qa} use a single oscillator family $\fta{\mu}{-1}$.  This gives totally symmetric fields such as $ \varphi_{\mu_1\cdots\mu_s}(p).$ In order to describe mixed-symmetry fields, they introduce several oscillator
families
\begin{equation}
\fta{\mu}{-i},
\qquad
i=1,\dots,r.
\end{equation}
Each oscillator family generates one group of symmetrized spacetime indices.
Thus a general tensor with $r$ symmetric index families is of the form
\begin{equation}
\varphi_{\mu_1^{(1)}\cdots \mu_{n_1}^{(1)};\,
\mu_1^{(2)}\cdots \mu_{n_2}^{(2)};\,
\cdots;\,
\mu_1^{(r)}\cdots \mu_{n_r}^{(r)}}(p).
\end{equation}
The semicolon separates different index families. The tensor is symmetric within each family separately, but has no symmetry under the exchange of indices belonging to different families. The corresponding Fock-space state is
\begin{equation}
|\varphi\rangle
=
\frac{1}{\sqrt{n_1!\,n_2!\cdots n_r!}}\,
\varphi_{\mu_1^{(1)}\cdots \mu_{n_1}^{(1)};\,
\mu_1^{(2)}\cdots \mu_{n_2}^{(2)};\,
\cdots;\,
\mu_1^{(r)}\cdots \mu_{n_r}^{(r)}}(p)
\prod_{i=1}^{r}
\left(
\fta{\mu_1^{(i)}}{-i}\cdots
\fta{\mu_{n_i}^{(i)}}{-i}
\right)
|\Omega\rangle .
\end{equation}
For one oscillator family, the triplet contains three fields,
$\varphi,C,D$. For several oscillator families, the authors constructed the BRST complex, the gauge transformations and the gauge for gauge transformations; this system is highly reducible.

Our work refines sec.~2.4 of \cite{Sagnotti:2003qa}: we give a principle for constructing the blocks and carry it out for the completely symmetric and antisymmetric shapes.

%
%

\subsection{Massless actions from Extended SFT}

A closely related construction was developed by Asano and Kato in \cite{Asano:2013rka}.  Instead of decomposing the state space of a single
bosonic open string, they introduce an \emph{extended string field theory} whose
state space is built from an $n$-fold tensor product
\begin{equation}
	\mathcal H_n
	=
	\mathcal H^{(1)}\otimes\cdots\otimes\mathcal H^{(n)},
\end{equation}
with suitable level-matching and $b_0$-matching conditions defining a
restricted space $\mathcal H'_n$.  The corresponding BRST operator is obtained
from the sum of the BRST operators acting on the individual factors\footnote{In our notation $\QB$ denotes the tensile BRST operator.},
\begin{equation}
	Q_n=\sum_{i=1}^{n}Q^{(i)},
\end{equation}
and the free action takes the string field theoretic form
\begin{equation}
	S_n=-\frac12\langle\Phi_n,Q_n\Phi_n\rangle \qquad\text{(in the conventions of \cite{Asano:2013rka})}.
\end{equation}
At the massless level, the state
\begin{equation}
	\alpha_{-1}^{\mu_1(1)}
	\alpha_{-1}^{\mu_2(2)}
	\cdots
	\alpha_{-1}^{\mu_n(n)}
	\ket{0}
\end{equation}
carries a general rank-$n$ tensor $A_{\mu_1\ldots\mu_n}$.  
Since the Lorentz indices are associated with $n$ distinct copies of the open string
Hilbert space, permutations of the copy labels act on the matter and ghost
oscillators of each copy together, and Young projectors in these labels
decompose the string field according to permutation symmetry; for example,
the symmetric basis of \cite{Asano:2013rka} contains the graded ghost
combinations $c^{(i)}b^{(j)}-b^{(i)}c^{(j)}$. In this way Asano and Kato systematically
extract quadratic gauge-invariant actions for totally symmetric,
antisymmetric, and mixed-symmetry tensor fields. 

This construction, however, does not solve the decomposition problem addressed
here.  First, the Young decomposition is performed in the enlarged space
$\mathcal H_n$, rather than being derived as an intrinsic decomposition of
the state space of a \emph{single} tensionless open string.  In particular,
\begin{equation}
	\mathcal H_n
	\neq
	\mathcal H_{\rm BOSFT},
	\qquad n>1,
\end{equation}
and the different tensor indices are distinguished by assigning them to
different string copies.  

Moreover, the technical aspect of our work is significantly different from \cite{Asano:2013rka}; we will discuss that in the conclusions.


\section{Tensionless YT multiplets}
\label{sec:tensionlesssftmultiplet}

The BRST operator takes a much simpler form in the tensionless limit (see \eqref{TensionlessBRSTOp}). In the full tensile theory, the different eigenspaces of $\levelno$ do not mix under the action of the BRST operator.
\begin{eqnarray}
	\mathcal{H} \;=\;
    \displaystyle\bigoplus_{N\in\mathbb{N}_0} 
    \levelnvectorspace{N}
\qquad,\qquad
\levelnvectorspace{N}
=
\Big\{
\ket{\Phi}\in\mathcal{H}
\,\bigm|\,
\levelno\ket{\Phi}=N\ket{\Phi}
\Big\}.    
\label{ytmultipleteqn0}
\end{eqnarray}
$\mathcal{H}$ is the whole BOSFT vector space. $ \levelnvectorspace{N}$ contains all the states with level number $N$ and we call it {\bf Level-$N$ vector space}.  

The tensionless limit reveals a stronger structure: the simplified BRST operator $\tlQB$ commutes with additional operators \cite{Bonelli:2003kh}. These extra operators refine the usual level decomposition and allow the BOSFT vector space, at a fixed oscillator level, to split into smaller sectors which are individually preserved by $\tlQB$. The same refinement applies to the full tower of gauge parameters. We will describe the details of decomposition in this section. It will be done in two steps: 
\begin{enumerate}
	\item partition-labeled subspace $\mathcal{H}_{N, {\bf p}}$
	\item YT multiplets $\mathcal{H}_{N, {\bf p},\lambda}$

\end{enumerate}

\subsection{Partition-labeled subspace}
In the tensionless limit, the free string field action is
\begin{align}
	\mathcal{S}_{\text{free}}
	&=
	\frac{1}{2}
	\bra{\Psi}\tlQB\ket{\Psi}.
\label{ytmultipleteqn1}
\end{align}
The corresponding reducible tower of gauge transformations is
\begin{align}
	\delta\ket{\Psi}
	&=
	\tlQB\ket{\Lambda}^{(0)},
	&
	\delta\ket{\Lambda}^{(0)}
	&=
	\tlQB\ket{\Lambda}^{(-1)},
	&
	\delta\ket{\Lambda}^{(-1)}
	&=
	\tlQB\ket{\Lambda}^{(-2)},
	&
	\dots .
\label{ytmultipleteqn3}
\end{align}
Here $\ket{\Psi}$ has ghost number $1$, while
$\ket{\Lambda}^{(i)}$ has ghost number $i$. Thus the single operator $\tlQB$ determines both the free
equations of motion and the entire reducible gauge structure.

Our aim is to choose a basis of the BOSFT state space $\mathcal{H}$ in which the action of $\tlQB$ decomposes into mutually disjoint sectors. This can be achieved by finding self-adjoint operators \cite{Bonelli:2003kh} which commute with $\tlQB$. Since their eigenvalues
are preserved under the action of $\tlQB$, these eigenvalues can be used to
label sectors which do not mix under BRST transformations.

For each positive integer $n>0$, consider the combined number operator for all oscillators with mode number $n$
\begin{align}
	h_{nn}
	&\equiv
	\tla{}{-n}\cdot\tla{}{n}
	+
	\tlb{-n}\tlc{n}
	+
	\tlc{-n}\tlb{n},
	&
	h_{nn}^{\dagger}
	&=
	h_{nn}.
\label{ytmultipleteqn5}
\end{align}
A direct computation gives
\begin{align}
	\left[
	h_{n^\prime n^\prime},h_{nn}
	\right]=0\qquad,\qquad	\left[
	\tlQB,h_{nn}
	\right]
	&=0,
	\qquad n^\prime, n>0 .
\label{ytmultipleteqn9}
\end{align}
Thus the tensionless theory contains infinitely many commuting self-adjoint
operators with ghost number zero. In fact, $h_{nn}$ is only the diagonal part of a larger algebra of
operators commuting with $\tlQB$, as discussed in
\cite{Bonelli:2003kh}. We will return to this larger symmetry algebra in sec \ref{sec:bonellicharges}.

The important point for the present discussion is that the eigenvalue of each
$h_{nn}$ is invariant under the action of $\tlQB$. Therefore, if a string
field belongs to a sector with fixed eigenvalues of all the $h_{nn}$'s, then
its BRST variation belongs to the same sector.  

{
For future reference, we introduce a compact notation for the oscillators of mode number $n$:
\begin{align}
	\mathbb{U}^I_{n}
	&\equiv
	\left(
	\alpha_{-n}^{\mu},\, b_{-n}, \, c_{-n}
	\right),
	\qquad n\geq 1 .
\label{ytmultipleteqn11}
\end{align}
The three entries of $\mathbb{U}_{n}$ are understood as
\begin{align}
	\mathbb{U}_{n}^{\bar 1}
	&\equiv
	b_{-n},
	&
	\mathbb{U}_{n}^{\mu}
	&\equiv
	\alpha_{-n}^{\mu},
	&
	\mathbb{U}_{n}^{\bar 2}
	&\equiv
	c_{-n}.
\label{ytmultipleteqn13}
\end{align}
The eigenvalue of $h_{nn}$ counts the number of oscillators with mode number $n$; for example $h_{11}$ counts the number of oscillators with mode number $1$ and it commutes with any oscillator which does not have a mode number $1$. 

Consider all states with $\levelno=4$. The level has the partitions $1+1+1+1$, $1+1+2$, $1+3$, $4$, $2+2$.  All these states can also be arranged in terms of eigenvalues of $(h_{11},h_{22},h_{33},h_{44})$. The states are denoted by $(4,0,0,0)$, $(2,1,0,0)$, $(1,0,1,0)$, $(0,0,0,1)$ and $(0,2,0,0)$ respectively.

Thus, \eqref{ytmultipleteqn9} implies that the tensionless BRST operator $\tlQB$ does not mix states belonging to different partitions. This refines the fact that the tensionless BRST operators do not mix states of different levels.

In the tensionless limit, {\it not only the total oscillator level is
preserved, but any partition of level number is also preserved}.

We organise general states $\Psi$ of the BOSFT state space by the eigenvalues of
\begin{eqnarray}
	(h_{11},h_{22},\cdots )
\label{ytmultipleteqn15}
\end{eqnarray} 
More explicitly, let
\begin{equation}
	h_{nn}\ket{\Phi}
	=
	o_n\ket{\Phi},
	\qquad n>0,
\label{ytmultipleteqn17}
\end{equation}
where only finitely many $o_n$'s are non-zero. The $(h_{11},h_{22},\cdots )$ eigenvalues are given by 
\begin{equation}
	\mathbf{o}
	=
	(o_1,o_2,o_3,\dots)
\label{ytmultipleteqn21}
\end{equation}
In the future we will 
call this the {\bf occupation pattern} of the state. This information is equivalent to knowing the partition of the level number into mode numbers; for the occupation pattern \eqref{ytmultipleteqn21} the partition is
\begin{eqnarray}
	\mathbf{p}
=
\bigl(
\underbrace{1,\ldots,1}_{o_1\text{ times}},
\underbrace{2,\ldots,2}_{o_2\text{ times}},
\underbrace{3,\ldots,3}_{o_3\text{ times}},
\ldots
\bigr).
\label{ytmultipleteqn23}
\end{eqnarray} 
We call it {\bf partition data}. The total oscillator level associated with the occupation pattern is
\begin{equation}
	\levelno
	=
	\sum_{n=1}^{\infty} n\,o_n  = \sum_i{p_i}
\label{ytmultipleteqn25}
\end{equation}
The usual level decomposition is refined into a decomposition by occupation pattern (or partition data), and each such sector forms an independent tensionless BV complex. This gives a top-down principle for constructing smaller subsectors of string field states which do not mix under the BRST action. 

This motivates the following definition:
\begin{quote}
	\it
	Fix an oscillator level $\levelno$. A {\bf partition-labeled subspace} is the	subspace of the full string-field complex, including fields and all
	reducible gauge parameters, on which all the commuting operators
	$h_{nn}$, $n>0$, have fixed eigenvalues.
\end{quote}
For a given {\bf occupation pattern}
\begin{equation}
	\mathbf{o}
	=
	(o_1,o_2,o_3,\dots)
\label{ytmultipleteqn27}
\end{equation}
The {\it partition-labeled subspace} is given by
\begin{equation}
\mathcal{H}_{N, \mathbf{p}}
=
\Big\{
\ket{\Phi}\in\levelnvectorspace{N}
\,\bigm|\,
h_{nn}\ket{\Phi}=o_n\ket{\Phi}
\quad \text{for all } n>0
\Big\}.
\label{ytmultipleteqn29}
\end{equation}
Here $\mathbf{p}$ is the partition data of the occupation pattern $\mathbf{o}$.
Since $\tlQB$ commutes with $h_{nn}$, the BRST operator preserves each such subspace:
\begin{equation}
	\tlQB\,\mathcal{H}_{N, \mathbf{p}}
	\subset
	\mathcal{H}_{N, \mathbf{p}} .
\label{ytmultipleteqn31}
\end{equation}
Thus the tensionless BRST complex decomposes into independent sectors,
\begin{equation}
	\levelnvectorspace{N}
	=
	\bigoplus_{\mathbf{p}}
	\mathcal{H}_{N, \mathbf{p}},
	\qquad
	\tlQB
	=
	\bigoplus_{\mathbf{p}}
	\tlQB\Big|_{\mathcal{H}_{N, \mathbf{p}}}.
\label{ytmultipleteqn33}
\end{equation}
Each $\mathcal{H}_{N, \mathbf{p}}$ contains not only the ghost number one string field components, but also the gauge parameters and gauge parameters for the gauge parameters with the same occupation pattern $\mathbf{p}$. Let $\mathcal{H}_{N, \mathbf p}^{(g)}$ denote the ghost number $g$ subspace of the fixed $\mathbf p$-sector. Then each $\mathcal{H}_{N, \mathbf{p}}$ forms a closed BV complex by itself:
\begin{equation}
	\cdots
	\xrightarrow{\;\tlQB\;}
	\mathcal{H}_{N, \mathbf{p}}^{(-1)}
	\xrightarrow{\;\tlQB\;}
	\mathcal{H}_{N, \mathbf{p}}^{(0)}
	\xrightarrow{\;\tlQB\;}
	\mathcal{H}_{N, \mathbf{p}}^{(1)}
	\xrightarrow{\;\tlQB\;}
	\mathcal{H}_{N, \mathbf{p}}^{(2)}
	\xrightarrow{\;\tlQB\;}
	\cdots .
\label{ytmultipleteqn35}
\end{equation}
Furthermore, two different partition-labeled subspaces are mutually BPZ-orthogonal and thus the free action and the full reducible tower of gauge
transformations split into a direct sum of partition-labeled subspaces.
}
 
\subsubsection{An example}

We have already introduced $\mathbb{U}_{n}$ in \eqref{ytmultipleteqn11}. A general open string state is built by taking tensor products of these oscillator blocks, with or without an additional insertion of $c_0$. In this
notation we may write schematically
\begin{align}
	\ket{\text{string state}}
	&\in
	\left(
	\bigotimes_i \mathbb{U}_{n_i}
	\right)\ket{\Omega}
	\oplus
	\left(
	\bigotimes_j \mathbb{U}_{n_j}
	\right)c_0\ket{\Omega}
\label{ytmultipleteqn51}
\end{align}
The partition data of such a state is the set of positive integers
$\{n_i\}$, or equivalently the collection of eigenvalues of the operators
$h_{nn}$. 

As an example, consider the partition data
\begin{equation}
	\{1,1, 2\}.
\label{ytmultipleteqn53}
\end{equation}
or, equivalently, the occupation pattern $(2,1)$. This corresponds to total oscillator level
\begin{equation}
	N=2\times 1+1\times 2=4.
\label{ytmultipleteqn55}
\end{equation}
The corresponding partition labeled subspace is built from one oscillator of mode number $2$
and two oscillators of mode number $1$, together with possible insertions of
$c_0$. The states of this sector with ghost numbers $-1$, $0$ and $1$ are:
\begin{itemize}
	\item Ghost number $-1$:
	\begin{align}
		b_{-2}b_{-1}\alpha_{-1}^{\mu}\ket{\Omega}.
\label{ytmultipleteqn57}
	\end{align}

	\item Ghost number $0$:
	\begin{align}
		b_{-2}b_{-1}c_{-1}\ket{\Omega},
		\qquad
		b_{-2}b_{-1}\alpha_{-1}^{\mu}c_0\ket{\Omega},
		\qquad
		\alpha_{-2}^{\mu_1}\alpha_{-1}^{\mu_2}b_{-	1}\ket{\Omega},
		\qquad
		\alpha_{-1}^{\mu_1}\alpha_{-1}^{\mu_2}b_{-	2}\ket{\Omega}.
\label{ytmultipleteqn59}
	\end{align}

	\item Ghost number $1$:
	\begin{align}
		&b_{-2}b_{-1}c_{-1}c_0\ket{\Omega},
		\qquad
		\alpha_{-2}^{\mu}b_{-1}c_{-1}\ket{\Omega},
		\qquad
		c_{-2}b_{-1}\alpha_{-1}^{\mu}\ket{\Omega},
		\nonumber\\
		&b_{-2}\alpha_{-1}^{\mu}c_{-1}\ket{\Omega},
		\qquad
		\alpha_{-2}^{\mu_1}\alpha_{-1}^{\mu_2}b_{-1}c_0\ket{\Omega},
		\qquad
		b_{-2}\alpha_{-1}^{\mu_1}\alpha_{-1}^{\mu_2}c_0\ket{\Omega},
		\nonumber\\
		&\alpha_{-2}^{\mu_1}\alpha_{-1}^{\mu_2}\alpha_{-1}^{\mu_3}
		\ket{\Omega}.
\label{ytmultipleteqn61}
	\end{align}
\end{itemize}
The remaining states, at ghost numbers $2$, $3$ and $4$, are the BPZ partners of those listed above. All these states have the same occupation pattern $(2,1)$. Therefore
they have the same eigenvalues of the commuting number operators for each mode $h_{nn}$:
one unit of occupation at $n=2$ and two units of occupation at $n=1$. Since
$\tlQB$ preserves these eigenvalues, its action cannot take these states to
states with a different occupation pattern. Hence they form one closed
tensionless BV complex.

This partition-labelled subspace is not yet the smallest subspace closed under $\tlQB$. Within a fixed occupation pattern, one can further decompose the tensor product by applying graded symmetrization and antisymmetrization. This produces smaller sectors,
analogous to the decomposition of ordinary tensors into Young-tableau
components, but now with the $\mathbb{Z}_2$-grading of the oscillators taken
into account.

\subsection{YT multiplet (graded Young tableaux)}

The partition-labeled subspaces defined by the conserved operators $h_{nn}$ give a natural decomposition of the tensionless string field, but they do not yet give the finest possible decomposition. They fix the occupation pattern, namely how the total oscillator level is distributed among the different mode numbers, which can be decomposed further. To elaborate, consider the states of a partition-labelled subspace, eq.~\eqref{ytmultipleteqn51}. We ignore the $c_0$ sector for the moment; the same discussion applies to it: 
\begin{align}
	\left(
	\bigotimes_i \mathbb{U}^{I_i}_{n_i}
	\right)\ket{\Omega}
\label{ytmultipleteqn52}
\end{align}
the indices are explained in \eqref{ytmultipleteqn11} and in \eqref{ytmultipleteqn13}. The expression makes it clear that partition-labeled subspace is obtained from action of tensor product of (operator)-vector spaces. In fact, it is the tensor product of super vector spaces. 

Given an ordinary vector space $\mathbb{V}$, the symmetric group $S_n$ acts naturally on the tensor power $\mathbb{V}^{\otimes n}$ by permuting its tensor factors. This action allows us to decompose $\mathbb{V}^{\otimes n}$ using the representation theory of $S_n$. For example, a rank-$\spin$ tensor can be decomposed into symmetric, antisymmetric, and mixed-symmetry pieces by applying Young projectors. In the present case the building blocks are not purely bosonic: the matter oscillators $\alpha_{-n}^{\mu}$ are bosonic, while the ghost oscillators $b_{-n}$ and $c_{-n}$ are fermionic. Therefore the relevant decomposition is not by ordinary Young tableaux, but by $\mathbb{Z}_2$-graded Young tableaux.

These graded Young-tableau components provide a finer decomposition of the
tensionless BV complex. For future reference, we will refer to these refined
blocks as the (graded) {\bf YT multiplet}s.

\subsubsection{Why are ordinary Young tableaux not enough? Why do we need graded Young tableaux?}
\label{gradedYTworks}

We now explain why the partition-labeled subspace described above can be further decomposed
using graded Young tableaux. The basic observation is that, in the tensionless
limit, the BRST operator acts on each oscillator in the same way, independently of where the oscillator appears. From \eqref{AlgebraWithTensionlessBRSTOp}, we can see that  
\begin{align}
	\left\{\tlQB,\tlb{n}\right\}
	&=
	\ell_n
	+
	\operatorname{sign}(n)\, \tlb{0}\tlc{n},
	&
	\left[\tlQB,\tla{\mu}{n}\right]
	&=
	-\operatorname{sign}(n)k^\mu\tlc{n},
	&
	\left\{\tlQB,\tlc{n}\right\}
	&=0 .
\end{align}
the (anti)commutators depend only on the sign of the mode number; for mode numbers of the same sign they do not depend on the mode number at all. As a result, it commutes with graded permutations of oscillator mode number.

\paragraph{Graded transposition}

Let $\sigma_{i\, i+1}$ denote the graded transposition which exchanges the
oscillator sitting in the $i$-th slot with the oscillator sitting in the
$i+1$-th slot. 
\begin{eqnarray}
	\sigma_{i\,i+1} \left(\mathbb{U}_{n_i}^{I_i}\otimes \mathbb{U}_{n_{i+1}}^{I_{i+1}}\right)
	=(-1)^{|I_i||I_{i+1}|} \mathbb{U}_{n_{i}}^{I_{i+1}}\otimes \mathbb{U}_{n_{i+1}}^{I_i}
\end{eqnarray}
The factor $(-1)^{|I_i||I_{i+1}|}$ is known as the Koszul sign. The transposition exchanges the flavour labels $I_i$ and $I_{i+1}$; the mode labels stay attached to the slots. The exchange includes the Koszul sign appropriate to the
$\mathbb{Z}_2$-grading: the matter oscillators $\tla{\mu}{-n}$ are even,
while the ghost oscillators $\tlb{-n}$ and $\tlc{-n}$ are odd. Using the permutation of consecutive elements, permutation of any two elements can be generated. Then, for
any string field state $\ket{\Psi}\in\mathcal{H}$, action of $\tlQB$  is invariant under graded permutations of the oscillator slots.

Let us now verify the commutation relation. Consider a general state of the form with a total of $N$ oscillator modes acting on $\ket{\Omega}$,
\begin{align}
	\ket{\Psi}&=u_1\dots u_{i}\dots u_{j}\dots u_{N}\ket{\Omega},
\end{align}
where $u_a\in\mathbb U_{n_a}$ is the oscillator insertion in the $a$-th slot. The tensionless BRST operator acts on this above state in the following manner,
\begin{align}
	\tlQB \ket{\Psi}&=\dots + \left(-1\right)^{|u_1\dots u_{i-1}|}\, u_1\dots [\tlQB, u_{i}\}\dots u_{j}\dots u_{N}\ket{\Omega} + \dots \nonumber\\
	&\phantom{=}  + \left(-1\right)^{|u_1\dots u_{j-1}|}\, u_1\dots  u_i\dots [\tlQB, u_{j}\} \dots u_{N}\ket{\Omega} + \dots \nonumber\\
	&\phantom{=} + \left(-1\right)^{|u_1\dots u_{N}|}\, u_1\dots u_{N}\,\tlQB\ket{\Omega} 
\end{align}
where $[\tlQB,u_a\}$ is the graded commutator, $|u_a|\in\{0,1\}$ denotes the $\mathbb{Z}_2$-degree of $u_a$, and $|\tlQB|=1$. From \eqref{AlgebraWithTensionlessBRSTOp}, for $m>0$,
\begin{align}
	[\tlQB,\alpha^\mu_{-m}]&=k^\mu c_{-m},
	&
	\{\tlQB,b_{-m}\}&=\ell_{-m}-b_0\,c_{-m},
	&
	\{\tlQB,c_{-m}\}&=0,
	&
	\tlQB\ket{\Omega}&=c_0\,k^2\ket{\Omega}.
\end{align}
Thus $\tlQB$ maps an oscillator of $\mathbb U_m$ to oscillators of the same $\mathbb U_m$, possibly times $b_0$, with coefficients independent of $m$; this is where the rescaling \eqref{tlessBOSFT5}--\eqref{tlessBOSFT7} is needed. The zero modes $b_0$ and $c_0$ occupy no slot: pulling $b_0$ to the left cancels the sign $(-1)^{|u_1\dots u_{a-1}|}$, and the last term carries a sign that depends only on the total degree, which $\sigma_{ij}$ does not change. If we
now apply the graded transposition $\sigma_{ij}$, the same Koszul signs are
produced when we first transpose the two slots and then act with $\tlQB$.
Therefore
\begin{align}
	\sigma_{ij}\tlQB\ket{\Psi}
	&=
	\tlQB\sigma_{ij}\ket{\Psi}.
\end{align}
Hence
\begin{align}
	\left[
	\tlQB,\sigma_{ij}
	\right]\ket{\Psi}
	&=0 .
\end{align}
This shows that the BRST operator preserves the graded symmetry type of the
oscillator tensor product. Consequently, each graded Young tableau component
forms an invariant subspace under the action of $\tlQB$. In this sense,
graded Young tableaux provide a natural refinement of the occupation pattern
multiplets.

\paragraph{Example: two odd oscillators.}
As another simple illustration, consider the state
\begin{align}
	\ket{\Psi}
	&=
	\tlb{-n}\tlb{-m}\ket{\Omega}.
\end{align}
Both oscillators are odd.  Acting with $\tlQB$, we obtain
\begin{align}
	\tlQB\ket{\Psi}
	&=
	\ell_{-n}\tlb{-m}\ket{\Omega}
	-
	\tlb{-n}\ell_{-m}\ket{\Omega}
	+
	\tlc{0} \ell_0 \tlb{-n}\tlb{-m}\ket{\Omega}
\end{align}
Now apply the graded transposition $\sigma_{12}$, which exchanges the two
oscillator slots.  Since both slots are odd,
\begin{align}
	\sigma_{12}\left(\tlb{-n}\tlb{-m}\right)
	&=
	-\tlb{-n}\tlb{-m}.
\end{align}
Therefore
\begin{align}
	\sigma_{12}\tlQB\ket{\Psi}
	&=
	-\ell_{-n}\tlb{-m}\ket{\Omega}
	+
	\tlb{-n}\ell_{-m}\ket{\Omega}
	-
	\tlc{0} \ell_0 \tlb{-n}\tlb{-m}\ket{\Omega}
\end{align}
On the other hand, if we first apply the graded transposition, then with $\tlQB$ gives
\begin{align}
	\tlQB\sigma_{12}\ket{\Psi}
	&=
	-\ell_{-n}\tlb{-m}\ket{\Omega}
	+
	\tlb{-n}\ell_{-m}\ket{\Omega}
	-
	\tlc{0} \ell_0 \tlb{-n}\tlb{-m}\ket{\Omega}
	.
\end{align}
Equivalently, after putting the odd factors in the same canonical order, this
is precisely the graded-transposed expression above.  Hence
\begin{align}
	\sigma_{12}\tlQB\ket{\Psi}
	&=
	\tlQB\sigma_{12}\ket{\Psi}
	= - \tlQB \ket{\Psi}.
\end{align}
Thus $\tlQB$ commutes with the graded permutation
$\sigma_{12}$.  By contrast, an ordinary ungraded transposition would miss
this fermionic sign.  It would exchange the two slots without the factor
$(-1)^{|\tlb\,||\tlb\,|}=-1$, and therefore would not commute with
$\tlQB$.  This is precisely why the relevant symmetry of the tensionless
BV complex is graded permutation symmetry rather than ordinary permutation
symmetry.

\subsubsection{How do we generate the YT multiplets?}
\label{subsec:repeatedlabels}


We now describe an algorithmic way of generating YT multiplets without doing a separate BRST computation at each level. The input data are:
\begin{enumerate}
	\item a partition
	\begin{equation}
		\mathbf{p}
		=
		\{n_1,n_2,\dots,n_{\spin}\},
	\end{equation}
	where the $n_i$'s denote the oscillator mode labels appearing in the
	state; and

	\item a Young diagram $\lambda$ with $\spin$ boxes; here $\lambda$ is a partition of $\spin$.
\end{enumerate}
Each box of $\lambda$ is filled by one oscillator mode label $n_i$. Thus the pair $
	\left(
	\mathbf{p},\lambda
	\right)$
specifies both the occupation pattern and the graded symmetry type of the
state.

The invariant multiplet associated with $(\mathbf{p},\lambda)$ is obtained
by taking all string field components, at all relevant ghost numbers, whose
oscillator mode numbers have the same partition $\mathbf{p}$ and transform
with the same Young diagram $\lambda$.

Because $\tlQB$ commutes both with  $h_{nn}$
and with the graded permutation operators, it preserves the data
\begin{equation}
	\left(
	\mathbf{p},\lambda
	\right).
\end{equation}
Therefore, under the BRST action, a component of ghost number $g$ and graded
Young type $\lambda$ is mapped only to components of ghost number $g+1$ with the
same occupation pattern and the same graded Young type:
\begin{equation}
	\tlQB:
	\mathcal{H}^{(g)}_{N,\mathbf{p},\lambda}
	\longrightarrow
	\mathcal{H}^{(g+1)}_{N,\mathbf{p},\lambda}.
\end{equation}
Thus $(N,\mathbf{p},\lambda)$ defines a closed BV subcomplex,
\begin{equation}
	\cdots
	\xrightarrow{\;\tlQB\;}
	\mathcal{H}^{(g-1)}_{N,\mathbf{p},\lambda}
	\xrightarrow{\;\tlQB\;}
	\mathcal{H}^{(g)}_{N,\mathbf{p},\lambda}
	\xrightarrow{\;\tlQB\;}
	\mathcal{H}^{(g+1)}_{N,\mathbf{p},\lambda}
	\xrightarrow{\;\tlQB\;}
	\cdots .
\end{equation}
We call this closed subcomplex a tensionless string field YT multiplet. Equivalently, each partition-labelled subspace decomposes as
\begin{equation}
	\mathcal{H}_{N,\mathbf{p}}
	=
	\bigoplus_{\lambda\vdash \textrm{Length}({\bf p})}
	\mathcal{H}_{N,\mathbf{p},\lambda} .
\end{equation}
In the present work we will mostly focus on the simplest choices of $\lambda$:
the graded-symmetric and graded-antisymmetric Young
diagrams. These give what we will call the symmetric and antisymmetric
multiplets, respectively. 

When $\mathbf p$ contains repeated labels, the graded permutations act on the abstract tensor product of the $\mathbb U_{n_i}$, before the oscillators act on $\ket{\Omega}$. Since oscillators with equal labels are automatically graded-symmetric, some shapes $\lambda$ then do not occur: the completely symmetric shape occurs once for every $\mathbf p$, while the completely antisymmetric shape occurs once if all labels are distinct and not at all otherwise. Mixed-symmetry multiplets are constructed in the same way, with more general Young diagrams and their graded projectors; a mixed shape can occur in several isomorphic copies, each invariant under $\tlQB$, whose multiplicities follow from super Howe duality \cite{Howe:1989nad,Berele:1987yi,Cheng2000HoweDF} and are discussed in \cite{bhowmick2026aaa}.



\section{Symmetric YT multiplet}
\label{sec:completelysymmetric}

In this section, we discuss states of BOSFT, which form symmetric YT multiplets. 
\begin{equation}
	\ket{\text{string state}}_{\rm sym}
	\in	\sym\left(
		\bigotimes_{i} \mathbb{U}_{n_i}
	\right)\ket{\Omega}
	\;\oplus\;
	\sym\left(
		\bigotimes_{j} \mathbb{U}_{n_j}
	\right)c_0\ket{\Omega} 
\label{symmetricYTstate1}	
\end{equation}
Here $\sym$ denotes the graded-symmetric tensor product.

In this sector {\it the worldsheet ghost number $\gh_W$ grading is highly restrictive due to graded symmetrization}.  Since the $b$ and $c$ oscillators are fermionic, a completely symmetric row can contain at most one $b$ oscillator and at most one $c$ oscillator; otherwise the graded-symmetric product vanishes.  Thus the ghost content of a completely symmetric state is bounded.  In particular, the lowest non-vanishing state in this sector contains a single $b$ oscillator and therefore has worldsheet ghost number zero, while the highest one contains one $c$ oscillator together with $c_0$ and has worldsheet ghost number three.  Thus the completely symmetric multiplet has support only in ghost numbers
\begin{equation}
\gh_W\qquad:\qquad\qquad\qquad	0,\qquad 1,\qquad 2,\qquad 3 .
\end{equation}
The states analyzed by Sagnotti and Tsulaia in \cite{Sagnotti:2003qa} are a very special case of the states written above, in which all matter oscillators carry the same mode number, $n_i=1$. We have compared with their work in \cref{subsec:stcomparison}

We introduce a compact notation for symmetric YT multiplet states.  The general state with $\spin-N_b-N_c$ matter oscillators, $N_b$ insertions of the $b$ ghost, and $N_c$ insertions of the $c$ ghost (and without a $c_0$ insertion) is denoted by
\begin{equation}
	\symketOmega{\spin-N_b-N_c}{N_b}{N_c}{\mu}
	\equiv
	\sym\!\left[
		\prod_{i=1}^{\spin-N_b-N_c}
		\alpha^{\mu_i}_{-n_i}
		\prod_{j=\spin-N_b-N_c+1}^{\spin-N_c}
		b_{-n_j}
		\prod_{\ell=\spin-N_c+1}^{\spin}
		c_{-n_\ell}
	\right]\ket{\Omega}.
	\label{sym-general-ket}
\end{equation}
Equivalently, this state is represented schematically by the one-row graded tableau
\begin{equation}
	\symketOmega{\spin-N_b-N_c}{N_b}{N_c}{\mu}
	\sim
	\ytableausetup{boxsize=2.4em}
	\begin{tikzpicture}[baseline=(T.base)]
		
		\node[inner sep=0pt,outer sep=0pt] (T) {$
			\vcenter{
				\hbox{
					\ytableaushort{
						{\alpha}
						{\cdots}
						{\alpha}
						{b}
						{\cdots}
						{b}
						{c}
						{\cdots}
						{c}
					}
				}
			}
			$};
		
		\coordinate (A) at (T.south west);
		\coordinate (B) at ($(T.south west)!1/3!(T.south east)$);
		\coordinate (C) at ($(T.south west)!2/3!(T.south east)$);
		\coordinate (D) at (T.south east);
		
		\draw[
		decorate,
		line width=0.9pt,
		decoration={
			brace,
			mirror,
			amplitude=5pt
		}
		]
		([yshift=-2pt]A)
		--
		([yshift=-2pt]B)
		node[midway,below=7pt] {$\spin-N_b-N_c$};
		
		\draw[
		decorate,
		line width=0.9pt,
		decoration={
			brace,
			mirror,
			amplitude=5pt
		}
		]
		([yshift=-2pt]B)
		--
		([yshift=-2pt]C)
		node[midway,below=7pt] {$N_b$};
		
		\draw[
		decorate,
		line width=0.9pt,
		decoration={
			brace,
			mirror,
			amplitude=5pt
		}
		]
		([yshift=-2pt]C)
		--
		([yshift=-2pt]D)
		node[midway,below=7pt] {$N_c$};
		
	\end{tikzpicture}\ket{\Omega}
\end{equation}
Similarly, we denote the corresponding state with an additional $c_0$ insertion by
\begin{equation}
	\symketcOmega{\spin-N_b-N_c}{N_b}{N_c}{\mu}
	\sim
\ytableausetup{boxsize=2.4em}
\begin{tikzpicture}[baseline=(T.base)]
	
	\node[inner sep=0pt,outer sep=0pt] (T) {$
		\vcenter{
			\hbox{
				\ytableaushort{
					{\alpha}
					{\cdots}
					{\alpha}
					{b}
					{\cdots}
					{b}
					{c}
					{\cdots}
					{c}
				}
			}
		}
		$};
	
	\coordinate (A) at (T.south west);
	\coordinate (B) at ($(T.south west)!1/3!(T.south east)$);
	\coordinate (C) at ($(T.south west)!2/3!(T.south east)$);
	\coordinate (D) at (T.south east);
	
	\draw[
	decorate,
	line width=0.9pt,
	decoration={
		brace,
		mirror,
		amplitude=5pt
	}
	]
	([yshift=-2pt]A)
	--
	([yshift=-2pt]B)
	node[midway,below=7pt] {$\spin-N_b-N_c$};
	
	\draw[
	decorate,
	line width=0.9pt,
	decoration={
		brace,
		mirror,
		amplitude=5pt
	}
	]
	([yshift=-2pt]B)
	--
	([yshift=-2pt]C)
	node[midway,below=7pt] {$N_b$};
	
	\draw[
	decorate,
	line width=0.9pt,
	decoration={
		brace,
		mirror,
		amplitude=5pt
	}
	]
	([yshift=-2pt]C)
	--
	([yshift=-2pt]D)
	node[midway,below=7pt] {$N_c$};
	
\end{tikzpicture}\otimes\!\! 
	{\ytableausetup{boxsize=2.4em}
		\vcenter{
			\hbox{
				\ytableaushort{
					{c_0}
				}
			}
		}
	}
	\ket{\Omega}.
\end{equation}
In both the cases, $N_c$ counts only the non-zero mode ghost oscillators $c_{-n}$ with $n>0$.  The zero-mode insertion $c_0$ is not included in $N_c$; instead, its presence is indicated separately by using the notation \(\symketcOmega{\spin-N_b-N_c}{N_b}{N_c}{\mu}\) rather than \(\symketOmega{\spin-N_b-N_c}{N_b}{N_c}{\mu}\). In this notation the explicit mode labels $\{n_1,\dots,n_\spin\}$ are suppressed after being fixed once and for all.  We also use a canonical ordering convention in which the matter oscillators are written first, followed by the $b$ ghosts and then the $c$ ghosts.

The completely symmetric sector contains states at ghost numbers zero through three. The ghost number zero state provides the gauge parameter, while the ghost number one states are the fields entering the classical string field.  The ghost number two and ghost number three states are naturally interpreted as the corresponding antifield components.  In the compact notation introduced above, the graded symmetric multiplet is organized as follows: 
\begin{align}
	\gh_W = 0\qquad:
	&\qquad	
	\symketOmega{\spin-1}{1}{0}{\mu}
	\label{sym-gh0}
	\\
	\gh_W = 1\qquad:
	&\qquad
	\symketOmega{\spin}{0}{0}{\mu}
	\quad
	\symketOmega{\spin-2}{1}{1}{\mu},
	\quad
	\symketcOmega{\spin-1}{1}{0}{\mu}
	\label{sym-gh1}
	\\
	\gh_W = 2\qquad:
	&\qquad
	\symketOmega{\spin-1}{0}{1}{\mu},
	\quad
	\symketcOmega{\spin-2}{1}{1}{\mu},
	\quad
	\symketcOmega{\spin}{0}{0}{\mu},
	\label{sym-gh2}
	\\
	\gh_W = 3\qquad:
	&\qquad
	\symketcOmega{\spin-1}{0}{1}{\mu}.
	\label{sym-gh3}
\end{align}
Using these basis states, the most general string field in this completely symmetric block can be expanded as a sum over all worldsheet ghost number sectors.  The coefficients multiplying the basis states are spacetime (anti-)fields. The string field is given as,
\begin{align}
	\ket{\Psi}
	={}&
	\mathcal{N}_{0}\, \mathcal{C}_{\mu_1\dots\mu_{\spin-1}}(k)\symketOmega{\spin-1}{1}{0}{\mu}
	+
	\mathcal{N}_{1}\, \mathcal{A}_{\mu_1\dots\mu_\spin}(k)\symketOmega{\spin}{0}{0}{\mu}
	\nonumber\\
	&-
	\mathcal{N}_{2}\, \mathcal{B}_{\mu_1\dots\mu_{\spin-2}}(k)\symketOmega{\spin-2}{1}{1}{\mu}
	-
	\iimg\,\mathcal{N}_{3}\, \mathcal{D}_{\mu_1\dots\mu_{\spin-1}}(k)\symketcOmega{\spin-1}{1}{0}{\mu}
	\nonumber\\
	&+
	\iimg\,\mathcal{N}_{5}\, \mathcal{D}^{\ddagger}_{\mu_1\dots\mu_{\spin-1}}(k)\symketOmega{\spin-1}{0}{1}{\mu}
	+
	\mathcal{N}_{6}\, \mathcal{B}^{\ddagger}_{\mu_1\dots\mu_{\spin-2}}(k)\symketcOmega{\spin-2}{1}{1}{\mu}
	\nonumber\\
	&+\mathcal{N}_{7}\,
	\mathcal{A}^{\ddagger}_{\mu_1\dots\mu_\spin}(k)\symketcOmega{\spin}{0}{0}{\mu}
	+\mathcal{N}_{8}\,
	\mathcal{C}^{\ddagger}_{\mu_1\dots\mu_{\spin-1}}(k)\symketcOmega{\spin-1}{0}{1}{\mu}
	\label{general-symmetric-string-field}
\end{align}
Here the $\mathcal{N}_{a}$ are real positive normalization constants of the string-field components; see \cref{app:completelysymmsector}. The string field as written above hides the momentum integral,
\begin{align}
	\int \frac{\dd[26]{k}}{\left(2\pi\right)^{26}} \sum_i \zeta_i\left(k\right)\ket{\rho_i}\to  \sum_i \zeta_i\left(k\right)\ket{\rho_i}
\end{align}
where $\zeta_i(k)$ corresponds to the spacetime fields and $\ket{\rho_i}$ is the worldsheet oscillator part of the string field. We will be following this notation from here on.

The YT multiplet contains the complete set of spacetime fields, ghosts and antifields. In writing the full BV string field below, we suppress an overall reality factor, common to all components of the multiplet.\footnote{
	The overall reality factor multiplies every component of the BV string field.  It is a common phase and does not affect the relative reality assignments among the fields, ghosts, and antifields.	It is fixed by the reality condition, see appendix~\ref{RealityFactors}.  In the computations below we only need these relative assignments.  We therefore suppress the common factor in the expansion. 
	
	In our convention, the reality factor is denoted as $\RealityFactor_{f(\GYTLength,\LevelNo)}$, where $f(\GYTLength,\LevelNo)$ is a linear function of $\GYTLength$ and $\LevelNo$. More details on this are provided in \cref{RealityFactors}.}
With the standard shift between worldsheet ghost number and spacetime ghost number,
\begin{equation}
	\gh_S = 1-\gh_W,
\end{equation}
the coefficient of the \(\gh_W=0\) basis state is the spacetime ghost
	$\mathcal{C}_{\mu_1\dots\mu_{\spin-1}}$, ($\gh_S(\mathcal{C})=1$). The fields,
\begin{equation}
	\mathcal{A}_{\mu_1\dots\mu_\spin},
	\qquad
	\mathcal{B}_{\mu_1\dots\mu_{\spin-2}},
	\qquad
	\mathcal{D}_{\mu_1\dots\mu_{\spin-1}}
\end{equation}
have \(\gh_S=0\) and form the classical completely symmetric triplet.  Their antifields are
\begin{equation}
	\mathcal{A}^{\ddagger}_{\mu_1\dots\mu_\spin},
	\qquad
	\mathcal{B}^{\ddagger}_{\mu_1\dots\mu_{\spin-2}},
	\qquad
	\mathcal{D}^{\ddagger}_{\mu_1\dots\mu_{\spin-1}},
\end{equation}
with $\gh_S=-1$.  Finally, $	\mathcal{C}^{\ddagger}_{\mu_1\dots\mu_{\spin-1}}$ has $\gh_S=-2$ and is the antifield of the spacetime ghost.
\subsection{Free action for the physical fields}

We now restrict to the  ghost number one part of the completely symmetric string field; it contains the physical field.  This is the sector that contains the three fields entering the free quadratic action.  We denote this restricted string field by
\begin{equation}
	\ket{\Psi_{\rm phys}}
	=
	\ket{\Psi_1}
	+
	\ket{\Psi_2}
	+
	\ket{\Psi_3}.
	\label{symmultiplet45}
\end{equation}
The three components are\footnote{Here the string fields are written with reality factors consistent with appendix~\ref{RealityFactors}.},
\begin{align}
	\ket{\Psi_1}
	&=
	\mathcal{N}_1\,
	\mathcal{A}_{\mu_1\mu_2\dots\mu_\spin}(k)\,
	\symketOmega{\spin}{0}{0}{\mu},
	\label{symmultiplet51}
	\\
	\ket{\Psi_2}
	&=
	-
	\mathcal{N}_2\,
	\mathcal{B}_{\mu_1\dots\mu_{\spin-2}}(k)\,
	\symketOmega{\spin-2}{1}{1}{\mu},
	\label{symmultiplet53}
	\\
	\ket{\Psi_3}
	&=
	-
	\iimg\,
	\mathcal{N}_3\,
	\mathcal{D}_{\mu_1\mu_2\dots\mu_{\spin-1}}(k)\,
	\symketcOmega{\spin-1}{1}{0}{\mu}.
	\label{symmultiplet55}
\end{align}
Here
\begin{equation}
	\mathcal{A}_{\mu_1\dots\mu_\spin},
	\qquad
	\mathcal{B}_{\mu_1\dots\mu_{\spin-2}},
	\qquad
	\mathcal{D}_{\mu_1\dots\mu_{\spin-1}}
\end{equation}
are completely symmetric target space tensor fields of ranks \(\spin\), \(\spin-2\), and \(\spin-1\), respectively.  The constants $\mathcal{N}_1,\,\mathcal{N}_2,\,\mathcal{N}_3$ are real normalization factors, to be fixed later by the desired normalization of the free action.

The free action in the tensionless limit is
\begin{equation}
	\mathcal{S}_{\rm sym}
	=
	\frac{1}{2}\,
	\bra{\Psi_{\rm phys}}\mlQB\ket{\Psi_{\rm phys}},
	\label{symmultiplet-free-action}
\end{equation}
 The physical ghost number one string field $\ket{\Psi_{\rm phys}}$ is decomposed as in \eqref{symmultiplet45}. To evaluate the action, we first compute the action of the tensionless BRST operator $\mlQB$ on each component of $\ket{\Psi_{\rm phys}}$. The calculation then reduces to the matrix elements,
\begin{equation}
	\bra{\Psi_i}\mlQB\ket{\Psi_j},
	\qquad
	i,j=1,2,3 .
\end{equation}
The explicit computations of the matrix elements are given in appendix \ref{app:completelysymmsector}. 
After Fourier transforming to position space and absorbing the overall normalization into the fields, the action becomes
\begin{align}
	S_{\rm sym}
	=
	\frac{1}{2}
	\int \dd[d]{x}\,
	\Bigg[
	&
	\mathcal{A}^{\mu_1\dots\mu_\spin}
	\square
	\mathcal{A}_{\mu_1\dots\mu_\spin}
	-
	2\,
	\mathcal{D}_{\mu_1\dots\mu_{\spin-1}}\,
	\partial_{\mu_\spin}
	\mathcal{A}^{\mu_1\dots\mu_{\spin-1}\mu_\spin}
	\nonumber\\
	&
	-
	\frac{1}{\spin(\spin-1)}
	\mathcal{B}_{\mu_1\mu_2\dots\mu_{\spin-2}}
	\square
	\mathcal{B}^{\mu_1\mu_2\dots\mu_{\spin-2}}
	+
	\frac{2}{\spin}\,
	\mathcal{D}^{\mu\mu_1\mu_2\dots\mu_{\spin-2}}\,
	\partial_\mu
	\mathcal{B}_{\mu_1\mu_2\dots\mu_{\spin-2}}
	\nonumber\\
	&
	-
	\frac{1}{\spin}\,
	\mathcal{D}^{\mu_1\dots\mu_{\spin-1}}\,
	\mathcal{D}_{\mu_1\dots\mu_{\spin-1}}
	\Bigg].
	\label{symmultiplet-position-action}
\end{align}
This is the free triplet action for the completely symmetric tensionless multiplet in the present normalization.   

\subsubsection{BV Gauge transformation}

The gauge transformations follow from the BRST variation of the ghost number zero gauge-parameter state.  
In position space, the transformations of the physical triplet fields are
\begin{align}
	\delta \mathcal{A}_{\mu_1\mu_2\dots\mu_\spin}(x)
	&=
	\partial_{(\mu_1}
	\varphi_{\mu_2\dots\mu_\spin)}(x), \label{symAfieldGT}
	\\
	\delta \mathcal{B}_{\mu_1\mu_2\dots\mu_{\spin-2}}(x)
	&=
	(\spin-1)\,
	\partial^{\mu_{\spin-1}}
	\varphi_{\mu_1\mu_2\dots\mu_{\spin-1}}(x),\label{symBfieldGT}
	\\
	\delta \mathcal{D}_{\mu_1\mu_2\dots\mu_{\spin-1}}(x)
	&=
	-\square\,
	\varphi_{\mu_1\mu_2\dots\mu_{\spin-1}}(x).\label{symDfieldGT}
\end{align}

\subsection{Lagrange multiplier fields}
The action for the massless symmetric field that we derived in \eqref{symmultiplet-position-action} has a field which does not have a kinetic term and thus it is not dynamical. There is a very specific origin of such spacetime fields which can be traced back to the string field having the oscillator component $c_0\ket{\Omega}$. 

To clearly see this, we recall the structure of the BRST operator \eqref{TensionlessBRSTOp}: there the term that contributes to the dynamical term is $c_0 \ell_0$ where $\ell_0=k^2$ which gives the $\square$ term in the position space, comes with a $c_0$. Now as $c_0^2=0$, there can never be a dynamical term of these types of string field components with $c_0\ket{\Omega}$ in them. We call them {\it Lagrange multiplier fields} (LMF). This argument is not restricted to the tensionless case, as the same structure follows for the case of tensile theory.

These fields can be integrated out in the path integral-- which is equivalent to putting the equation of motion of these fields into the action. And for this case we find,
\begin{align}
	\mathcal{D}_{\mu_1\dots\mu_{\spin-1}} &= -\spin\, \partial^{\mu_\spin} \symAf_{\mu_1\dots\mu_{\spin-1}\mu_\spin} +  \partial_{(\mu_1} \symBf_{\mu_2\mu_3\dots\mu_{\spin-1})}
\end{align} 
Using this we find that the action as given in \eqref{symmultiplet-position-action}, can be further simplified to get to the following action,
\begin{align}
	S_\text{sym} &= \frac{1}{2}\int\dd[d]{x}\Bigg[\symAf^{\mu_1\dots\mu_\spin}\square \symAf_{\mu_1\dots\mu_\spin}+\spin\left(\partial^{\mu_\spin} \symAf_{\mu_1\dots\mu_{\spin-1}\mu_\spin}\right)^2
	\nonumber\\
	&\phantom{=\frac{1}{2}\int\dd[d]{x}\Bigg[}
	- 2\, \partial_{\mu_1} \symBf_{\mu_2\mu_3\dots\mu_{\spin-1}}\, \partial_{\mu_\spin} \symAf^{\mu_1\dots\mu_{\spin-1}\mu_\spin}
	-\frac{2}{\spin\left(\spin-1\right)}\symBf_{\mu_1\mu_2\dots\mu_{\spin-2}}\square \symBf^{\mu_1\mu_2\dots\mu_{\spin-2}}
	\nonumber\\
	&\phantom{=\frac{1}{2}\int\dd[d]{x}\Bigg[}
	+\frac{\spin-2}{\spin\left(\spin-1\right)}\partial_{\mu_1}\symBf_{\mu_2\dots\mu_{\spin-1}}\partial^{\mu_2}\symBf^{\mu_1\mu_3\dots\mu_{\spin-1}}\Bigg]
	\label{symmultiplet-position-action-without-LMF}
\end{align}
This action has the same gauge transformations as before for the remaining two fields, given by \eqref{symAfieldGT}, \eqref{symBfieldGT}. To arrive at the above equation we have used \eqref{sym-help-eq-removeLMF}.

\subsection{Comparison with Sagnotti--Tsulaia}
We now compare the action obtained above with the triplet action of
Sagnotti and Tsulaia \cite{Sagnotti:2003qa}. Their result is only restricted to the case when all the $n_i$ in \eqref{symmetricYTstate1} are $1$. 

The completely symmetric triplet consists of the fields
\begin{equation}
	A_{\mu_1\dots\mu_\spin},
	\qquad
	C_{\mu_1\dots\mu_{\spin-1}},
	\qquad
	B_{\mu_1\dots\mu_{\spin-2}},
\end{equation}
with gauge parameter
\begin{equation}
	\Lambda_{\mu_1\dots\mu_{\spin-1}} .
\end{equation}
In terms of our notation, the fields correspond as
\begin{equation}
	A \leftrightarrow \mathcal{A},
	\qquad
	B \leftrightarrow \mathcal{B},
	\qquad
	C \leftrightarrow \mathcal{D},
	\qquad
	\Lambda \leftrightarrow \varphi
\end{equation}
Thus the field called \(C\) in \cite{Sagnotti:2003qa} is denoted by
\(\mathcal{D}\) in our notation, since we reserve \(\mathcal{C}\) for the spacetime ghost in the BV complex.

Here \(\spin\) denotes the number of boxes of the completely symmetric Young tableau.  Their spin label \(s\) corresponds to our \(\spin \).  Starting from our normalization of the triplet action, one obtains the Sagnotti--Tsulaia form by the field redefinitions
\begin{equation}
	\mathcal{A}\to - A,
	\qquad
	\mathcal{B}\to -\spin(\spin-1)\,B,
	\qquad
	\mathcal{D}\to \spin\,C ,
	\qquad
	\varphi\to -\spin\,\Lambda .
	\label{ST-field-redefinitions}
\end{equation}
Equivalently, after these rescalings, our action becomes
\begin{align}
	S_{\rm sym}
	=
	\int \dd[d]{x}\,
	\Bigg[
	&
	-\frac{1}{2}
	\left(
		\partial_\mu A^{\mu_1\dots\mu_\spin}
	\right)^2
	+
	\spin\,
	C_{\mu_1\dots\mu_{\spin-1}}\,
	\partial_{\mu_\spin}
	A^{\mu_1\dots\mu_{\spin-1}\mu_\spin}
	\nonumber\\
	&
	+
	\frac{\spin(\spin-1)}{2}
	\left(
		\partial_\mu B_{\mu_1\mu_2\dots\mu_{\spin-2}}
	\right)^2
	+
	\spin(\spin-1)\,
	\left(
		\partial_\mu C^{\mu\mu_1\mu_2\dots\mu_{\spin-2}}
	\right)
	B_{\mu_1\mu_2\dots\mu_{\spin-2}}
	\nonumber\\
	&
	-
	\frac{\spin}{2}\,
	C_{\mu_1\dots\mu_{\spin-1}}
	C^{\mu_1\dots\mu_{\spin-1}}
	\Bigg],
	\label{our-action-ST-normalization}
\end{align}
which agrees with the Sagnotti--Tsulaia triplet action \cite{Sagnotti:2003qa}.

\subsubsection{How (why) it is different from Sagnotti-Tsulaia \cite{Sagnotti:2003qa}?}
\label{subsec:stcomparison}

We already discussed the agreement between our final answer and Sagnotti-Tsulaia answer. The key difference is in the methodology and the scope of the results in these two works. Sagnotti-Tsulaia derived the result, by choosing all the oscillators which have mode index $-1$. In that case the matter oscillators are automatically symmetric as they have the same mode index.  In the present derivation, we did not assume the choice made by Sagnotti-Tsulaia. Instead, we started from a general partition of the oscillator level, specified by an arbitrary set of mode labels
\begin{equation}
	\{n_1,n_2,\dots,n_\spin\},
	\qquad n_i>0 .
\end{equation}
We showed that if one imposes graded symmetrization, then the minimal ghost number structure is identical to that of the usual completely symmetric triplet. We showed that in all these cases, the quadratic action reduces to the Sagnotti--Tsulaia triplet action (up to field normalizations). 

This construction also makes one more thing manifest. The detailed partition of the string level affects the oscillator realization of the state, but it does not affect the form of the spacetime action of the triplet fields.  All completely symmetric graded tableaux with the same number of boxes give rise to the same universal free action, independently of how the oscillator level is distributed among the modes.  The graded-symmetric organization is what makes this universality manifest.

This also presents an interesting puzzle.  From the ordinary SFT viewpoint, different partitions of the level correspond to different oscillator structures and therefore appear to be distinct string states.  However, in the tensionless limit, once these states are organized into completely symmetric graded tableaux, their free spacetime dynamics becomes insensitive to the partition data.  The partition labels survive in the oscillator bookkeeping, but the BRST-invariant quadratic action only remembers the graded Young-tableau structure. Later we will return to this universality and explain it in terms of the enlarged set of conserved charges found in \cite{Bonelli:2003kh}.


\section{Antisymmetric YT multiplet}\label{sec:completelyantisymmetric}
We now consider the completely antisymmetric YT multiplet arising in the decomposition of,
\begin{equation}
	\ket{\text{string state}}_{\rm antisym}
	\in	\text{antisym}\left(
	\bigotimes_{i} \mathbb{U}_{n_i}
	\right)\ket{\Omega}
	\;\oplus\;
	\text{antisym}\left(
	\bigotimes_{j} \mathbb{U}_{n_j}
	\right)c_0\ket{\Omega},
\end{equation}
Here $\text{antisym}$ denotes the graded-antisymmetric tensor product.
Further the oscillator labels $n_1,\ldots,n_\spin$ are taken to be all distinct,
\begin{equation}
\forall\,  i\neq j
\qquad,\qquad
n_i\neq n_j.
\end{equation}
This is required for a non-vanishing antisymmetric YT multiplet: if two oscillator labels coincide, the corresponding slots are identical and their antisymmetrization vanishes. Thus the rank-$\spin$ antisymmetric sector is constructed from $\spin$ distinct oscillator modes.

For the completely symmetric sector, we found that the fermionic nature of the ghost oscillators restricts the non-vanishing states to ghost numbers $0,1,2,3$. The completely antisymmetric projection supports non-vanishing states across the longer allowed ghost-number range. In fact, given a partition of the level number, it supports the longest range of ghost-numbers. Antisymmetrization is compatible with the exchange of fermionic ghost modes and therefore produces the largest multiplet among the graded Young sectors.

For a multiplet with $\spin$ oscillator slots, the resulting BV complex extends from ghost number $-\spin{+1}$, corresponding to all slots occupied by $b$-ghosts, up to ghost number $\spin+{2}$, obtained when all slots are occupied by $c$-ghosts together with $c_0$. The physical states are obtained from the action of operators, with ghost number $0$, on the $\ket{\Omega}$ vacuum. The lower ghost number sectors encode the gauge transformations and successive gauge-for-gauge transformations. We restrict our analysis to ghost numbers
\begin{equation}
-\spin +1\leq \operatorname{gh}_W\leq 1,
\end{equation}
We shall use this notation for the completely antisymmetric basis states appearing in the ghost number one sector. 
\begin{equation}
\antisymketOmega{\spin-i}{\left\lceil \frac{i}{2}\right\rceil}{\left\lfloor \frac{i}{2}\right\rfloor}{\mu},
\qquad
\antisymketcOmega{\spin-i}{\left\lceil \frac{i}{2}\right\rceil}{\left\lfloor \frac{i}{2}\right\rfloor}{\mu},
\end{equation}
the two entries denote, respectively, $b$-ghost oscillators, and $c$-ghost oscillators in the completely antisymmetrized state; the number of matter oscillators $\alpha^\mu$ can be inferred from the Lorentz indices. Whether $i$ is even or odd determines the vacuum structure: for even $i$, the state is built on $\ket{\Omega}$ with equal numbers of $b$ and $c$ modes, while for odd $i$, it contains an additional $c_0$ and is therefore built on $c_0\ket{\Omega}$ with number of $b$ modes being one more than that of $c$ modes. This information is denoted coherently in the above equation using the floor and ceiling function. For states without $c_0$, to get to ghost number one string field we require even positive integer $i=2j$ (for non-negative integer $j$) then 
\begin{align}
	\left\lceil\frac{i}{2}\right\rceil=\left\lfloor \frac{i}{2}\right\rfloor=j
\end{align}
satisfying the needed equality condition on the number of $b$ and $c$ modes. Similarly for states with $c_0$ we require odd positive integer $i=2j+1$ (for non-negative integer $j$),
\begin{align}
	\left\lceil\frac{i}{2}\right\rceil&=j+1, &\left\lfloor \frac{i}{2}\right\rfloor&=j
\end{align}
giving us the required one more $b$ mode as compared with $c$ modes. Thus the integer,
\begin{equation}
0\leq i\leq \spin
\end{equation}
labels the different oscillator compositions within this fixed ghost number sector. As $i$ runs over its allowed values, these states span the complete set of completely antisymmetric basis states contributing to the string field at $\text{gh}_W=1$.

\subsection{Ghost number one states with reality factors}
The most general ghost number one string field in the completely antisymmetric sector can be written as, 
\begin{equation}
	\begin{aligned}
		\ket{\Psi}
		={}&
		\sum_{j=0}^{\lfloor \spin/2\rfloor}
		\mathcal{N}_{2j}\, 
		A^{(2j)}_{\mu_1\ldots\mu_{\spin-2j}}(k)\,
		\antisymketOmega
		{\spin-2j}
		{j}
		{j}
		{\mu}
		\\
		&+
		\iimg
		\sum_{j=0}^{\lfloor(\spin-1)/2\rfloor}
		\mathcal{N}_{2j+1}\,
		\overline A^{(2j+1)}_{\mu_1\ldots\mu_{\spin-2j-1}}(k)\,
		\antisymketcOmega
		{\spin-2j-1}
		{j+1}
		{j}
		{\mu},
	\end{aligned}
\end{equation}
where the $\mathcal{N}_{a}$ are real normalization factors assigned to the string field components. Here we have written the string field with reality factors consistent with the discussion in appendix~\ref{RealityFactors}. In the above string fields, we can see there are two types of field components: first type has dynamical spacetime fields in the action denoted by $A^{(2j)}_{\mu_1\ldots\mu_{\spin-2j}}(k)$ and the other are LMFs without any dynamical terms in the action denoted by $\overline A^{(2j+1)}_{\mu_1\ldots\mu_{\spin-2j-1}}(k)$. 

\subsection{Free Action}
We now evaluate the quadratic string-field action
\begin{equation}
S_{\text{antisym}}
=
\frac{1}{2}
\bra{\Psi}\mlQB\ket{\Psi}.
\end{equation}
Using the BPZ product formula as given in \eqref{antisymBPZProductDistinct}, only basis states with matching matter modes and complementary $b$- and $c$-ghost content contribute. It is therefore convenient to keep the parametrization introduced previously,
$
i=2j
$
for the dynamical fields and
$
i=2j+1
$
for the Lagrange multiplier fields.

For the dynamical sector, the occupation numbers are
\begin{equation}
(N_\alpha,N_b,N_c)
=
(\spin-2j,j,j),
\end{equation}
and hence the BPZ product normalization is,
\begin{equation}
\mathcal{N}^{\mathrm{D}}_j
\equiv
\frac{(\spin-2j)!\,(j!)^2}{\spin!}.
\label{AntiDynamicalNormalization}
\end{equation}
For the LMF sector,
\begin{equation}
(N_\alpha,N_b,N_c)
=
(\spin-2j-1,j+1,j),
\end{equation}
which gives
\begin{equation}
\mathcal{N}^{\mathrm{L}}_j
\equiv
\frac{(\spin-2j-1)!\,(j+1)!\,j!}{\spin!}.
\label{AntiLMFNormalization}
\end{equation}
After evaluating the BPZ products as given in \cref{antisymBPZProductDistinct} and Fourier transforming to position space, the quadratic action becomes
\begin{equation}
\begin{aligned}
S_{\mathrm{antisym}}
={}&
\frac{1}{2}
\int\dd[d]{x}
\sum_{j=0}^{\lfloor\spin/2\rfloor}
\mathcal{N}^{\mathrm{D}}_j\,
A^{(2j)}_{\mu_1\ldots\mu_{\spin-2j}}
\square
A^{(2j)\mu_1\ldots\mu_{\spin-2j}}
\\
&+
\int\dd[d]{x}
\sum_{j=0}^{\lfloor(\spin-2)/2\rfloor}
(j+1)\,
\mathcal{N}^{\mathrm{L}}_j\,
\overline A^{(2j+1)\mu_1\ldots\mu_{\spin-2j-1}}
\partial_{\mu_{\spin-2j-1}}
A^{(2j+2)}_{\mu_1\ldots\mu_{\spin-2j-2}}
\\
&+
\int\dd[d]{x}
\sum_{j=0}^{\lfloor(\spin-1)/2\rfloor}
(\spin-2j)\,
\mathcal{N}^{\mathrm{L}}_j\,
\overline A^{(2j+1)\mu_1\ldots\mu_{\spin-2j-1}}
\partial^{\mu_{\spin-2j}}
A^{(2j)}_{\mu_1\ldots\mu_{\spin-2j}}
\\
&-
\frac{1}{2}
\int\dd[d]{x}
\sum_{j=0}^{\lfloor(\spin-1)/2\rfloor}
(j+1)\,
\mathcal{N}^{\mathrm{L}}_j\,
\overline A^{(2j+1)}_{\mu_1\ldots\mu_{\spin-2j-1}}
\overline A^{(2j+1)\mu_1\ldots\mu_{\spin-2j-1}} .
\label{ActionForAntisymmetricTensorWithLMF}
\end{aligned}
\end{equation}
The details for the computations are given in \cref{appendix:antiYTsector}. The first line contains the kinetic terms for the dynamical fields,
\begin{equation}
A^{(0)},\,
A^{(2)},\,
A^{(4)},\ldots,
\end{equation}
whose ranks decrease by two at each step. The remaining terms contain the LMFs
\begin{equation}
\overline A^{(1)},\,
\overline A^{(3)},\,
\overline A^{(5)},\ldots,
\end{equation}
which couple algebraically to the divergences of the neighboring dynamical fields.

When $\spin$ is odd, the tower terminates with the scalar LMF
\begin{equation}
\overline A^{(\spin)}.
\end{equation}
For this endpoint the coupling to $A^{(\spin+1)}$ is absent, which is automatically implemented by the upper limit of the second sum.

Equation \eqref{ActionForAntisymmetricTensorWithLMF} therefore gives the complete quadratic action of the completely antisymmetric string field multiplet before eliminating the Lagrange multiplier fields.

\subsubsection{Removing the LMFs}
The fields $\overline A^{(2j+1)}$ enter the action algebraically and can therefore be eliminated by their equations of motion. For
\begin{equation}
	0\leq j\leq \left\lfloor\frac{\spin-2}{2}\right\rfloor,
\end{equation}
one finds
\begin{equation}
	\begin{aligned}
		\overline A^{(2j+1)}_{\mu_1\ldots\mu_{\spin-2j-1}}
		={}&
		\partial_{[\mu_{\spin-2j-1}}
		A^{(2j+2)}_{\mu_1\ldots\mu_{\spin-2j-2}]}
		+
		\frac{\spin-2j}{j+1}\,
		\partial^{\mu_{\spin-2j}}
		A^{(2j)}_{\mu_1\ldots\mu_{\spin-2j}} .
	\end{aligned}
	\label{AntiLMFEOM}
\end{equation}
When $\spin$ is odd, the tower terminates with the scalar LMF $\overline A^{(\spin)}$, whose equation of motion is
\begin{equation}
	\overline A^{(\spin)}
	=
	\frac{1}{(\spin+1)/2}\,
	\partial^{\mu_1}
	A^{(\spin-1)}_{\mu_1}.
\end{equation}
Using the relation \eqref{AntiDerivativeIdentity} we find that\footnote{The explicit computations are given in \cref{removeAntiLMF}.},
\begin{equation}
	\begin{aligned}
S_{\mathrm{antisym}}
		=
		\frac{1}{2}
		\int\dd[d]{x}
		\Big[
		&
		A^{(0)}_{\mu_1\ldots\mu_\spin}
		\square
		A^{(0)\mu_1\ldots\mu_\spin}
		+
		\spin\,
		\partial^\mu
		A^{(0)}_{\mu_1\ldots\mu_{\spin-1}\mu}
		\partial_\nu
		A^{(0)\mu_1\ldots\mu_{\spin-1}\nu}
		\Big].
		\label{ActionForAntisymmetric2}
	\end{aligned}
\end{equation}
 Thus the large completely antisymmetric string field multiplet collapses, after eliminating the algebraic LMFs, to a single rank-$\spin$ antisymmetric gauge field. The lower rank fields $A^{(2j)}$, $j\geq1$, are pure gauge: by \eqref{AntiGaugeDynamical} they shift under $\overline C^{(2j-1)}$, which is why they cancel from the final action.
 
 
\subsection{YT states from ghost number \boldmath$-\spin+1$ to \boldmath$0$: gauge parameter tower}

To describe the gauge transformations and their successive gauge for gauge transformations, we introduce a string field $\ket{\varphi^{(\zeta)}}$ of ghost number $\zeta$, with
\begin{equation}
-\spin+1\leq\zeta\leq0.
\end{equation}
Using separate integer labels for the even and odd sectors, the most general completely antisymmetric state at ghost number $\zeta$ can be written as
\begin{equation}
\begin{aligned}
\ket{\varphi^{(\zeta)}}
={}&
\sum_{j=0}^{\left\lfloor(\spin+\zeta-1)/2\right\rfloor}
\mathcal{N}_{\zeta,\,2j}\,
C^{(\zeta,2j)}_{\mu_1\ldots\mu_{\spin-2j+\zeta-1}}(k)\,
\antisymketOmega
{\spin-2j+\zeta-1}
{j-\zeta+1}
{j}
{\mu}
\\
&+
\sum_{j=0}^{\left\lfloor(\spin+\zeta-2)/2\right\rfloor}
\mathcal{N}_{\zeta,\,2j+1}\,
\overline C^{(\zeta,2j+1)}_{\mu_1\ldots\mu_{\spin-2j+\zeta-2}}(k)\,
\antisymketcOmega
{\spin-2j+\zeta-2}
{j-\zeta+2}
{j}
{\mu}.
\end{aligned}
\label{AntiGeneralGhostState}
\end{equation}
At each step toward a lower ghost number, one matter oscillator is replaced by a $b$ ghost, and the sequence terminates at a ghost number of $-\spin+1$.  Here $\mathcal{N}_{\zeta,\,2j}$ and $\mathcal{N}_{\zeta,\,2j+1}$ are a set of real normalizations chosen for the string field components.

\subsubsection{Reality and reducibility}

The BPZ reality condition fixes an overall level-dependent phase together with the relative phase between the two classes of states. For the discussion below, only the alternating reality property along the BRST complex is important:
\begin{equation}
\operatorname{gh}_W=1:\ \text{real},
\quad
\operatorname{gh}_W=0:\ \text{imaginary},
\quad
\operatorname{gh}_W=-1:\ \text{real},
\quad
\operatorname{gh}_W=-2:\ \text{imaginary},
\quad\ldots
\end{equation}
One way to see this is that the BRST operator is BPZ odd. The entire hierarchy of gauge transformations is generated by
\begin{equation}
\delta\ket{\varphi^{(\zeta+1)}}
=
\mlQB\ket{\varphi^{(\zeta)}},
\qquad
-\spin+1\leq\zeta\leq0.
\label{AntiBRSTHierarchy}
\end{equation}
Since, 
\begin{equation}
\left(\mlQB\right)^2=0,
\end{equation}
the action of BRST operator on ghost number $\zeta$ generates the gauge transformation for the ghost number $\zeta+1$ string field. This gives us the reducible structure of gauge transformation for the ghost number one string field. Hence all the negative ghost number string fields comprise the successive gauge transformation for gauge transformation parameters.

In particular, the leading component obeys\footnote{The normalization for different ghost number sector string field components is the same and is equal to $\frac{1}{\sqrt{\mathcal{N}_\Omega}}$, details for the same is given in \cref{appendix:antiYTsector}. Hence when we find the reducible gauge transformation structure, the normalization never enters.}
\begin{equation}
\delta
C^{(\zeta+1,0)}_{\mu_1\ldots\mu_{\spin+\zeta}}
=
(1-\zeta)\,
\partial_{[\mu_{\spin+\zeta}}
C^{(\zeta,0)}_{\mu_1\ldots\mu_{\spin+\zeta-1}]}.
\label{AntiReducibilityChain}
\end{equation}
This already exhibits the standard reducibility chain of a completely antisymmetric gauge field.

\subsubsection{Gauge transformations of the component fields}

The ordinary gauge parameters of the ghost number one string field are obtained from the ghost number zero state. We define
\begin{equation}
C^{(2j)}
\equiv
C^{(0,2j)},
\qquad
\overline C^{(2j+1)}
\equiv
\overline C^{(0,2j+1)}.
\end{equation}
Acting with $\mlQB$ and transforming to position space gives, for the highest rank field,
\begin{equation}
\delta
A^{(0)}_{\mu_1\ldots\mu_\spin}
=
\partial_{[\mu_\spin}
C^{(0)}_{\mu_1\ldots\mu_{\spin-1}]}.
\label{AntiTopGaugeTransformation}
\end{equation}
For the first LMF,
\begin{equation}
\delta
\overline A^{(1)}_{\mu_1\ldots\mu_{\spin-1}}
=
\square
C^{(0)}_{\mu_1\ldots\mu_{\spin-1}}
+
2\,
\partial_{[\mu_{\spin-1}}
\overline C^{(1)}_{\mu_1\ldots\mu_{\spin-2}]}.
\end{equation}
For the lower rank dynamical fields $A^{(2j)}$, with $j\geq1$,
\begin{equation}
\begin{aligned}
\delta
A^{(2j)}_{\mu_1\ldots\mu_{\spin-2j}}
={}&
(\spin-2j+1)\,
\partial^{\mu_{\spin-2j+1}}
C^{(2j-2)}_{\mu_1\ldots\mu_{\spin-2j+1}}
+
(j+1)\,
\partial_{[\mu_{\spin-2j}}
C^{(2j)}_{\mu_1\ldots\mu_{\spin-2j-1}]}
\\
&+
(j+1)\,
\overline C^{(2j-1)}_{\mu_1\ldots\mu_{\spin-2j}}.
\end{aligned}
\label{AntiGaugeDynamical}
\end{equation}
Similarly, for the LMFs $\overline A^{(2j+1)}$, with $j\geq1$,
\begin{equation}
\begin{aligned}
\delta
\overline A^{(2j+1)}_{\mu_1\ldots\mu_{\spin-2j-1}}
={}&
\square
C^{(2j)}_{\mu_1\ldots\mu_{\spin-2j-1}}
+
(\spin-2j)\,
\partial^{\mu_{\spin-2j}}
\overline C^{(2j-1)}_{\mu_1\ldots\mu_{\spin-2j}}
\\
&+
(j+2)\,
\partial_{[\mu_{\spin-2j-1}}
\overline C^{(2j+1)}_{\mu_1\ldots\mu_{\spin-2j-2}]}.
\end{aligned}
\label{AntiGaugeLMF}
\end{equation}
Whenever one of the gauge parameters appearing on the right hand side lies outside the allowed ghost number zero multiplet, that term is absent. Equations \eqref{AntiTopGaugeTransformation}--\eqref{AntiGaugeLMF} therefore give the complete gauge symmetry of the unreduced quadratic action.

\subsection{Summary and relation to ordinary antisymmetric gauge fields}

Let us summarize the structure that emerges from the completely antisymmetric sector. At the level of the string field, this sector is considerably larger than the completely symmetric one. For a graded Young tableau with $\spin$ boxes, the BRST complex contains states extending from the physical string field at ghost number $1$ down to ghost number $-\spin+1$. The ghost-number-one state itself contains a tower of antisymmetric spacetime tensors of ranks
\begin{equation}
\spin,\ \spin-2,\ \spin-4,\ldots ,
\end{equation}
together with the corresponding Lagrange-multiplier fields. The lower ghost-number sectors similarly contain the gauge parameters and their successive gauge for gauge parameters.

Despite this large off-shell multiplet, the final physical structure is remarkably simple. The Lagrange-multiplier fields enter algebraically and can be eliminated. After doing so, the lower-rank dynamical fields cancel among themselves, leaving only the completely antisymmetric rank-$\spin$ field
\begin{equation}
A_{\mu_1\ldots\mu_\spin}.
\end{equation}
Its quadratic action is
\begin{equation}
\begin{aligned}
S_{\text{antisym}}
=
\frac{1}{2}\int\dd[d]{x}
\Big[
&
A_{\mu_1\ldots\mu_\spin}
\square
A^{\mu_1\ldots\mu_\spin}
+
\spin\,
\partial^\mu
A_{\mu_1\ldots\mu_{\spin-1}\mu}
\partial_\nu
A^{\mu_1\ldots\mu_{\spin-1}\nu}
\Big],
\end{aligned}
\end{equation}
with gauge transformation
\begin{equation}
\delta A_{\mu_1\ldots\mu_\spin}
=
\partial_{[\mu_\spin}
C_{\mu_1\ldots\mu_{\spin-1}]}.
\end{equation}
Up to normalization and integration by parts conventions, this is precisely the standard free action for a rank-$\spin$ antisymmetric gauge field, or equivalently a $\spin$-form,
\begin{equation}
A_\spin
=
\frac{1}{\spin!}
A_{\mu_1\ldots\mu_\spin}
\,dx^{\mu_1}\wedge\cdots\wedge dx^{\mu_\spin},
\end{equation}
whose field strength is
\begin{equation}
F_{\spin+1}=d A_\spin.
\end{equation}


\section{Bonelli charges in the tensionless BOSFT and their consequences}
\label{sec:bonellicharges}

In the tensionless limit of the BOSFT, Bonelli identified a maximal set of operators that commute with the tensionless BRST charge $\tlQB$ \cite{Bonelli:2003kh}: as we show in appendix~\ref{app:maximality}, these are the only momentum independent operators of ghost number zero, at most bilinear in the oscillators, with this property.  This observation was made shortly before the work of Sagnotti and Tsulaia on tensionless limit
\cite{Sagnotti:2003qa}.  In our work, we put the insight from both of these works. The Bonelli charges are given by 
\begin{align}
	l_{(mn)}
	&=
	\alpha_m\cdot\alpha_n
	-
	c_m b_n
	-
	c_n b_m,
	\qquad 
	l^\dagger_{(mn)}
	=
	\alpha_{-m}\cdot\alpha_{-n}
	+
	c_{-m} b_{-n}
	+
	c_{-n} b_{-m},
	\label{BonelliTraceCharges}
\end{align}
together with\footnote{
We have dropped the $c$-number $\frac{d-2}{2}\delta_{mn}$ of \cite{Bonelli:2003kh} from the definition of $h_{mn}$, so that $h_{nn}$ counts oscillator modes. As a result, the last commutator in \eqref{BonelliAlgebra} acquires a central term.
}
\begin{equation}
	h_{mn}
	=
	\alpha_{-m}\cdot\alpha_n
	+
	c_{-m}b_n
	+
	b_{-m}c_n
	.
	\label{BonelliNumberCharges}
\end{equation}
All of them commute with $\tlQB$
\begin{equation}
	[\tlQB,l_{(mn)}]=0,
	\qquad
	[\tlQB,l^\dagger_{(mn)}]=0,
	\qquad
	[\tlQB,h_{mn}]=0 .
	\label{BonelliBRSTCommutators}
\end{equation}
Thus the Bonelli charges are symmetries of the full tensionless
BV complex.  They do not act only on the matter oscillator Fock space, but
on the combined matter--ghost system that defines the string field BV complex. In particular, their ghost completions are essential: without them these
operators would not commute with $\tlQB$.

The non-vanishing commutators among these generators are
\begin{align}
	[h_{mn},h_{pq}]
	&=
	\delta_{np}h_{mq}
	-
	\delta_{mq}h_{pn},
	\\
	[h_{mn},l_{(pq)}]
	&=
	-
	\delta_{mp}l_{(nq)}
	-
	\delta_{mq}l_{(pn)},
	\\
	[h_{mn},l^\dagger_{(pq)}]
	&=
	\delta_{np}l^\dagger_{(mq)}
	+
	\delta_{nq}l^\dagger_{(pm)},
	\\
	[l_{(mn)},l^\dagger_{(pq)}]
	&=
	\delta_{mp}h_{qn}
	+
	\delta_{mq}h_{pn}
	+
	\delta_{np}h_{qm}
	+
	\delta_{nq}h_{pm} 
	+
	(d-2)\big(\delta_{mp}\delta_{nq}+\delta_{mq}\delta_{np}\big).
	\label{BonelliAlgebra}
\end{align}
For a finite oscillator mode number cutoff $m,n=1,\ldots,r$, these relations
close on an $sp(2r)$ algebra.  Removing the cutoff gives the formal
infinite rank algebra $sp(\infty)$, which acts as a global symmetry algebra
of the tensionless BV complex.

\subsection{Action of the Bonelli charges on oscillators}

Here we describe the action of the Bonelli charges explicitly.  

\begin{enumerate}
	\item {\bf Cartan generators $h_{rr}$}

The Cartan generators are the diagonal operators
\begin{equation}
	h_{11},h_{22},h_{33},\ldots .
\end{equation}
$h_{rr}$ counts the total number of oscillators with mode label $-r$, i.e. the total number of oscillators belonging to $\mathbb U_r$.
\begin{equation}
	\mathbb U_r
	=
	\big(
	 b_{-r},\, \alpha_{-r}^{\mu},\, c_{-r}
	\big).
\end{equation}
For example,
\begin{equation}
	\alpha_{-1}^{\mu_1}\cdots \alpha_{-1}^{\mu_\spin}
	|\Omega\rangle
\end{equation}
has $h_{11}$ eigenvalue $\spin$ and all other eigenvalues zero.

	\item {\bf mode-transfer operators $h_{mn}$ ($m\neq n$)}
	
	The off-diagonal generators $h_{mn}$, with $m\neq n$, convert an oscillator belonging to $\mathbb U_n$ to an oscillator belonging to $\mathbb U_m$, without changing the ghost number of the oscillator. For instance,
\begin{equation}
	h_{r1}\,
	\alpha_{-1}^{\mu_1}\cdots\alpha_{-1}^{\mu_\spin}
	|\Omega\rangle
	\sim
	\alpha_{-r}^{(\mu_1}
	\alpha_{-1}^{\mu_2}\cdots
	\alpha_{-1}^{\mu_\spin)}
	|\Omega\rangle .
\end{equation}
This lowers $h_{11}$ eigenvalue by one and raises the $h_{rr}$ eigenvalue by one.  Equivalently, from
\begin{equation}
	[h_{nn},h_{mn}]=-h_{mn},
	\qquad
	[h_{mm},h_{mn}]=h_{mn},
\end{equation}
it follows that if $|\phi \rangle$ has $h_{nn}$ and $h_{mm}$ eigenvalues to be $N_n,N_m$ respectively, then
$h_{mn}|\phi\rangle$ has $h_{nn}$ and $h_{mm}$ eigenvalues $N_n-1,N_m+1$ respectively.

\item {\bf trace operators $l_{(mn)}$}

The operator $l_{(mn)}$ is the BRST-completed trace:
\begin{equation}
	l_{(mn)}
	=
	\alpha_m\cdot\alpha_n
	-
	c_m b_n
	-
	c_n b_m .
\end{equation}
On a purely matter state,
\begin{equation}
	l_{(mn)}\,
	\alpha_{-m}^{\mu}\alpha_{-n}^{\nu}
	|\Omega\rangle
	=
	\eta^{\mu\nu}|\Omega\rangle .
\end{equation}
for $m\neq n$; for $m=n$ the right hand side is $2\eta^{\mu\nu}|\Omega\rangle$.

\item {\bf co-trace operators $l^\dagger_{(mn)}$}

$l^\dagger_{(mn)}$ is the adjoint of $l_{(mn)}$; it will be called the Bonelli co-trace generator. By ``co-trace'' we mean the operation adjoint to taking a trace: while
$l_{(mn)}$ lowers the tensor rank by contracting two indices with
$\eta^{\mu\nu}$, $l^\dagger_{(mn)}$ raises the tensor rank by inserting a
metric $\eta_{\mu\nu}$ between the $m$-th and $n$-th oscillator
families.  Thus, in terms of the spacetime field language, the action of $l^\dagger_{(mn)}$ is given by 
\begin{equation}
	\phi_{\mu_1\cdots\mu_{s-2}}
	\quad
	\longmapsto
	\quad
	\eta_{(\mu_1\mu_2}
	\phi_{\mu_3\cdots\mu_s)}
\end{equation}
is the co-trace operation.  In oscillator language, its matter part inserts a pair of creation oscillators, one belonging to $\mathbb U_m$ and one belonging to $\mathbb U_n$, and corresponds in spacetime to inserting a metric.  

The ghost terms in $l_{(mn)}$ and in $l^\dagger_{(mn)}$ are precisely what make these trace operations commute with the tensionless BRST charge.
\end{enumerate}
At finite oscillator mode number cutoff, $l_{(mn)}$ are lowering operators,
$l^\dagger_{(mn)}$ are raising operators, and {\it $h_{mn}$ generate the
$gl(r)$ subalgebra inside $sp(2r)$}.

\subsection{Consequences of the Bonelli charges}
Bonelli charges are the maximal set of momentum independent charges that commute with $\tlQB$ (appendix~\ref{app:maximality}), hence the subspaces they single out are the smallest subspaces invariant under $\tlQB$ that such charges can resolve. Using this principle, in this section, we lay down the procedure to find the irreducible BV sub complex of the whole string field BV complex. We also derive the Fronsdal action from the Sagnotti-Tsulaia action using the same idea.
The discussion can be broken into three parts:
\begin{enumerate}
	\item {\bf Cartan generators} enable the algebraic decomposition into YT multiplets

	\item {\bf Mode-transfer operators} imply that the spacetime action depends only on the Young diagram

	\item {\bf Trace \& co-trace operators} allow us to reach to smallest decomposition from the YT multiplets. 
\end{enumerate}

\subsubsection{Algebraic decomposition into YT multiplets}
\label{subsec:modetransferop1}

This idea was discussed in detail in section \ref{sec:tensionlesssftmultiplet}; we have kept a minimal discussion in this section. The Bonelli charges provide the natural algebraic tool for this decomposition, because they commute with the tensionless BRST charge. Cartan generators imply that the partition labelled subspaces 
\begin{equation}
\mathcal{H}_{N, \mathbf{p}}
=
\left\{
\ket{\Phi}\in
\left(
	\bigotimes_{n \in \mathbf{p}} \mathbb{U}_{n}
	\right) 
	(1\oplus c_0)\ket{\Omega}
\right\}.
\end{equation}
Once the partition labelled subspace is defined, we can apply graded Young projector to obtain YT multiplets  
\begin{eqnarray}
	\mathcal{H}_{N,\mathbf{p},\lambda}
	=
\left\{
\ket{\Phi}\in
\mathbb P^{\rm gr}_{\lambda}\left(
	\bigotimes_{n \in \mathbf{p}} \mathbb{U}_{n}
	\right) 
	(1\oplus c_0)\ket{\Omega}
\,\Bigg|\,
\quad 
\lambda\vdash \textrm{Length}({\bf p})
\right\}.	
\end{eqnarray}
This is the subspace of the tensionless string-field complex transforming in the
graded Young type $\lambda$.  Here $\mathbb P^{\rm gr}_{\lambda}$ is the
graded Young projector, with the Koszul signs included in the permutation
action. This allows us to decompose the partition labelled subspace further
\begin{equation}
	\mathcal{H}_{N,\mathbf{p}}
	=
	\bigoplus_{\lambda\vdash \textrm{Length}({\bf p})}
	\mathcal{H}_{N,\mathbf{p},\lambda}
	.
\end{equation}

\subsubsection{The spacetime action depends only on the Young diagram}
\label{subsec:modetransferop2}

In section \ref{sec:completelysymmetric}, we computed the action for a graded symmetric multiplet. Consider a symmetric YT multiplet 
\begin{equation}
\mathcal{H}_{N,\mathbf{p},(\spin)}\equiv
\sym\left(
		\bigotimes_{i=1}^\spin \mathbb{U}_{n_i}
	\right)\otimes (1\;\oplus\; c_0)\ket{\Omega}
\label{modetransferop1}	
\end{equation}
Here $\sym$ denotes the graded-symmetric tensor product. We found that the space-time action depends only on $\spin=\textrm{Length}({\bf p})$, not on the details of the partition ${\bf p}$. This is not a coincidence but it is a part of a bigger story.

The off-diagonal generators $h_{mn}$, with $m\neq n$, change mode number of the oscillators while commuting with the tensionless BRST charge.  They therefore relate different oscillator realizations of the same BRST complex.

To illustrate the idea, consider the graded-symmetrized sector
\begin{equation}
	|\Psi(\{n_1,\ldots,n_\spin\})\rangle
	\in
	\left(
	\mathbb U_{(n_1}
	\otimes\cdots\otimes
	\mathbb U_{n_\spin )}
	\right)
	\mathbb \otimes (1\;\oplus\; c_0)|\Omega\rangle ,
\label{modetransferop3}	
\end{equation}
where $\mathbb U_n$ denotes the graded oscillator multiplet associated with
the $n$-th oscillator family, and the parentheses denote graded
symmetrization.  This sector is obtained from the ordinary symmetric
Sagnotti--Tsulaia sector
\begin{equation}
	\mathbb U_1^{\otimes \spin }\otimes (1\;\oplus\; c_0)|\Omega\rangle
\label{modetransferop5}	
\end{equation}
by acting with the off-diagonal generators:
\begin{equation}
	|\Psi(\{n_1,\ldots,n_\spin \})\rangle
	=\prod_{i:\,n_i\neq 1} h_{n_i 1}\,
	|\Psi(1,\ldots,1)\rangle ,
	\label{FamilyRelabellingByHmn}
\end{equation}
up to normalization. The map in \eqref{FamilyRelabellingByHmn} commutes with the BRST differential. Hence the two sectors define isomorphic BRST complexes.

Consequently, the spacetime action obtained from \eqref{modetransferop3}
is equal to the Sagnotti--Tsulaia action (up to some overall normalizations)
obtained from \eqref{modetransferop5}.

The same reasoning applies to more general graded YT multiplets.  For a
fixed graded Young shape $\lambda$, the off-diagonal generators $h_{mn}$
relate different assignments of oscillator mode numbers that realize the
same graded symmetry type.  Since these generators commute with $\tlQB$, the
corresponding BRST complexes are equivalent.  Therefore the spacetime action
is determined by the graded Young type $\lambda$, not by the particular
oscillator labels used to realize it.

\subsubsection{The reducible triplet spectrum}

Starting from the Level-$N$ vector space, the construction of the smallest invariant block proceeds in three steps. We have already explained the first two in sec.~\ref{subsec:modetransferop1}. Here we explain the third step: within each such sector, one can further remove traces in a BRST-compatible way to reach the irreducible BV complex.   

The reducible spectrum of the Sagnotti--Tsulaia triplet admits a simple
interpretation in terms of the Bonelli charges.  Consider first the sector of
the tensionless open string field built only from the first oscillator family.
Equivalently, we take states with 
\begin{equation}
	\textrm{eigenvalues of } h_{11}=\spin,
	\qquad
	\textrm{eigenvalues of } h_{rr}=0
	\quad
	(r\neq 1).
\end{equation}
Schematically, this sector is
\begin{equation}
	|\Psi_{\rm ST}(\spin)\rangle
	\in
	\mathbb U_1^{\otimes \spin}\, \otimes(1\;\oplus\; c_0)|\Omega\rangle ,
\end{equation}
where $
	\mathbb U_1
	=
	\big(
	b_{-1},\,\alpha_{-1}^{\mu},\,c_{-1}
	\big)$
denotes the first oscillator family, and $\mathbb U_0$ denotes the zero-mode
ghost sector. These states can be decomposed by ghost number and Lorentz representation. All the states transform as completely symmetric Lorentz tensors. Sagnotti-Tsulaia  derived the triplet action from string field and it is known that the triplet is reducible \cite{Fotopoulos:2009iw} and decomposes into
Fronsdal systems \cite{Fotopoulos:2009iw} of spins
\begin{equation}
	\spin,\quad \spin-2,\quad \spin-4,\quad \ldots .
\end{equation}
The Bonelli charge $l_{(11)}$ give a direct string field explanation of this
decomposition.  The condition
\begin{equation}
	l_{(11)}|\Psi_{\rm ST}^{(0)}(\spin)\rangle=0
\end{equation}
is a BRST-compatible tracelessness condition on the full string field complex,
not merely on the matter tensor.  The component fields contained in
$|\Psi_{\rm ST}^{(0)}(\spin)\rangle$ form the rank-$\spin$
Fronsdal  block.

The complement is generated by the co-trace operator
$l_{(11)}^{\dagger}$.  In other words, the triplet field admits a
decomposition of the schematic form
\begin{equation}
	|\Psi_{\rm ST}(\spin)\rangle
	=
	|\Psi_{\rm ST}^{(0)}(\spin)\rangle
	+
	l_{(11)}^{\dagger}
	|\Psi_{\rm ST}(\spin-2)\rangle ,
\end{equation}
where the second term contains one trace and hence carries the structure of a
rank-$(\spin-2)$ triplet.  Repeating the same decomposition recursively gives
\begin{equation}
	|\Psi_{\rm ST}(\spin)\rangle
	=
	\sum_{k=0}^{\lfloor \spin/2\rfloor}
	|\Psi_{\rm ST}^{(k)}(\spin)\rangle ,
	\qquad
	|\Psi_{\rm ST}^{(k)}(\spin)\rangle
	\equiv
	(l_{(11)}^{\dagger})^k
	|\Psi_{\rm ST}^{(0)}(\spin-2k)\rangle .
	\label{STTripletTraceDecomposition}
\end{equation}
Here each $|\Psi_{\rm ST}^{(0)}(\spin-2k)\rangle$ is annihilated by
$l_{(11)}$,
\begin{equation}
	l_{(11)}
	|\Psi_{\rm ST}^{(0)}(\spin-2k)\rangle
	=
	0,
\end{equation}
and therefore represents the traceless rank-$(\spin-2k)$ Fronsdal block.
Equivalently,
\begin{equation}
	(l_{(11)})^{k+1}
	|\Psi_{\rm ST}^{(k)}(\spin)\rangle
	=
	0 .
\end{equation}
Since both $l_{(11)}$ and $l_{(11)}^{\dagger}$ commute with $\tlQB$, this is
not just a decomposition of Lorentz tensors.  It is a decomposition of the
full BV complex into $\tlQB$ invariant trace sectors.  These sectors are also orthogonal to each other. Consequently, the
quadratic triplet action decomposes into a sum of independent Fronsdal 
blocks,
\begin{equation}
	\langle\Psi_{\rm ST}(\spin)|\tlQB|\Psi_{\rm ST}(\spin)\rangle
	=
	\sum_{k=0}^{\lfloor \spin/2\rfloor}
	\langle
	\Psi_{\rm ST}^{(k)}(\spin)
	|
	\tlQB
	|
	\Psi_{\rm ST}^{(k)}(\spin)
	\rangle ,
	\label{STTripletActionDecomposition}
\end{equation}
up to the conventional normalization factors associated with the trace
projectors.

Thus the familiar reducibility of the Sagnotti--Tsulaia triplet is explained
directly by the Bonelli charges.   

\paragraph{A Fronsdal basis}

Let us begin with the graded-symmetric multiplet and show how the
BRST-compatible trace constraint leads to the Fronsdal system.  The symmetric
string-field multiplet has the form
\begin{align}
	\ket{\Phi}
	={}&
	\symAf_{\mu_1\dots\mu_\spin}\,
	\symketOmega{\spin}{0}{0}{\mu}
	-
	\symBf_{\mu_1\dots\mu_{\spin-2}}\,
	\symketOmega{\spin-2}{1}{1}{\mu}
	\nonumber\\
	&\quad
	-\iimg\,
	\mathcal{D}_{\mu_1\dots\mu_{\spin-1}}\,
	\symketcOmega{\spin-1}{1}{0}{\mu} .
	\label{SymmetricTripletStringField}
\end{align}
We now impose the BRST-compatible tracelessness condition using the Bonelli
trace operator $l_{(n_1n_2)}$.  Acting on the string field gives
\begin{align}
	l_{(n_1n_2)}\ket{\Phi}
	={}&
	\mathcal{N}_{n_1 n_2}\left(
	\,
	\symAf^\mu{}_{\mu\mu_1\dots\mu_{\spin-2}}
	-
	\frac{2}{\spin(\spin-1)}
	\symBf_{\mu_1\dots\mu_{\spin-2}}
	\right)
	\symketOmega{\spin-2}{0}{0}{\mu}
	\nonumber\\
	&\quad
	-
	\frac{\mathcal{N}_{n_1 n_2}}{\spin(\spin-1)}
	\symBf^\mu{}_{\mu\mu_1\dots\mu_{\spin-4}}\,
	\symketOmega{\spin-4}{1}{1}{\mu}
	\nonumber\\
	&\quad
	-\iimg\,
	\frac{\mathcal{N}_{n_1 n_2}}{\spin}\,
	\mathcal{D}^\mu{}_{\mu\mu_1\dots\mu_{\spin-3}}\,
	\symketcOmega{\spin-3}{1}{0}{\mu}.
	\label{BonelliTraceOnSymmetricField}
\end{align}
Here
\begin{equation}
	\mathcal{N}_{n_1 n_2}
	=
	\begin{cases}
		\mathcal{N}_{n_1}\mathcal{N}_{n_2},
		& n_1\neq n_2,\\[4pt]
		\mathcal{N}_{n_1}(\mathcal{N}_{n_1}-1),
		& n_1=n_2.
	\end{cases}
	\label{Nn1n2Definition}
\end{equation}
$\mathcal{N}_{n_1}$ is the multiplicity of $\mathbb{U}_{n_1}$ inside the graded YT. Similarly, the gauge parameter obeys
\begin{equation}
	l_{(n_1n_2)}
	\left(
	\varphi_{\mu_1\dots\mu_{\spin-1}}\,
	\symketOmega{\spin-1}{1}{0}{\mu}
	\right)
	=
	\frac{\mathcal{N}_{n_1 n_2}}{\spin}\,
	\varphi^\mu{}_{\mu\mu_1\dots\mu_{\spin-3}}\,
	\symketOmega{\spin-3}{1}{0}{\mu}.
	\label{BonelliTraceOnGaugeParameter}
\end{equation}
We now restrict to the BRST-compatible traceless subspace
\begin{equation}
	l_{(n_1n_2)}\ket{\Phi}=0,
	\qquad
	l_{(n_1n_2)}\ket{\Lambda}=0 .
\end{equation}
Using \eqref{BonelliTraceOnSymmetricField}, this gives
\begin{align}
	\symBf_{\mu_1\dots\mu_{\spin-2}}
	&=
	\frac{ \spin(\spin-1)}{2}\,
	\symAf^\mu{}_{\mu\mu_1\dots\mu_{\spin-2}},
	\label{BInTermsOfTraceA}
	\\
	\symBf^\mu{}_{\mu\mu_1\dots\mu_{\spin-4}}
	&=0=
	\mathcal{D}^\mu{}_{\mu\mu_1\dots\mu_{\spin-3}}.
	\label{BTracelessCondition}
\end{align}
Similarly, \eqref{BonelliTraceOnGaugeParameter} gives the tracelessness
condition on the gauge parameter,
\begin{equation}
	\varphi^\mu{}_{\mu\mu_1\dots\mu_{\spin-3}}
	=0.
	\label{GaugeParameterTracelessCondition}
\end{equation}
The first two conditions imply the Fronsdal double-trace constraint on
$\symAf$.  Indeed, taking a trace of \eqref{BInTermsOfTraceA} and using
\eqref{BTracelessCondition}, we obtain
\begin{equation}
	\tensor{\symAf}{^\mu_\mu^\nu_\nu_{\mu_1}_{\dots}_{\mu_{\spin-4}}}
	=
	\frac{2}{ \spin(\spin-1)}
	\tensor{\symBf}{^\mu_\mu_{\mu_1}_{\dots}_{\mu_{\spin-4}}}
	=0.
	\label{FronsdalDoubleTraceFromBonelli}
\end{equation}
Thus the kernel of the BRST-completed trace operator imposes precisely the
standard Fronsdal-type constraints: $\symAf$ is double-traceless, $\symBf$ is fixed by the trace of $\symAf$, $\symCf$ is traceless and the gauge parameter $\varphi$ is traceless.

Substituting these conditions back into the string field, the irreducible
graded-symmetric multiplet can be written as
\begin{align}
	\ket{\Phi}
	={}&
	\symAf_{\mu_1\dots\mu_\spin}\,
	\symketOmega{\spin}{0}{0}{\mu}
	-
	\frac{ \spin(\spin-1)}{2}\,
	\symAf^\mu{}_{\mu\mu_1\dots\mu_{\spin-2}}\,
	\symketOmega{\spin-2}{1}{1}{\mu}
	\nonumber\\
	&\quad
	-\iimg\,
	\mathcal{D}_{\mu_1\dots\mu_{\spin-1}}\,
	\symketcOmega{\spin-1}{1}{0}{\mu},
	\label{IrreducibleSymmetricStringField}
\end{align}
with
\begin{equation}
	\symAf''=0,
	\qquad
	\mathcal{D}'=0,
	\qquad
	\varphi'=0.
\end{equation}
Prime($'$) over the fields denotes trace. Inserting \eqref{IrreducibleSymmetricStringField} into the
tensionless string field action then yields the Fronsdal action\footnote{See appendix~\ref{Fronsdal-action-details}.} for the spin-$\spin$ field. Therefore the BRST-compatible trace constraint gives a direct string field derivation of the Fronsdal double-traceless condition on the leading field $\symAf$, together with the usual tracelessness condition on the gauge parameter.

\subsection{Summary}
The existence of the Bonelli charges provides us with a systematic decomposition to find the smallest BV complex in tensionless theory. The decomposition can be schematically explained using the following figure.

\begin{figure}[H]
\begin{center}
\begin{tikzpicture}[
  fullbox/.style={
    rectangle, rounded corners=5pt,
    draw, line width=2pt, 
     font=\large\bfseries,
    minimum width=9.5cm, minimum height=1.1cm, align=center
  },
  stepbox/.style={
    rectangle, rounded corners=4pt,
    draw, line width=1.2pt, fill=white,
    font=\normalsize,
    minimum width=9.5cm, minimum height=1.0cm, align=center
  },
  finalbox/.style={
    rectangle, rounded corners=5pt,
    draw, line width=2pt, fill=white,
    font=\normalsize\bfseries,
    minimum width=9.5cm, minimum height=1.0cm, align=center
  },
  opnode/.style={
    rectangle, rounded corners=3pt,
    fill=OperGrey, draw=ArrowGrey!40, line width=0.8pt,
    font=\small\itshape, text=ArrowGrey,
    minimum height=0.65cm, minimum width=7cm, align=center
  },
  arr/.style={-{Stealth[length=4.5pt,width=3.5pt]},
              line width=1.3pt},
  ann/.style={font=\small, align=right, anchor=east}
]

\def\vgap{4 mm}   
\def\ogap{5mm}   

\node[fullbox] (S0) at (0,0)
  { $\mathcal{H}$};
\node[ann] at ($(S0.west)+(-0.4,0)$)
  {\parbox{3.5cm}{\textbf{Step -1}\\[1pt]BOSFT vector Space}};

\node[opnode, below=\vgap of S0] (O1)
  {Apply\; $\levelnumber$\enspace with eigenvalues $N \in \mathbb{N}_0$};
\draw[arr] (S0.south) -- (O1.north);

\node[stepbox, below=\ogap of O1] (S1)
  {$\mathcal{H} \;=\;
    \displaystyle\bigoplus_{N\in\mathbb{N}_0} \levelnvectorspace{N}$};
\draw[arr] (O1.south) -- (S1.north);
\node[ann] at ($(S1.west)+(-0.4,0)$)
  {\parbox{3.5cm}{\textbf{Step 0}\\[1pt]Level-$N$ vector Space}};

\node[opnode, below=\vgap of S1] (O2)
  {Cartan generators $\implies$ Apply\; partition of level number $N$
   };
\draw[arr] (S1.south) -- (O2.north);

\node[stepbox, below=\ogap of O2] (S2)
  {$\levelnvectorspace{N} \;=\;
    \displaystyle\bigoplus_{{\bf{p}}\, \vdash N} \mathcal{H}_{N, {\bf p}}$};
\draw[arr] (O2.south) -- (S2.north);
\node[ann] at ($(S2.west)+(-0.4,0)$)
  {\parbox{3.5cm}{\textbf{Step 1}\\[1pt] Partition-labelled subspace}};

\node[opnode, below=\vgap of S2] (O3)
  {Graded Young symmmetrizer};
\draw[arr] (S2.south) -- (O3.north);

\node[stepbox, below=\ogap of O3] (S3)
  {$\mathcal{H}_{N, {\bf p}} \;=\;
    \displaystyle\bigoplus_{\lambda\vdash \textrm{Length}({\bf p})} \ytmultiplet{N}{p}{\lambda}$};
\draw[arr] (O3.south) -- (S3.north);
\node[ann] at ($(S3.west)+(-0.4,0)$)
  {\parbox{3.5cm}{\textbf{Step 2}\\[1pt] YT multiplet}};

\node[opnode, below=\vgap of S3] (O4)
  {Trace generators $\implies$ Remove (super-)trace
   };
\draw[arr] (S3.south) -- (O4.north);

\node[finalbox, below=\ogap of O4] (S4)
  {$\ytmultiplet{N}{p}{\lambda} \;=\;
    \displaystyle\bigoplus_{\textrm{ trace decendants}} \tlytmultiplet{N}{p}{\lambda}$};
\draw[arr] (O4.south) -- (S4.north);
\node[ann ] at ($(S4.west)+(-0.4,0)$)
  {\parbox{3.7cm}{\textbf{Step 3}\\[1pt]Traceless YT multiplet\\(Minimal BV complex)}};
\end{tikzpicture}
\end{center}
\caption{Decomposition of BOSFT vector space using the Bonelli charges. The last step is carried out explicitly for $\lambda=(\spin)$.}
\label{fig:decomposition}
\end{figure}
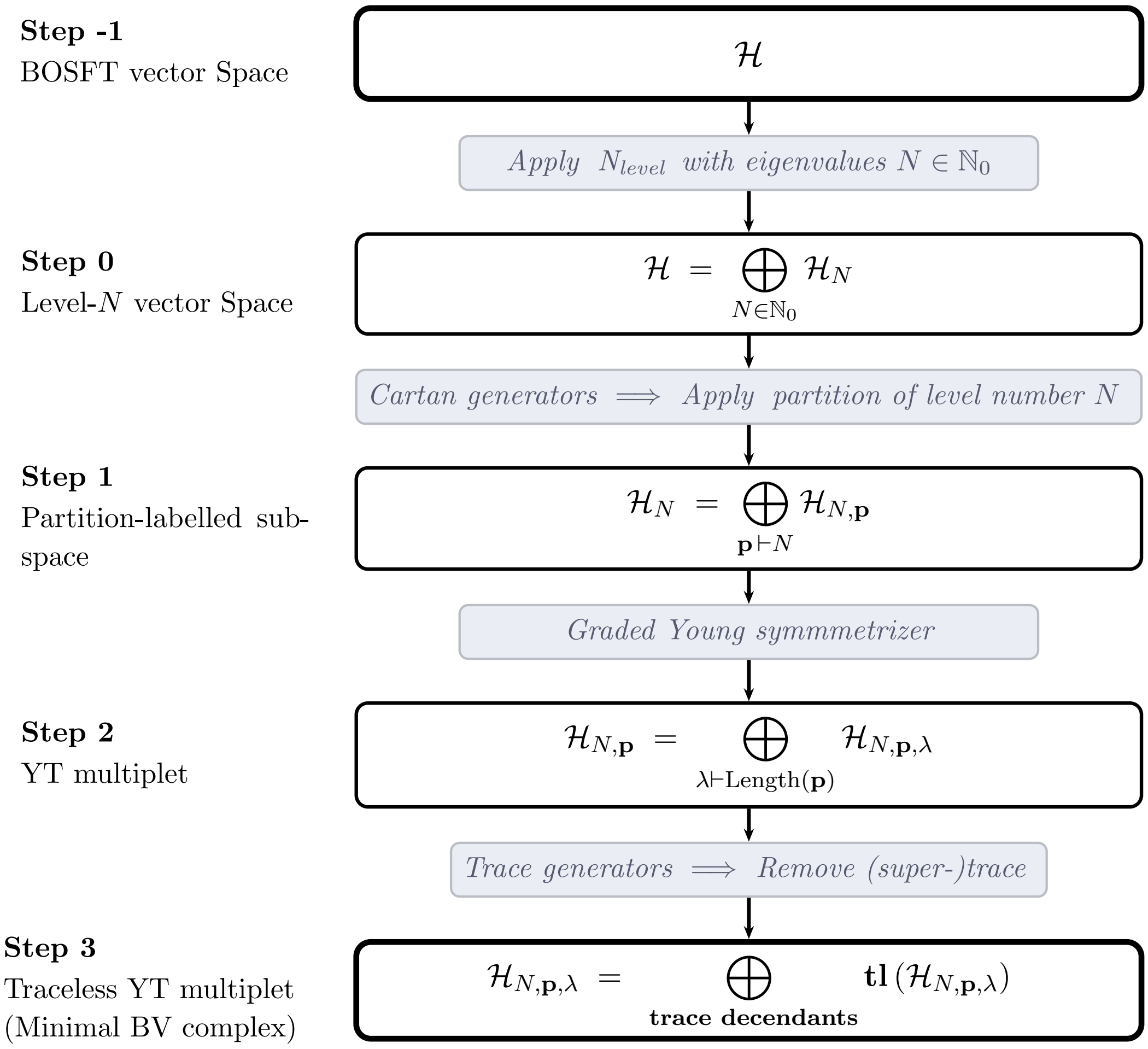


In spacetime language, for the symmetric shapes these blocks are the massless Fronsdal systems \cite{Fronsdal:1978rb}; for mixed shapes we expect Labastida systems \cite{Labastida:1986ft,Labastida:1989ir}, as established in a related BRST setting in \cite{Alkalaev:2008gi}.



\section{Conclusion}

\label{sec:conclusion}

In this work we studied the organization of the tensionless open string
field into BRST-invariant subspaces. In this paper we have given the principles to decompose the tensionless BV complex, using the graded Young tableau structure, into the smallest BV blocks that the Bonelli charges can resolve.  Although the full string field at a given oscillator level contains many fields which appear to mix with one another, the tensionless BRST operator preserves smaller invariant subsectors.  These minimal blocks provide a natural string field theoretic origin of the irreducible higher-spin complexes which appear in spacetime formulations. A key point in our analysis is the role of the Bonelli  charges.  The diagonal charges ($h_{nn}$) characterize the occupation numbers and hence label the oscillator content of the multiplet, while the non-diagonal charges ($h_{mn}$)
relate different oscillator realizations of the same graded Young-tableau
structure.  In spacetime terms, this means that the same higher-spin system
can be represented in different oscillator bases, but these different
realizations lead to equivalent field complexes and the same spacetime
dynamics.  Thus the extra charges explain why apparently distinct sectors of
the string field can give rise to the same irreducible higher-spin action.

We explicitly computed gauge-invariant action for symmetric spacetime fields, they match with the results by \cite{Sagnotti:2003qa} and \cite{Asano:2013rka}. We also computed the gauge-invariant action for antisymmetric spacetime fields, which matches \cite{Asano:2013rka}.

Now we are in a position to compare our work with \cite{Asano:2013rka} in more detail. In that work, the authors found the action for the massless fields and for that they considered the $n$-fold tensor product of BOSFT vector space and imposed Young projectors on the labels of the copies. In this work, our key goal is to decompose the BV complex of BOSFT; we are not in the tensor product vector space. Asano-Kato considered the young projectors acting only on the Lorentz indices. By contrast, in tensionless BOSFT the matter and ghost oscillators belonging to a given oscillator family form $\mathbb U_m$, so that the relevant permutation symmetry is a \emph{graded} Young symmetry acting intrinsically within the original BV complex.

Second, fixing a Young diagram does not in general isolate an irreducible
massless higher-spin representation.  It fixes the permutation symmetry of the
tensor, but does not remove its metric traces.  For example, the totally
symmetric sector obtained in \cite{Asano:2013rka} is equivalent to the
reducible symmetric triplet system and therefore contains
\begin{equation}
	s,\qquad s-2,\qquad s-4,\qquad\ldots ,
\end{equation}
rather than a single Fronsdal spin-$s$ representation.  The further
projection onto an irreducible higher-spin sector requires trace conditions.
In the present construction these arise intrinsically from the
BRST-compatible Bonelli operators,
\begin{equation}
	l_{(mn)}\ket{\Psi}=0,
	\qquad
	[\tlQB,l_{(mn)}]=0,
\end{equation}
so that the traceless states themselves form a BV subcomplex.  Thus the Asano--Kato construction provides a systematic way of obtaining free higher-spin gauge theories of prescribed Young symmetry from an enlarged string field space, whereas our aim is to decompose the original tensionless BV complex itself into graded Young sectors and subsequently into its smallest traceless, irreducible BV blocks.

Overall, the picture that emerges is that the tensionless string field is not
an unstructured collection of component fields.  Instead, it decomposes into
minimal BRST-invariant higher-spin complexes labelled by graded
Young-tableau data, with additional Bonelli charges relating different
oscillator realizations of the same spacetime system.  This provides a useful
bridge between the algebraic structure of string field theory and the
spacetime formulation of irreducible higher-spin fields. 

\paragraph{Acknowledgements}

We are thankful to R.~Loganayagam and Ashoke Sen for useful discussions. We are also thankful to Giulio Bonelli, Debashis Ghoshal, Martin Schnabl and  Barton Zwiebach for helpful comments.
	BB gratefully acknowledges support from IISER Bhopal through the PhD fellowship, and RS gratefully acknowledges support from CSIR.
	BB thanks the organizers of the IISERB Physics In-house Symposium 2026 and of the black hole conference in IISER Pune for the opportunity to present preliminary results from this work as a poster, and IMSc for hospitality during the work and for the opportunity to present it there.
	RS thanks ICTP for the opportunity to present a preliminary version of this work at the Superstring School 2026, ICTS and IISc for hospitality during the work and for the opportunity to present a preliminary version of it, and the organizers of NSM 2026, where part of this work was presented.
	BB and RS also thank the organizers of the WSTSFT school and conference at ICTS, where some of the results were presented.



Finally, we are grateful to the people of India for their generous support
for research in basic sciences.

\paragraph{AI disclosure.}
The large language models Claude Fable~5.2 and Claude Opus~5.5 (Anthropic) were used to check and proofread the manuscript and to assist with its \LaTeX\ typesetting. The proof of the maximality of the Bonelli charges in appendix~\ref{app:maximality} was developed with the help of these models. The authors take full responsibility for the content of this paper.


%
\appendix


\section{Notation and convention}
\renewcommand{\arraystretch}{1.3}
\begin{longtable}{ll}
	$\eta_{\mu\nu}=\operatorname{diag}(-1,1,\ldots,1)$ & Spacetime metric \\
	$d$ & Spacetime dimension ($d=26$ only for the tensile theory) \\
	$\mu,\nu$ & Lorentz indices \\
	$k_\mu$ & Momentum \\
	$\boldsymbol{\alpha}_n^\mu,\ \boldsymbol{b}_n,\ \boldsymbol{c}_n$ & Unscaled oscillators \\
	$\alpha_n^\mu,\ b_n,\ c_n$ & Scaled oscillators \\
	$\mathbb U_r$ & $\big(\alpha_{-r}^{\mu},\, b_{-r},\, c_{-r}\big)$ \\
	$\gh_W$ & Worldsheet ghost number \\
	$\gh_S$ & Spacetime ghost number \\
	$\QB$ & Tensile BRST operator \\
	$\tlQB$ & Tensionless BRST operator \\
	$h_{mn},\ l_{(mn)},\ l^\dagger_{(mn)}$ & Bonelli charges \\
	$\spin$ & Number of boxes in the Young diagram \\
	$\GYTLength$ & Number of boxes in the graded Young tableau \\
	$\LevelNo$ & Level \\
	$\RealityFactor_{(x)},\ \RealityFactorBar_{(x)}$ & Reality factors \\
	bpz & BPZ conjugate \\
	sym & Symmetric \\
	antisym & Antisymmetric \\
	YT & Young tableau \\
	ST & Sagnotti--Tsulaia \\
	LMF & Lagrange multiplier field\\
\end{longtable}
\renewcommand{\arraystretch}{1}

\section{General discussion on reality factors}\label{RealityFactors}
String field component $\ket{\psi}$ is called real if the BPZ conjugate of the field is equal to the hermitian conjugate,
\begin{align}
	\text{bpz}\left(\ket{\psi}\right)=\ket{\psi}^\dagger
\end{align}
and the same string field is called imaginary if the BPZ conjugate of the fields is negative of the hermitian conjugate,
\begin{align}
	\text{bpz}\left(\ket{\psi}\right)=-\ket{\psi}^\dagger
\end{align}
Further the BPZ conjugate and hermitian conjugate of various oscillator modes takes the following form,
\begin{align}
	\text{bpz}\left(b_n\right)&=\left(-1\right)^n b_{-n}, & \text{bpz}\left(\alpha_n^\mu\right)&=\left(-1\right)^{n+1}\alpha_{-n}^\mu, & \text{bpz}\left(c_n\right)&=\left(-1\right)^{n+1}c_{-n}\\
	b_n^\dagger&=b_{-n}, & \left(\alpha_n^\mu\right)^\dagger&=\alpha_{-n}^\mu, & c_n^\dagger&=c_{-n}
 \end{align}
Along with the following fact that,
\begin{align}
	\text{bpz}\left(u_i v_j\right) &= \left(-1\right)^{|u_i||v_j|} \text{bpz}\left(v_j\right) \text{bpz}\left(u_i\right)
\end{align}
where $u_i \in \mathbb{U}_{n_i}$, $v_j \in \mathbb{U}_{n_j}$. Together these equations give us a straightforward way to compute and see if a given string field is real/imaginary; depending on that, a needed reality factor ($\iimg$ or identity) is multiplied to the string field component to make it imaginary or real. When the mode values are explicitly given as integers this computation is unambiguous, but when for our case where we have considered some general occupation patterns, we need to make some choices. Before that we first define the real and imaginary string field reality factors as given by,
\begin{align*}
	&\RealityFactor_{(x)},& \RealityFactorBar_{(x)}, & & \text{where $x$ is some integer}
\end{align*}
where the unbar one is for real and the bar one is for imaginary string field respectively. The choices that one has to make are of the following form,
\begin{align}
	\frac{\RealityFactor_{(x+1)}}{\RealityFactor_{(x)}} &= \iimg, & \frac{\RealityFactorBar_{\left(x\right)}}{\RealityFactor_{\left(x\right)}} &= \iimg
\end{align}
These two equations fixes all the necessary details corresponding to the reality factors depending on if the fields are desired to be real or imaginary. The ambiguity that remains with these choices is that of an overall phase factor in the reality condition when directly computed for some specific integer values of the occupation pattern. This overall factor is fixed by requiring the string field to be real and does not affect the relative factors, so we make the above choice and perform our computations.




\section{Symmetric YT multiplet in more details} \label{app:completelysymmsector}
Here we fill in some of the details in the computation of the completely symmetric sector that we skipped in the main text.
 
\subsection{Action of the tensionless BRST operator on the symmetric YT states}
As we have seen the symmetric string fields ghost number zero and one are given by \eqref{sym-gh0} and \eqref{sym-gh1} respectively. To find the quadratic action and gauge transformations, one has to find how the tensionless BRST operator acts on the respective string field components. For this one, one has to use the explicit definition of the symmetric string fields, and exploit the relations as given in \eqref{AlgebraWithTensionlessBRSTOp}. Let us consider them one by one:
\begin{itemize}
	\item First looking at the ghost number zero state we find the following when the $\tlQB$ acts on it,
	\begin{align}
		\tlQB \varphi_{\mu_1\dots\mu_{\spin-1}}(k)	\symketOmega{\spin-1}{1}{0}{\mu} &= -\left(\spin-1\right) k^{\mu_{\spin-1}} \varphi_{\mu_1\dots\mu_{\spin-1}}(k)\symketOmega{\spin-2}{1}{1}{\mu}\nonumber\\
		&\phantom{=} + k_{(\mu_\spin} \varphi_{\mu_1\dots\mu_{\spin-1})}(k) \symketOmega{\spin}{0}{0}{\mu}\nonumber\\
		&\phantom{=} - k^2 \, \varphi_{\mu_1\dots\mu_{\spin-1}}(k)\symketcOmega{\spin-1}{1}{0}{\mu} \label{qb-on-sym-gh0}
	\end{align}
	\item For the ghost number one string field, we have three components. Let us again consider them one by one:
	\begin{itemize}
		\item Firstly we have the following string field component,
		\begin{align}
			\tlQB \symAf_{\mu_1\dots\mu_{\spin}} (k) \symketOmega{\spin}{0}{0}{\mu} &= \spin \, k^{\mu_{\spin}} \symAf_{\mu_1\dots\mu_{\spin}}(k) \symketOmega{\spin-1}{0}{1}{\mu}\nonumber\\
			&\phantom{=} + k^2 \, \symAf_{\mu_1\dots\mu_{\spin}} (k) \symketcOmega{\spin}{0}{0}{\mu} 
		\end{align}
		\item Then we have the following string field component\footnote{Please note that the new $c$ mode that comes under the action of the BRST operator is assumed to sit at the very end.},
		\begin{align}
			\tlQB \symBf_{\mu_1\dots\mu_{\spin-2}} (k) \symketOmega{\spin-2}{1}{1}{\mu} &= \left(\spin-2\right)k^{\mu_{\spin-2}}\symBf_{\mu_1\dots\mu_{\spin-2}}(k) \symketOmega{\spin-3}{1}{2}{\mu}\nonumber\\
			&\phantom{=} + k_{\mu_{\spin-1}}\symBf_{\mu_1\dots\mu_{\spin-2}} (k) \symketOmega{\spin-1}{0}{1}{\mu}\nonumber\\
			&\phantom{=} + k^2 \, \symBf_{\mu_1\dots\mu_{\spin-2}}(k) \symketcOmega{\spin-2}{1}{1}{\mu}
		\end{align}
		Here the first term is zero as the symmetrization of two odd operators vanishes. So we finally get to the following expression,
		\begin{align}
			\tlQB \symBf_{\mu_1\dots\mu_{\spin-2}} \symketOmega{\spin-2}{1}{1}{\mu} &= k_{\mu_{\spin-1}}\symBf_{\mu_1\dots\mu_{\spin-2}}(k) \symketOmega{\spin-1}{0}{1}{\mu}\nonumber\\
			&\phantom{=} + k^2 \, \symBf_{\mu_1\dots\mu_{\spin-2}}(k) \symketcOmega{\spin-2}{1}{1}{\mu}
		\end{align}
		\item Lastly we have the following term,
		\begin{align}
			\tlQB \mathcal{D}_{\mu_1\dots\mu_{\spin-1}}(k)\symketcOmega{\spin-1}{1}{0}{\mu} &=  -\left(\spin-1\right)k^{\mu_{\spin-1}}\mathcal{D}_{\mu_1\dots\mu_{\spin-1}}(k)\symketcOmega{\spin-2}{1}{1}{\mu}\nonumber\\
			&\phantom{=} + k_{\mu_\spin}  \mathcal{D}_{\mu_1\dots\mu_{\spin-1}}(k)\symketcOmega{\spin}{0}{0}{\mu}\nonumber\\
			&\phantom{=} + \mathcal{D}_{\mu_1\dots\mu_{\spin-1}}(k)\symketOmega{\spin-1}{0}{1}{\mu}
		\end{align}
	\end{itemize}
\end{itemize}
\subsection{Non-vanishing BPZ products}
Next we provide with some of the details of the computation for the BPZ inner product. For the computation of the classical action we start with the ghost number one string field and then act by the BRST operator as shown before. What we need to consider is the BPZ product between two most general symmetric string field component. Symmetric states as we have already seen are highly restrictive, as symmetrization of two grassmann odd operators vanishes. Exploiting this fact one finds three kinds of non-vanishing BPZ products (the second and third items below are of the same kind), 
\begin{itemize}
	\item $\symbraOmega{\spin}{0}{0}{\mu}$ with $\symketcOmega{\spin}{0}{0}{\mu}$
	\item $\symbraOmega{\spin-1}{1}{0}{\mu}$ with $\symketcOmega{\spin-1}{0}{1}{\mu}$ 
	\item $\symbracOmega{\spin-1}{1}{0}{\mu}$ with $\symketOmega{\spin-1}{0}{1}{\mu}$
	\item $\symbraOmega{\spin-2}{1}{1}{\mu}$ with $\symketcOmega{\spin-2}{1}{1}{\mu}$
\end{itemize}	
where we again assume that the states has same occupation patterns in the corresponding bra and when performing the BPZ products. Further we also choose the following normalization for the string fields components,
\begin{align}
	\mathcal{N}_{f} &= \frac{1}{\sqrt{\mathcal{N}_{\Omega}}} \frac{1}{\sqrt{\prod_{k} \mathcal{N}_k!}}\label{StringFieldNormalization}
\end{align}
where $\mathcal{N}_k$ are the degeneracies of $n_k$ and $\mathcal{N}_{\Omega}$ comes from our definition in \eqref{tlessBOSFT15}. This normalization is chosen such that the BPZ product between two string field doesn't depend on the mode multiplicity. Considering all these we find the following set of non-vanishing BPZ product between the symmetric string field components,
\begin{itemize}
	\item Consider first the following two with appropriate normalization,
	\begin{align}
		\bra{A}&= \mathcal{N}_{f}\, A_{\mu_1\dots\mu_{\spin}}(k')\symbraOmega{\spin}{0}{0}{\mu}, & \ket{B} &=\mathcal{N}_{f}\, B_{\mu_1\dots\mu_{\spin}}(k)\symketcOmega{\spin}{0}{0}{\mu}
	\end{align}	
	Please note that both the states will have the same normalization as they have the same partition data, this follows for all the other states belonging to a given multiplet. Then the BPZ product is given by the following,
	\begin{align}
		\langle A|B\rangle  &= - A_{\mu_1\dots\mu_{\spin}}(-k)B^{\mu_1\dots\mu_{\spin}}(k)\label{bpz-prod-1}
	\end{align}
	To elaborate more, consider the following simple example when $\spin=2$ and $n_i<0$, 
	\begin{align}
		\symAf_{\mu_1\mu_2} \left(k\right)\ket{\chi_{\text{sym}}^{\mu_1\mu_2}(0,0)} &=  \frac{1}{2!} \symAf_{\mu_1\mu_2}\left(k\right)\left(\alpha^{\mu_1}_{n_1}\alpha^{\mu_2}_{n_2} + \alpha^{\mu_2}_{n_1}\alpha^{\mu_1}_{n_2}\right)\ket{\Omega}\\
		&= \frac{1}{2!} \left(\symAf_{\mu_1\mu_2}\left(k\right)\alpha^{\mu_1}_{n_1}\alpha^{\mu_2}_{n_2} + \symAf_{\mu_2\mu_1}\left(k\right)\alpha^{\mu_1}_{n_1}\alpha^{\mu_2}_{n_2}\right)\ket{\Omega}\\
		&=	 \symAf_{\mu_1\mu_2}\left(k\right) \alpha^{\mu_1}_{n_1}\alpha^{\mu_2}_{n_2}\ket{\Omega}
	\end{align}
	Here the field $\symAf_{\mu_1\mu_2} \left(k\right)$ is symmetric. The BPZ product then takes the following form (considering all the modes are distinct else the chosen normalization takes care of the extra factors),
	\begin{align}
		\langle A|B\rangle  &= - \left(2\pi\right)^{26} \int \frac{\dd[26]{k'}}{\left(2\pi\right)^{26}} \int \frac{\dd[26]{k}}{\left(2\pi\right)^{26}} A_{\mu_1\mu_{2}}(k')B_{\nu_1\nu_{2}}(k) \eta_{\mu_1\nu_1}\eta_{\mu_2\nu_2} \delta\left(k'+k\right)\\
		\Rightarrow \langle A|B\rangle  &= -   \int \frac{\dd[26]{k}}{\left(2\pi\right)^{26}} A_{\mu_1\mu_{2}}(-k)B^{\mu_1\mu_{2}}(k) 
 	\end{align}
 	where we have explicitly written all the momentum integrals for demonstration. Please note that the overall normalization is chosen to be unity in \cref{bpz-prod-1}.
	\item Next considering the following states with appropriate normalization,
	\begin{align}
		\bra{A} &= \mathcal{N}_{f}\, A_{\mu_1\dots\mu_{\spin-1}}(k')\symbraOmega{\spin-1}{1}{0}{\mu}, & \ket{B} &=\mathcal{N}_{f}\, B_{\mu_1\dots\mu_{\spin-1}}(k)\symketcOmega{\spin-1}{0}{1}{\mu}
	\end{align}
	gives us the following,
	\begin{align}
		\langle A|B\rangle &= - \frac{1}{\spin} A_{\mu_1\dots\mu_{\spin-1}}(-k)B^{\mu_1\dots\mu_{\spin-1}}(k)
	\end{align}
	and the other conjugate pair also gives the same BPZ product. 
	\item The last possible non-vanishing BPZ product takes the following form with appropriate normalization,
	\begin{align}
		\bra{A}&=\mathcal{N}_{f}\, A_{\mu_1\dots\mu_{\spin-2}}(k')\symbraOmega{\spin-2}{1}{1}{\mu}, & \ket{B} &=\mathcal{N}_{f}\, B_{\mu_1\dots\mu_{\spin-2}}(k)\symketcOmega{\spin-2}{1}{1}{\mu}
	\end{align}
	The BPZ product takes the following form,
	\begin{align}
		\langle A|B\rangle&=  \frac{1}{\spin\left(\spin-1\right)} A_{\mu_1\dots\mu_{\spin-2}}(-k)B^{\mu_1\dots\mu_{\spin-2}}(k)
	\end{align}
	It is important to note the difference in sign in the above BPZ product as compared with the other BPZ products. It comes in from the explicit computation and the source of it lies in the Grassmann odd properties of the $b$ and $c$ modes. 
	
\end{itemize}
To derive these we have used the oscillator algebra of the scaled oscillators, along with the only non-vanishing BPZ product. We have used these BPZ products extensively in our computations.
\subsection{Gauge transformation}
To find the gauge transformation we start with the most general ghost number zero state for the symmetric multiplet with proper reality factors, which takes the following form,
\begin{align}
	\ket{\Phi}&= \mathcal{N}_{f}\, \RealityFactorBar_{\left(\GYTLength+\LevelNo\right)}\varphi_{\mu_1\dots\mu_{\spin-1}}(k)	\symketOmega{\spin-1}{1}{0}{\mu} 
\end{align}
where
\begin{equation}
	\LevelNo=\sum_f n_f,
	\qquad
	\GYTLength=\text{number of boxes in the graded Young tableau}.
\end{equation}
Now we recall that the gauge transformation is defined in the following manner,
\begin{align}
	\delta\ket{\Psi} &= \mlQB \ket{\Phi} 
\end{align}
where the $\ket{\Psi}$ is the ghost number one symmetric string field. We have already seen in \eqref{qb-on-sym-gh0} the action of tensionless BRST operator on the ghost number zero string field, so what remains to be done in the above equation is equating the spacetime field components from different oscillator mode structure from both sides after considering proper reality factors. Thus giving us the following relations,
\begin{align}
	\delta \symAf_{\mu_1\mu_2\dots\mu_\spin}\left(k\right) &=  \frac{\RealityFactorBar_{\left(\GYTLength+\LevelNo\right)}}{\RealityFactor_{\left(\GYTLength + \LevelNo\right)}} k_{(\mu_\spin}\varphi_{\mu_1\mu_2\dots\mu_{\spin-1})}(k)\\
	\delta \symBf_{\mu_1\mu_2\dots\mu_{\spin-2}} \left(k\right)&= 	\frac{\RealityFactorBar_{\left(\GYTLength+\LevelNo\right)}}{\RealityFactor_{\left(\GYTLength+\LevelNo\right)}}\left( \spin-1\right)k^{\mu_{\spin-1}}\varphi_{\mu_1\mu_2\dots\mu_{\spin-1}}(k)\\
	\delta \mathcal{D}_{\mu_1\mu_2\dots\mu_{\spin-1}} \left(k\right)&= - \frac{\RealityFactorBar_{\left(\GYTLength+\LevelNo\right)}}{\RealityFactor_{\left(\GYTLength+\LevelNo-1\right)}} k^2\varphi_{\mu_1\mu_2\dots\mu_{\spin-1}}(k)
\end{align}
Further to simplify the above equations we use the properties of reality factors as spelled out in appendix~\ref{RealityFactors}, to get to the following equations,
\begin{align}
	\delta \symAf_{\mu_1\mu_2\dots\mu_\spin}\left(k\right) &=  \iimg \, k_{(\mu_\spin}\varphi_{\mu_1\mu_2\dots\mu_{\spin-1})}(k)\\
	\delta \symBf_{\mu_1\mu_2\dots\mu_{\spin-2}}\left(k\right) &= 	\iimg \left( \spin-1\right)k^{\mu_{\spin-1}}\varphi_{\mu_1\mu_2\dots\mu_{\spin-1}}(k)\\
	\delta \mathcal{D}_{\mu_1\mu_2\dots\mu_{\spin-1}}\left(k\right) &= k^2\varphi_{\mu_1\mu_2\dots\mu_{\spin-1}}(k)
\end{align}
From here we then go to the position coordinates to get to the gauge transformations as given in \eqref{symAfieldGT}, \eqref{symBfieldGT}, and \eqref{symDfieldGT}.

\subsection{Removing LMF}
In removing the LMF we use the following equations,
	\begin{align}
		\partial_{(\mu_1} B_{\mu_2\mu_3\dots\mu_{\spin-1})} \partial^{(\mu_1} B^{\mu_2\mu_3\dots\mu_{\spin-1})} &= \frac{1}{\spin-1}\left(\partial_{\mu_1}B_{\mu_2\dots\mu_{\spin-1}}\right)^2 \nonumber\\
		&\phantom{=}+\frac{\spin-2}{\spin-1}\partial_{\mu_1}B_{\mu_2\dots\mu_{\spin-1}}\partial^{\mu_2}B^{\mu_1\mu_3\dots\mu_{\spin-1}}\label{sym-help-eq-removeLMF}
\end{align}
Eliminating the LMF gives us the action in terms of the two dynamical fields $\symAf$ and $\symBf$ as given in \eqref{symmultiplet-position-action-without-LMF}.

\subsection{Fronsdal action \cite{Fronsdal:1978rb}}\label{Fronsdal-action-details}
We have found that the action that we get after removing the LMFs in \eqref{symmultiplet-position-action-without-LMF}, has two dynamical fields $\symAf_{\mu_1\dots\mu_{\spin}}$ and $\symBf_{\mu_1\dots\mu_{\spin-2}}$. But when we further impose the BRST compatible traceless condition given by $\ker{\left(l_{(n_1n_2)}\right)}$, we see that the two string fields get related by \eqref{BInTermsOfTraceA} and also we get the traceless condition on $\symBf$ field and the gauge parameter. As we have seen this consequently imposes the double traceless condition of the $\symAf$, thus giving us the Fronsdal fields. Imposing these field redefinitions explicitly on equation \eqref{symmultiplet-position-action-without-LMF} gives,
\begin{align}
	 	\mathcal{S}_\text{sym} &=  \frac{1}{2}\int\dd[d]{x}\Bigg[\symAf^{\mu_1\dots\mu_\spin}\square \symAf_{\mu_1\dots\mu_\spin}+\spin\left(\partial^{\mu_\spin} \symAf_{\mu_1\dots\mu_{\spin-1}\mu_\spin}\right)^2 \nonumber\\
	 	&\phantom{=} - \spin\left(\spin-1\right) \partial_{\mu_1} \symAf'_{\mu_2\mu_3\dots\mu_{\spin-1}} \partial_{\mu_\spin} \symAf^{\mu_1\dots\mu_{\spin-1}\mu_\spin}- \frac{\spin\left(\spin-1\right)}{2} \symAf'_{\mu_1\mu_2\dots\mu_{\spin-2}}\square \symAf'^{\mu_1\mu_2\dots\mu_{\spin-2}} \nonumber\\
	 	&\phantom{=}+\frac{\spin\left(\spin-1\right)\left(\spin-2\right)}{4}\partial_{\mu_1}\symAf'_{\mu_2\dots\mu_{\spin-1}}\partial^{\mu_2}\symAf'^{\mu_1\mu_3\dots\mu_{\spin-1}}\Bigg]
\end{align}
where we have denoted the trace of $\symAf_{\mu_1\dots\mu_{\spin}}$ as $\symAf'_{\mu_1\dots\mu_{\spin-2}}$. This is exactly what one gets when one expands the Fronsdal action.



\section{Antisymmetric YT multiplet in more details}
\label{appendix:antiYTsector}
Here we give some of the details of the computation for the antisymmetric sector.
\subsection{Action of the tensionless BRST operator}
The most general ghost number one string field in the completely antisymmetric sector can be written as,
\begin{equation}
	\begin{aligned}
		\ket{\Psi}
		={}&\mathcal{N}_f
		\sum_{j=0}^{\lfloor \spin/2\rfloor}
		A^{(2j)}_{\mu_1\ldots\mu_{\spin-2j}}(k)\,
		\antisymketOmega
		{\spin-2j}
		{j}
		{j}
		{\mu}
		\\
		&+\mathcal{N}_f
		\sum_{j=0}^{\lfloor (\spin-1)/2\rfloor}
		\overline{A}^{(2j+1)}_{\mu_1\ldots\mu_{\spin-2j-1}}(k)\,
		\antisymketcOmega
		{\spin-2j-1}
		{j+1}
		{j}
		{\mu}.
	\end{aligned}
\end{equation}
Here \(A^{(2j)}\) denotes the dynamical fields, while \(\overline{A}^{(2j+1)}\) denotes the Lagrange multiplier fields. The integer \(j\) directly counts the number of \(c\)-ghost oscillators in each sector, with the corresponding number of \(b\)-ghost oscillators fixed by the ghost number one condition. And $\mathcal{N}_f$ is the same normalization as used for the case of symmetric string field components in \eqref{StringFieldNormalization}, which for this case (when the partition data has all distinct mode numbers) is given as $\frac{1}{\sqrt{\mathcal{N}_\Omega}}$.

\subsubsection{Reality factors}

The BPZ conjugation of the two classes of basis states differs by one additional sign. For the dynamical field sector, corresponding to \(i=2j\), the total BPZ sign is
\begin{equation}
	(-1)^{\LevelNo+\GYTLength},
\end{equation}
where
\begin{equation}
	\LevelNo=\sum_f n_f,
	\qquad
	\GYTLength=\text{number of boxes in the graded Young tableau}.
\end{equation}
The corresponding reality factor is therefore
\begin{equation}
	\RealityFactor_{(\LevelNo+\GYTLength)}.
\end{equation}
For the LMF sector, corresponding to \(i=2j+1\), the additional \(c_0\) insertion shifts the BPZ sign by one unit,
\begin{equation}
	(-1)^{\LevelNo+\GYTLength+1},
\end{equation}
and hence the corresponding reality factor is
\begin{equation}
	\RealityFactor_{(\LevelNo+\GYTLength+1)}.
\end{equation}
The string field with the appropriate reality factors is therefore
\begin{equation}
	\begin{aligned}
		\ket{\Psi}
		={}&
		\RealityFactor_{(\LevelNo+\GYTLength)}\, \mathcal{N}_f
		\sum_{j=0}^{\lfloor \spin/2\rfloor}
		A^{(2j)}_{\mu_1\ldots\mu_{\spin-2j}}(k)\,
		\antisymketOmega
		{\spin-2j}
		{j}
		{j}
		{\mu}
		\\
		&+
		\RealityFactor_{(\LevelNo+\GYTLength+1)}\, \mathcal{N}_f
		\sum_{j=0}^{\lfloor(\spin-1)/2\rfloor}
		\overline A^{(2j+1)}_{\mu_1\ldots\mu_{\spin-2j-1}}(k)\,
		\antisymketcOmega
		{\spin-2j-1}
		{j+1}
		{j}
		{\mu}.
	\end{aligned}
\end{equation}
Using
\begin{equation}
	\frac{
		\RealityFactor_{(\LevelNo+\GYTLength+1)}
	}{
		\RealityFactor_{(\LevelNo+\GYTLength)}
	}
	=
	\iimg,
\end{equation}
Only the relative phase between the two sectors is needed for the component action; the common phase is fixed by the reality condition, see appendix~\ref{RealityFactors}. So, we remove the common overall factor \(\RealityFactor_{(\LevelNo+\GYTLength)}\). From here on, we therefore use the rescaled string field
\begin{equation}
	\begin{aligned}
		\ket{\Psi}
		={}&\mathcal{N}_f
		\sum_{j=0}^{\lfloor \spin/2\rfloor}
		A^{(2j)}_{\mu_1\ldots\mu_{\spin-2j}}(k)\,
		\antisymketOmega
		{\spin-2j}
		{j}
		{j}
		{\mu}
		\\
		&+
		\iimg\, \mathcal{N}_f
		\sum_{j=0}^{\lfloor(\spin-1)/2\rfloor}
		\overline A^{(2j+1)}_{\mu_1\ldots\mu_{\spin-2j-1}}(k)\,
		\antisymketcOmega
		{\spin-2j-1}
		{j+1}
		{j}
		{\mu},
	\end{aligned}
\end{equation}
and denote it again by \(\ket{\Psi}\).
\subsubsection{Tensionless BRST operator on states}
To construct the quadratic action, we first determine the action of the tensionless BRST operator \(\mlQB\) on the two classes of basis states. For the dynamical sector, one finds
\begin{equation}
	\begin{aligned}
		&A^{(2j)}_{\mu_1\ldots\mu_{\spin-2j}}\,
		\mlQB
		\antisymketOmega
		{\spin-2j}
		{j}
		{j}
		{\mu}
		\\
		={}&
		(\spin-2j)\,
		k^{\mu_{\spin-2j}}
		A^{(2j)}_{\mu_1\ldots\mu_{\spin-2j}}\,
		\antisymketOmega
		{\spin-2j-1}
		{j}
		{j+1}
		{\mu}
		\\
		&+
		j\,
		k_{\mu_{\spin-2j+1}}
		A^{(2j)}_{\mu_1\ldots\mu_{\spin-2j}}\,
		\antisymketOmega
		{\spin-2j+1}
		{j-1}
		{j}
		{\mu}
		\\
		&+
		k^2
		A^{(2j)}_{\mu_1\ldots\mu_{\spin-2j}}\,
		\antisymketcOmega
		{\spin-2j}
		{j}
		{j}
		{\mu}.
	\end{aligned}
\end{equation}
For the LMF sector,
\begin{equation}
	\begin{aligned}
		&\iimg\,
		\overline A^{(2j+1)}_{\mu_1\ldots\mu_{\spin-2j-1}}\,
		\mlQB
		\antisymketcOmega
		{\spin-2j-1}
		{j+1}
		{j}
		{\mu}
		\\
		={}&
		\iimg(\spin-2j-1)\,
		k^{\mu_{\spin-2j-1}}
		\overline A^{(2j+1)}_{\mu_1\ldots\mu_{\spin-2j-1}}\,
		\antisymketcOmega
		{\spin-2j-2}
		{j+1}
		{j+1}
		{\mu}
		\\
		&+
		\iimg(j+1)\,
		k_{\mu_{\spin-2j}}
		\overline A^{(2j+1)}_{\mu_1\ldots\mu_{\spin-2j-1}}\,
		\antisymketcOmega
		{\spin-2j}
		{j}
		{j}
		{\mu}
		\\
		&+
		\iimg(j+1)\,
		\overline A^{(2j+1)}_{\mu_1\ldots\mu_{\spin-2j-1}}\,
		\antisymketOmega
		{\spin-2j-1}
		{j}
		{j+1}
		{\mu}.
	\end{aligned}
\end{equation}
In the last term, \(\mlQB\) converts one \(b\)-oscillator into a \(c\)-oscillator; after restoring the canonical ordering of the completely antisymmetric basis, the resulting \(c\)-oscillator occupies the final ghost slot.

Combining the two sectors gives
\begin{equation}
	\begin{aligned}
		\mlQB\ket{\Psi}
		={}&
		\mathcal{N}_f \sum_{j=0}^{\lfloor\spin/2\rfloor}
		(\spin-2j)\,
		k^{\mu_{\spin-2j}}
		A^{(2j)}_{\mu_1\ldots\mu_{\spin-2j}}\,
		\antisymketOmega
		{\spin-2j-1}
		{j}
		{j+1}
		{\mu}
		\\
		&+\mathcal{N}_f
		\sum_{j=1}^{\lfloor\spin/2\rfloor}
		j\,
		k_{\mu_{\spin-2j+1}}
		A^{(2j)}_{\mu_1\ldots\mu_{\spin-2j}}\,
		\antisymketOmega
		{\spin-2j+1}
		{j-1}
		{j}
		{\mu}
		\\
		&+\mathcal{N}_f
		\sum_{j=0}^{\lfloor\spin/2\rfloor}
		k^2
		A^{(2j)}_{\mu_1\ldots\mu_{\spin-2j}}\,
		\antisymketcOmega
		{\spin-2j}
		{j}
		{j}
		{\mu}
		\\
		&+
		\iimg \, \mathcal{N}_f
		\sum_{j=0}^{\lfloor(\spin-1)/2\rfloor}
		(\spin-2j-1)\,
		k^{\mu_{\spin-2j-1}}
		\overline A^{(2j+1)}_{\mu_1\ldots\mu_{\spin-2j-1}}\,
		\antisymketcOmega
		{\spin-2j-2}
		{j+1}
		{j+1}
		{\mu}
		\\
		&+
		\iimg\, \mathcal{N}_f
		\sum_{j=0}^{\lfloor(\spin-1)/2\rfloor}
		(j+1)\,
		k_{\mu_{\spin-2j}}
		\overline A^{(2j+1)}_{\mu_1\ldots\mu_{\spin-2j-1}}\,
		\antisymketcOmega
		{\spin-2j}
		{j}
		{j}
		{\mu}
		\\
		&+
		\iimg\, \mathcal{N}_f
		\sum_{j=0}^{\lfloor(\spin-1)/2\rfloor}
		(j+1)\,
		\overline A^{(2j+1)}_{\mu_1\ldots\mu_{\spin-2j-1}}\,
		\antisymketOmega
		{\spin-2j-1}
		{j}
		{j+1}
		{\mu}.
		\label{mlQBantiPsi}
	\end{aligned}
\end{equation}
This expression is thus crucial for the computation of the quadratic action for the antisymmetric multiplet. 
\subsection{Non-vanishing BPZ product}
To find the non-vanishing BPZ products for the antisymmetric states, we start with the most general completely antisymmetric states that has the following form,
\begin{equation}
	\ket{A}
	=\mathcal{N}_{f}\,
	A_{\mu_1\ldots\mu_{N_\alpha}}\,
	\antisymketcOmega
	{N_\alpha}{N_b}{N_c}{\mu},
	\qquad
	\bra{B}
	=\mathcal{N}_{f}\,
	B_{\nu_1\ldots\nu_{\overline N_\alpha}}\,
	\antisymbraOmega
	{\overline N_\alpha}{\overline N_b}{\overline N_c}{\nu}.
\end{equation}
A non-vanishing BPZ product requires,
\begin{equation}
	N_\alpha=\overline N_\alpha,
	\qquad
	N_b=\overline N_c,
	\qquad
	N_c=\overline N_b,
\end{equation}
together with matching conjugate oscillator modes.

In the completely antisymmetric sector considered here, the boxes of the graded Young tableau are associated with distinct oscillator modes. This is part of the construction of the multiplet: identifying two oscillator slots would make the corresponding completely antisymmetrized state vanish. Hence the only non-vanishing BPZ products are those for which the bra contains precisely the conjugate set of modes appearing in the ket. The mode Kronecker deltas are then saturated, and one obtains
\begin{equation}
	\langle B|A\rangle
	=
	-
	\frac{N_\alpha!N_b!N_c!}
	{\left(N_\alpha+N_b+N_c\right)!}
	A^{\mu_1\ldots\mu_{N_\alpha}}
	B_{\mu_1\ldots\mu_{N_\alpha}} .
	\label{antisymBPZProductDistinct}
\end{equation}
The factorial prefactor follows directly from the normalization of the completely antisymmetrized graded Young state. This is the BPZ product formula that is used to find the quadratic action. To elaborate more, let us consider, as in the symmetric case, the following simple example when $\spin=2$ and $n_i<0$, 
\begin{align}
	A_{\mu_1\mu_2} \left(k\right)\ket{\chi_{\text{antisym}}^{\mu_1\mu_2}(0,0)}  &=  \frac{1}{2!}	A_{\mu_1\mu_2}\left(k\right)\left(\alpha^{\mu_1}_{n_1}\alpha^{\mu_2}_{n_2} - \alpha^{\mu_2}_{n_1}\alpha^{\mu_1}_{n_2}\right)\ket{\Omega}\\
	&= \frac{1}{2!}	\left(A_{\mu_1\mu_2}\left(k\right)\alpha^{\mu_1}_{n_1}\alpha^{\mu_2}_{n_2} - A_{\mu_2\mu_1}\left(k\right)\alpha^{\mu_1}_{n_1}\alpha^{\mu_2}_{n_2}\right)\ket{\Omega}\\
	&=	A_{\mu_1\mu_2}\left(k\right) \alpha^{\mu_1}_{n_1}\alpha^{\mu_2}_{n_2}\ket{\Omega}
\end{align}
The BPZ product then takes the following form,
\begin{align}
	\langle A|B\rangle  &= - \left(2\pi\right)^{26} \int \frac{\dd[26]{k'}}{\left(2\pi\right)^{26}} \int \frac{\dd[26]{k}}{\left(2\pi\right)^{26}} A_{\mu_1\mu_{2}}(k')B_{\nu_1\nu_{2}}(k) \eta_{\mu_1\nu_1}\eta_{\mu_2\nu_2} \delta\left(k'+k\right)\\
	\Rightarrow \langle A|B\rangle  &= -  \int \frac{\dd[26]{k}}{\left(2\pi\right)^{26}} A_{\mu_1\mu_{2}}(-k)B^{\mu_1\mu_{2}}(k) 
\end{align}
where we have explicitly written all the momentum integrals for demonstration. 

\subsection{Removing LMF}\label{removeAntiLMF}
To substitute these expressions back into the action, we use the identity
\begin{equation}
	\begin{aligned}
		\partial_{[\mu_r}
		A_{\mu_1\ldots\mu_{r-1}]}
		\partial^{[\mu_r}
		A^{\mu_1\ldots\mu_{r-1}]}
		={}&
		\frac{1}{r}
		\left(
		\partial_{\mu_1}
		A_{\mu_2\ldots\mu_r}
		\right)^2
		-
		\frac{r-1}{r}\,
		\partial_{\mu_r}
		A_{\mu_1\ldots\mu_{r-1}}
		\partial^{\mu_1}
		A^{\mu_r\mu_2\ldots\mu_{r-1}},
	\end{aligned}
	\label{AntiDerivativeIdentity}
\end{equation}
valid for any completely antisymmetric rank-\(r\) tensor \(A\). Mixed terms involving \(A^{(2j)}\) and \(A^{(2j+2)}\) vanish after integration by parts, because the two derivatives are symmetric whereas the corresponding tensor indices are antisymmetric.

After eliminating all LMFs and collecting terms with the same dynamical field, the action takes the form
\begin{equation}
	\begin{aligned}
		\mathcal S_{\mathrm{antisym}}
		={}&
		\frac{1}{2}
		\int\dd[d]{x}
		\sum_{j=0}^{\lfloor\spin/2\rfloor}
		\mathcal N^{\mathrm D}_j
		\Bigg[
		A^{(2j)}_{\mu_1\ldots\mu_{\spin-2j}}
		\square
		A^{(2j)\mu_1\ldots\mu_{\spin-2j}}
		\\
		&\hspace{6em}
		+
		(\spin-2j)\,
		\partial^\mu
		A^{(2j)}_{\mu_1\ldots\mu_{\spin-2j-1}\mu}
		\partial_\nu
		A^{(2j)\mu_1\ldots\mu_{\spin-2j-1}\nu}
		\Bigg]
		\\
		&-
		\frac{1}{2}
		\int\dd[d]{x}
		\sum_{j=1}^{\lfloor\spin/2\rfloor}
		\mathcal N^{\mathrm D}_j
		\Bigg[
		A^{(2j)}_{\mu_1\ldots\mu_{\spin-2j}}
		\square
		A^{(2j)\mu_1\ldots\mu_{\spin-2j}}
		\\
		&\hspace{6em}
		+
		(\spin-2j)\,
		\partial^\mu
		A^{(2j)}_{\mu_1\ldots\mu_{\spin-2j-1}\mu}
		\partial_\nu
		A^{(2j)\mu_1\ldots\mu_{\spin-2j-1}\nu}
		\Bigg],
		\label{ActionForAntisymmetric1}
	\end{aligned}
\end{equation}
where $\mathcal N^{\mathrm D}_j$ is defined  in \eqref{AntiDynamicalNormalization}.

The two sums are identical for every \(j\geq1\). Hence all lower-rank fields
\begin{equation}
	A^{(2)},\,
	A^{(4)},\,
	A^{(6)},\ldots
\end{equation}
cancel pairwise. Only the \(j=0\) term survives, corresponding to the original rank-\(\spin\) field \(A^{(0)}\). Since \(\mathcal N^{\mathrm D}_0=1\), the action reduces to \eqref{ActionForAntisymmetric2}.

	\section{Maximality of the Bonelli charges}\label{app:maximality}
	In this appendix we show that the Bonelli charges $l_{(mn)}$, $l^\dagger_{(mn)}$ and $h_{mn}$ given in \eqref{BonelliTraceCharges} and \eqref{BonelliNumberCharges} are, together with the identity, the only momentum independent operators of ghost number zero, at most quadratic in the oscillators, that commute with $\tlQB$. This is the precise sense in which we call them a maximal set in sec.~\ref{sec:bonellicharges}. The spacetime dimension $d$ is arbitrary in this appendix. Since the identity is included in the statement, it does not matter whether $h_{mn}$ is defined with or without the $c$ number $\frac{d-2}{2}\delta_{mn}$ of \cite{Bonelli:2003kh}; we use $h_{mn}$ as defined in \eqref{BonelliNumberCharges}, i.e. without it.
	
	We consider operators $\Gamma$ of the following kind:
	\begin{itemize}
		\item $\Gamma$ is at most quadratic in the non-zero modes $\tla{\mu}{n}$, $\tlc{n}$, $\tlb{n}$ and in the zero modes $\tlc{0}$, $\tlb{0}$,
		\item $\Gamma$ is built from the oscillators only: it contains neither the momentum $k_\mu$ nor the center of mass position $x^\mu$, so it acts in the same way on the states of every momentum,
		\item $\Gamma$ has ghost number zero.
	\end{itemize}
	The second condition is what allows us to separate $[\tlQB,\Gamma]$ into terms with different powers of the momentum below. This condition is essential: from \eqref{AlgebraWithTensionlessBRSTOp}, operators such as $k^{[\mu}\tla{\nu]}{n}$ also commute with $\tlQB$, and they are not linear combinations of the Bonelli charges.
	
	\subsection{Decomposition of the tensionless BRST operator}
	The tensionless BRST operator \eqref{TensionlessBRSTOp} can be written as
	\begin{align}
		\tlQB
		&=
		k^\mu q^+_\mu
		+
		k^2\,\tlc{0}
		+
		\frac{1}{2}\,\tlb{0}\,M_+ ,
		\label{QBsplit}
	\end{align}
	where
	\begin{align}
		q^+_\mu
		&=
		\sum_{n=1}^{\infty}\left(\tlc{-n}\,\alpha_{\mu,n}+\tlc{n}\,\alpha_{\mu,-n}\right),
		&
		M_+
		&=
		-2\sum_{n=1}^{\infty}\tlc{-n}\tlc{n} .
		\label{qplusdefn}
	\end{align}
	Neither $q^+_\mu$ nor $M_+$ depends on the momentum or on the zero modes. Using the oscillator algebra one finds, for $n\neq0$,
	\begin{align}
		\left[q^+_\mu,\tla{\nu}{n}\right]
		&=
		-\operatorname{sign}(n)\,\delta^\nu_\mu\,\tlc{n},
		&
		\left\{q^+_\mu,\tlb{n}\right\}
		&=
		\alpha_{\mu,n},
		&
		\left\{q^+_\mu,\tlc{n}\right\}
		&=0 ,
		\label{qplusaction}
	\end{align}
	and
	\begin{align}
		\left\{q^+_\mu,q^+_\nu\right\}
		&=
		-\eta_{\mu\nu}\,M_+ .
		\label{qqalgebra}
	\end{align}
	
	\subsection{Reduction to the non-zero modes}\label{subsec:reduction}
	We first show that $[\tlQB,\Gamma]=0$ holds if and only if
	\begin{align}
		\Gamma \text{ does not contain } \tlc{0},\tlb{0}
		\qquad\text{and}\qquad
		\left[q^+_\mu,\Gamma\right]=0 .
		\label{reducedcondition}
	\end{align}
	To see this, we separate the zero modes,
	\begin{align}
		\Gamma
		&=
		\Gamma_0+\Gamma_1\,\tlc{0}+\Gamma_2\,\tlb{0}+\Gamma_3\,\tlc{0}\tlb{0},
	\end{align}
	where the $\Gamma_i$ depend only on the non-zero modes. Since $\Gamma$ has ghost number zero, $\Gamma_0$ and $\Gamma_3$ are even with ghost number zero, while $\Gamma_1$ and $\Gamma_2$ are odd with ghost number $-1$ and $+1$ respectively. Since $\Gamma$ does not depend on the momentum, \eqref{QBsplit} gives
	\begin{align}
		\left[\tlQB,\Gamma\right]
		&=
		k^\mu\left[q^+_\mu,\Gamma\right]
		+
		k^2\left[\tlc{0},\Gamma\right]
		+
		\frac{1}{2}\left[\tlb{0}M_+,\Gamma\right],
		\label{QBonGamma}
	\end{align}
	where the bracket denotes the graded commutator. This has to vanish for every value of the momentum, so the three terms have to vanish separately. Let us consider them one by one:
	\begin{itemize}
		\item The $k^2$ term gives
		\begin{align}
			\left[\tlc{0},\Gamma\right]
			&=
			-\Gamma_2-\Gamma_3\,\tlc{0},
		\end{align}
		hence $\Gamma_2=\Gamma_3=0$.
		
		\item The $k^\mu$ term then gives
		\begin{align}
			\left[q^+_\mu,\Gamma\right]
			&=
			\left[q^+_\mu,\Gamma_0\right]
			+
			\left\{q^+_\mu,\Gamma_1\right\}\tlc{0},
		\end{align}
		hence $[q^+_\mu,\Gamma_0]=0$ and $\{q^+_\mu,\Gamma_1\}=0$.
		
		\item It remains to show that $\Gamma_1=0$. Since $\Gamma$ is at most quadratic and $\Gamma_1$ has ghost number $-1$, $\Gamma_1=\sum_{n\neq0}\beta_n\,\tlb{n}$, and \eqref{qplusaction} gives $\{q^+_\mu,\Gamma_1\}=\sum_{n\neq0}\beta_n\,\alpha_{\mu,n}$, which vanishes only if all $\beta_n=0$.
		
		\item We are left with $\Gamma=\Gamma_0$, with $[q^+_\mu,\Gamma_0]=0$, and it remains to check the last term of \eqref{QBonGamma}, which does not depend on the momentum. Since $\Gamma_0$ is even and contains no zero modes, it commutes with $\tlb{0}$, so
		\begin{align}
			\left[\tlb{0}M_+,\Gamma_0\right]
			&=
			\tlb{0}\left[M_+,\Gamma_0\right].
		\end{align}
		Contracting \eqref{qqalgebra} with $\eta^{\mu\nu}$, we find
		\begin{align}
			M_+
			&=
			-\frac{2}{d}\,q^{+\mu}q^+_\mu ,
			\label{MplusSquare}
		\end{align}
		and since $[q^+_\mu,\Gamma_0]=0$,
		\begin{align}
			\left[q^{+\mu}q^+_\mu,\Gamma_0\right]
			&=
			q^{+\mu}\left[q^+_\mu,\Gamma_0\right]
			+
			\left[q^{+\mu},\Gamma_0\right]q^+_\mu
			=0 ,
		\end{align}
		so $[M_+,\Gamma_0]=0$ and the last term of \eqref{QBonGamma} vanishes. Hence it gives no further condition on $\Gamma$.
	\end{itemize}
	Conversely, if \eqref{reducedcondition} holds then all three terms vanish. The problem is thus reduced to finding the operators built from the non-zero modes which commute with $q^+_\mu$.
	
	\subsection{Operators quadratic in oscillator}
	The most general operator of ghost number zero which is at most quadratic in the non-zero modes is
	\begin{align}
		\Gamma
		&=
		\gamma
		+
		\sum_{n\neq0}\lambda^{n}_{\mu}\,\tla{\mu}{n}
		+
		\sum_{m,n\neq0}u^{mn}_{\mu\nu}\,\tla{\mu}{m}\tla{\nu}{n}
		+
		\sum_{m,n\neq0}v_{mn}\,\tlc{m}\tlb{n},
		&
		u^{mn}_{\mu\nu}&=u^{nm}_{\nu\mu} .
	\end{align}
	The symmetry of $u^{mn}_{\mu\nu}$ can be assumed since the antisymmetric part of $\tla{\mu}{m}\tla{\nu}{n}$ is a constant, and any other ordering of $\tlc{m}\tlb{n}$ also differs from this one by a constant. Using \eqref{qplusaction} we find
	\begin{align}
		\left[q^+_\rho,\Gamma\right]
		&=
		-\sum_{n\neq0}\operatorname{sign}(n)\,\lambda^n_\rho\,\tlc{n}
		-
		\sum_{m,n\neq0}\left(2\operatorname{sign}(m)\,u^{mn}_{\rho\nu}+v_{mn}\,\eta_{\rho\nu}\right)\tlc{m}\tla{\nu}{n} ,
	\end{align}
	where in the term with $\tla{\mu}{m}\tlc{n}$ we have exchanged $m\leftrightarrow n$ and $\mu\leftrightarrow\nu$ and used the symmetry of $u^{mn}_{\mu\nu}$. The operators $\tlc{n}$ and $\tlc{m}\tla{\nu}{n}$ are linearly independent, so their coefficients have to vanish separately. The first gives $\lambda^n_\rho=0$. The second gives, using $\operatorname{sign}(m)^2=1$,
	\begin{align}
		u^{mn}_{\rho\nu}
		&=
		-\frac{1}{2}\operatorname{sign}(m)\,v_{mn}\,\eta_{\rho\nu} ,
	\end{align}
	so $u^{mn}_{\rho\nu}$ is fixed by $v_{mn}$. The symmetry $u^{mn}_{\rho\nu}=u^{nm}_{\nu\rho}$ then requires
	\begin{align}
		\operatorname{sign}(m)\,v_{mn}
		&=
		\operatorname{sign}(n)\,v_{nm} .
		\label{vsymmetry}
	\end{align}
	Substituting $\lambda^n_\mu=0$ and this expression for $u^{mn}_{\mu\nu}$ into $\Gamma$, we obtain
	\begin{align}
		\Gamma
		&=
		\gamma
		+
		\sum_{m,n\neq0}v_{mn}\left(\tlc{m}\tlb{n}
		-\frac{1}{2}\operatorname{sign}(m)\,\tla{}{m}\cdot\tla{}{n}\right).
		\label{generalbilinear}
	\end{align}
	The sum in \eqref{generalbilinear} runs over positive and negative mode numbers. To compare with \eqref{BonelliTraceCharges} and \eqref{BonelliNumberCharges}, we split it according to the signs of $m$ and $n$. In what follows $p,q\geq1$.
	\begin{itemize}
		\item For $(m,n)=(p,q)$ both signs are positive, and \eqref{vsymmetry} gives $v_{pq}=v_{qp}$. Hence the term $v_{pq}\,c_p b_q$ can be written as $\frac{1}{2}v_{pq}\left(c_p b_q+c_q b_p\right)$, and these terms of \eqref{generalbilinear} give
		\begin{align}
			-\frac{1}{2}\sum_{p,q\geq1}v_{pq}\left(\alpha_p\cdot\alpha_q-c_p b_q-c_q b_p\right)
			&=
			-\frac{1}{2}\sum_{p,q\geq1}v_{pq}\,l_{(pq)} .
		\end{align}
		
		\item For $(m,n)=(-p,-q)$ both signs are negative, and \eqref{vsymmetry} gives $v_{-p,-q}=v_{-q,-p}$. In the same way these terms give
		\begin{align}
			\frac{1}{2}\sum_{p,q\geq1}v_{-p,-q}\left(\alpha_{-p}\cdot\alpha_{-q}+c_{-p}b_{-q}+c_{-q}b_{-p}\right)
			&=
			\frac{1}{2}\sum_{p,q\geq1}v_{-p,-q}\,l^\dagger_{(pq)} .
		\end{align}
		
		\item For $(m,n)=(-p,q)$ and $(m,n)=(q,-p)$ the signs are mixed, and \eqref{vsymmetry} gives $v_{q,-p}=-v_{-p,q}$. These two terms together give
		\begin{align}
			v_{-p,q}\left(\frac{1}{2}\,\alpha_{-p}\cdot\alpha_q+\frac{1}{2}\,\alpha_q\cdot\alpha_{-p}+c_{-p}b_q-c_q b_{-p}\right).
		\end{align}
		We now bring the oscillators into the order of \eqref{BonelliNumberCharges}. Using $\alpha_q\cdot\alpha_{-p}=\alpha_{-p}\cdot\alpha_q+d\,\delta_{pq}$ and $c_q b_{-p}=-b_{-p}c_q+\delta_{pq}$, this becomes
		\begin{align}
			v_{-p,q}\left(\alpha_{-p}\cdot\alpha_q+c_{-p}b_q+b_{-p}c_q\right)
			+
			\frac{d-2}{2}\,\delta_{pq}\,v_{-p,q}
			&=
			v_{-p,q}\,h_{pq}
			+
			\frac{d-2}{2}\,\delta_{pq}\,v_{-p,q} .
		\end{align}
	\end{itemize}
	Collecting the three cases, \eqref{generalbilinear} becomes
	\begin{align}
		\Gamma
		&=
		\gamma'
		+
		\sum_{p,q\geq1}\left(-\frac{1}{2}\,v_{pq}\,l_{(pq)}+\frac{1}{2}\,v_{-p,-q}\,l^\dagger_{(pq)}+v_{-p,q}\,h_{pq}\right),
		&
		\gamma'
		&=
		\gamma+\frac{d-2}{2}\sum_{p\geq1}v_{-p,p} .
	\end{align}
	Hence $\Gamma$ is a linear combination of the identity and the Bonelli charges $l_{(mn)}$, $l^\dagger_{(mn)}$ and $h_{mn}$. 

\bibliographystyle{commontexfiles/utphys}
\bibliography{commontexfiles/sft}

\end{document}